\documentclass[12pt]{article}
\usepackage{amssymb,amsmath,amsfonts,mathrsfs,eurosym,geometry,ulem,graphicx,caption,color,setspace,comment,footmisc,caption,natbib,pdflscape,subfigure,array,booktabs, rotating, multirow, subfigure, threeparttable, pgfplots, ntheorem, algorithmic,longtable}
\usepackage{blkarray, bigstrut}
\usepackage{float}
\usepackage{tabularx}
\usepackage{tablefootnote}
\usepackage{anyfontsize}

\usepackage{ragged2e}

\usepackage{pgfplots}
\pgfplotsset{compat=1.18}
\usepackage{geometry}
\usepackage{makecell}

\usepackage{tikz}
\usetikzlibrary{shapes}
\usetikzlibrary{ 
                 fit,         
               }
\usepackage{graphicx}
\usepackage{caption}

\usepackage{hyperref}
\usepackage{color}
\definecolor{tongqing}{RGB}{61,142,134}
\definecolor{ganlan}{RGB}{118,134,146}
\definecolor{huilv}{RGB}{96,111,101}
\definecolor{guanlv}{RGB}{42,110,63}
\definecolor{huangtong}{RGB}{201,156,78}
\definecolor{yunzi}{RGB}{83,84,125}
\definecolor{pulushilan}{RGB}{0,49,83}
\definecolor{smublue}{RGB}{53,76,161}
\definecolor{smured}{RGB}{204,0,0}
\hypersetup{
    colorlinks,
    citecolor=guanlv,
    filecolor=black,
    linkcolor=guanlv,
    urlcolor=guanlv,
}
\usepackage{cleveref} 

\crefname{assumption}{assumption}{assumptions}
\Crefname{table}{Table}{Tables}

\newtheorem{theorem}{Theorem}[section]
\newtheorem{lemma}{Lemma}[section]
\newtheorem{proposition}{Proposition}[section]
\newtheorem{corollary}{Corollary}[section]

\crefname{theorem}{theorem}{theorems}
\Crefname{theorem}{Theorem}{Theorems}
\crefname{lemma}{lemma}{lemmas}
\Crefname{lemma}{Lemma}{Lemmas}
\crefname{proposition}{proposition}{propositions}
\Crefname{proposition}{Proposition}{Propositions}
\crefname{corollary}{corollary}{corollaries}
\Crefname{corollary}{Corollary}{Corollaries}

\newtheorem{assumption}{Assumption}[section]
\newenvironment{proof}[1][Proof]{\noindent\textbf{#1.} }{\ \rule{0.5em}{0.5em}}

\newcolumntype{L}[1]{>{\raggedright\let\newline\\arraybackslash\hspace{0pt}}m{#1}}
\newcolumntype{C}[1]{>{\centering\let\newline\\arraybackslash\hspace{0pt}}m{#1}}
\newcolumntype{R}[1]{>{\raggedleft\let\newline\\arraybackslash\hspace{0pt}}m{#1}}

\usepackage{xcolor}
\usepackage{soul} 

\usepackage[toc,page,title]{appendix}
\usepackage[ruled,vlined]{algorithm2e}
\allowdisplaybreaks
\graphicspath{{fig/}}
\let\footnotesize\normalsize
\begin{document}
\begin{titlepage}
\title{\singlespacing \textrm{Identification and Estimation of Social Interactions in Binary Choice Games with Egocentric Network Data}}

  \author{
    Shuo Qi\thanks{Global Research Institute and Department of Economics, William \& Mary. 400 Landrum Drive, Williamsburg, VA 23186, United States. E-mail: \href{mailto:shuoqi@wm.edu}{shuoqi@wm.edu}.}
  }

\date{\vspace*{-0.5cm}This Version: \today \\  First Draft: June 20, 2023}
\maketitle
\vspace*{-1cm}
\begingroup
\let\small\normalsize
\begin{abstract}
    \noindent This paper studies social interactions in a binary-choice game on a single dense network of $n$ agents. Random egocentric sampling collects outcomes and covariates for all agents but link statuses only for dyads incident to sampled egos. With logistic link-formation shocks, tetrad comparisons identify the dyadic surplus function nonparametrically. I then introduce anchored-triad comparisons to identify each fixed agent's degree heterogeneity, even for agents outside the ego sample. These results identify conditional link probabilities, which replace unobserved link statuses in an oracle hybrid adjacency matrix. Equilibrium restrictions using this matrix asymptotically identify the utility parameter. I parameterize the surplus function and construct an estimated hybrid matrix for nested pseudo-likelihood estimation. Under regularity conditions, the estimator is consistent and first-order equivalent to its true-network counterpart when the ego sample grows faster than $\sqrt{n}$, permitting root-$n$ inference with a vanishing ego-sampling fraction. Simulations and a microfinance application examine the estimator's performance.
\end{abstract}
\endgroup
\end{titlepage}
\setcounter{page}{2}

\section{Introduction}\label{sec:intro}

Social interactions shape individual behavior and the aggregate effects of economic policies \citep{manski1993identification}. Empirical studies document such interactions in a range of discrete-choice settings, including technology adoption, program participation, and financial product take-up \citep{duflo2003role,conley2010learning,banerjee2013diffusion,bursztyn2014understanding,cai2015social,beaman2021can}. Discrete-choice games provide a natural framework for studying these decisions when agents' payoffs depend on their peers' actions. Existing econometric analyses typically treat each agent's set of peers as known from group or market membership \citep{brock2001discrete,brock2007identification,soetevent2007discrete,menzel2016inference} or observed social ties \citep{card2013peer,lee2014binary,xu2018social}. When agents differ in their sets of peers, however, comprehensive network data are often costly and time-consuming to collect \citep{breza2020using}. This raises the question: if data on outcomes and covariates are available for all agents, how much additional network information is needed to study social interactions?

I address this question under an egocentric sampling design in which full link reports are collected from a random subset of agents, referred to as sampled egos \citep{handcock2010modeling}. This design reveals each sampled ego's set of peers, but leaves link statuses between agents outside the ego sample unobserved. The first challenge arises because an agent's equilibrium choice probability depends on an average of her peers' choice probabilities. Computing this average requires the corresponding averages for her peers. Even for a sampled ego, this computation may be infeasible because her peers' links need not be fully observed. In dense networks, however, idiosyncratic variation in link statuses may average out, suggesting that unobserved link statuses can be replaced by their conditional probabilities.

The second challenge is then to identify these probabilities when agents differ in their unobserved propensities to form links. Yet for any fixed focal agent, triads formed with pairs of sampled egos are fully observed. Variation across these triad configurations may isolate the focal agent's link propensity as the ego sample grows.

To formalize these arguments, I combine a simultaneous binary-choice game of incomplete information with an undirected dyadic-logit model of link formation. The true network is common knowledge among agents but only partially observed by the researcher. Conditional link probabilities take the form $\pi_{ij}=\Lambda\{w(Z_i,Z_j)+A_i+A_j\}$, where $\Lambda$ is the logistic CDF, $w$ is an unknown symmetric surplus function of observed covariates, and $A_i$ captures unobserved agent-specific degree heterogeneity.

Adapting the tetrad comparisons of \citet{graham2017econometric}, I identify $w$ nonparametrically by eliminating degree heterogeneity. Conditional link probabilities, however, depend on the degree heterogeneity that tetrad comparisons eliminate. I introduce anchored-triad comparisons to recover these agent-specific terms. For a focal agent $i$ and two sampled egos $j$ and $k$, I compare the configuration containing only links $ij$ and $ik$ with that containing only link $jk$. The log ratio of the configuration probabilities eliminates $A_j$ and $A_k$ while retaining $2A_i$. Given $w$, variation across pairs $(j,k)$ of sampled egos identifies $A_i$ almost surely for each fixed $i$ as the ego sample grows, and hence identifies the conditional link probability for each fixed dyad.

I construct an oracle hybrid adjacency matrix by replacing only unobserved link statuses with their conditional probabilities. Conditional independence across dyads, network density, and a contraction restriction ensure that equilibrium choice probabilities under the oracle hybrid and realized networks converge to one another in empirical mean square at the true utility parameter. Together with a rank condition, this establishes asymptotic identification of the utility parameter.

For estimation, the surplus function is parameterized as $w(Z_i,Z_j)=W_{ij}'\gamma_0$. Let $m_n$ denote the number of sampled egos in a network of $n$ agents. Tetrad logit \citep{graham2017econometric} estimates $\gamma_0$ at rate $m_n$, whereas anchored-triad logit estimates $A_i$ at rate $\sqrt{m_n}$ for each fixed $i$. Joint conditional asymptotic normality for any fixed finite collection of degree-heterogeneity estimates permits inference on conditional link probabilities. An additional moment condition yields $n^{-1}\sum_{i=1}^n(\widehat A_i-A_i)^2=O_p(m_n^{-1})$, with the same rate for the average squared difference between the estimated and oracle hybrid matrices.

I estimate the utility parameter $\theta_0$ by nested pseudo-likelihood (NPL) with the estimated hybrid adjacency matrix, following \citet{aguirregabiria2007sequential}. Although the degree-heterogeneity estimates share comparison egos and affect the equilibrium mapping, the leading contribution of their estimation errors to the NPL score can be expressed as a sum of conditionally centered dyadic terms. Under regularity conditions and $m_n/\sqrt{n}\to\infty$, the proposed estimator is consistent and satisfies $\sqrt{n}(\widehat\theta-\widehat\theta^G)=o_p(1)$, where $\widehat\theta^G$ denotes its true-network counterpart. Thus, a vanishing ego-sampling fraction can suffice for root-$n$ inference. These results extend to a fixed number of independent networks with common parameters $\gamma_0$ and $\theta_0$.

Monte Carlo simulations examine three ego-sample growth rates. Under the above-root-$n$ design, the proposed estimator closely tracks its true-network counterpart in root mean squared error and coverage rates. Similar conclusions hold when pooling five independent networks.

I apply the proposed method to microfinance participation using the 43 village networks of \citet{banerjee2013diffusion}. Imposing the above-root-$n$ ego-sampling design leaves 43.2 percent of within-village link statuses unobserved while retaining all outcomes and covariates. Relative to the true-network benchmarks, the coefficients on household characteristics change little, while endogenous-interaction estimates remain positive and statistically significant but differ in magnitude and are less precise.

The paper contributes to three strands of literature. The first concerns dyadic link formation with agent-specific heterogeneity. \citet{graham2017econometric} develops tetrad logit for the link-surplus parameter under both sparse- and dense-network asymptotics and establishes uniform consistency of joint maximum likelihood estimates of degree heterogeneity in dense networks. Related methods for directed networks include \citet{jochmans2018semiparametric} and \citet{dzemski2019empirical}. \citet{gao2020nonparametric} nonparametrically identifies the surplus function, individual degree heterogeneity, and the distribution of dyadic shocks with fully observed networks. The anchored-triad approach developed here identifies and estimates each fixed agent's degree heterogeneity from egocentric data without joint estimation of agent effects, yielding individual and aggregate convergence rates. Beyond link formation, recovering individual heterogeneity can help address network endogeneity in outcome models. Existing approaches exploit network data to control for latent heterogeneity through control functions \citep{johnsson2021estimation} or codegree matching \citep{auerbach2022identification}. Anchored-triad logit may provide an alternative way to construct such controls with partially observed networks.

Second, the paper contributes to the literature on network data collection and inference with incomplete network data. Aggregated relational data reduce collection costs by eliciting counts of contacts with specified characteristics rather than individual link reports \citep{breza2020using,breza2023consistently}. The egocentric design studied here instead collects full link reports from only a subset of agents. The statistical literature develops methods for estimating network-model parameters from sampled data \citep{handcock2010modeling,krivitsky2017inference} and link-probability matrices from egocentric data using row-space estimation or low-rank models \citep{li2023linkprediction,chanli2023lowrank}. Beyond inference on the network itself, several studies address estimation bias arising from incomplete network observation \citep{chandrasekhar2011econometrics,griffith2022name,herstad2023missinglinks}. For linear models, \citet{lewbel2023social} estimate peer effects using many small networks without observing links or specifying a model of network formation, while \citet{boucher2020estimating} develop peer-effect estimators assuming the network formation parameters can be consistently estimated. In contrast, this paper studies a binary-choice game on a single large network. It estimates conditional link probabilities from egocentric data without imposing a low-rank restriction on the probability matrix and constructs a hybrid adjacency matrix for estimating the utility parameter.

Third, the paper relates to inference in large games \citep{menzel2016inference,LinXu2017,xu2018social,leung2019inference,kojevnikov2023econometric} and nested pseudo-likelihood estimation \citep{aguirregabiria2007sequential,kasahara2012fixedpoint}. The use of an estimated adjacency matrix raises an inference problem analogous to that of generated regressors \citep{pagan1984econometric,murphytopel1985two}. Here, the matrix is constructed from a growing collection of agent-specific estimates that share comparison egos, and its estimation error enters the equilibrium mapping. I establish that $m_n/\sqrt{n}\to\infty$ is a sufficient ego-sample growth condition for this error to be first-order negligible.

The rest of the paper is organized as follows. \Cref{sec:model} presents the model and sampling design. \Cref{sec:identification} establishes identification, and \Cref{sec:est} develops estimation and inference. \Cref{sec:monte_carlo,sec:app} report the simulation results and empirical application. \Cref{sec:conclusion} concludes. Appendix~\ref{app:model_identification} contains the proofs for Sections \ref{sec:model} and \ref{sec:identification}, and Appendix~\ref{app:simulation} reports additional simulation results. The Online Appendix contains the proofs for Section \ref{sec:est}.

Throughout, $\|\cdot\|$ denotes the Euclidean norm for vectors and the induced operator norm for matrices, unless otherwise specified. Write $\|v\|_\infty\equiv\max_k|v_k|$ for a finite-dimensional vector $v$ and $\|f\|_\infty\equiv\sup_t|f(t)|$ for a real-valued function $f$.

\section{Model and Egocentric Sampling}
\label{sec:model}

The model combines a simultaneous binary-choice game on a social network with an undirected dyadic link-formation process. The egocentric sampling design collects outcomes and covariates for all agents but full link reports only from a random subset of agents, referred to as sampled egos. Consequently, the researcher observes the link status of every dyad involving at least one sampled ego.

\subsection{Binary-Choice Game with Spillovers}
\label{subsec:binary_choice_game}

There are $n\geq2$ agents, indexed by $i=1,\ldots,n$. Agent $i$ has publicly observed, payoff-relevant covariates $X_i\in\mathbb R^{d_x}$ and a private payoff shock $\varepsilon_i\in\mathbb R$. Write $X^{(n)}\equiv(X_1,\ldots,X_n)'$ and $\varepsilon^{(n)}\equiv(\varepsilon_1,\ldots,\varepsilon_n)'$. The social network is represented by the symmetric adjacency matrix $G^{(n)}\equiv(G_{ij})_{1\leq i,j\leq n}$. For every $i\neq j$, $G_{ij}=G_{ji}\in\{0,1\}$ denotes their link status, equal to one if they are socially linked, or neighbors, and zero otherwise. By convention, $G_{ii}=0$ for every $i$. The public information $(X^{(n)},G^{(n)})$ is common knowledge among the agents.

Agents simultaneously choose actions $Y_{n,i}\in\{0,1\}$. Let $d_{n,i}\equiv\sum_{k=1}^n G_{ik}$ denote agent $i$'s degree, or number of neighbors. Define the row-normalized adjacency matrix $\bar G^{(n)}\equiv(\bar G_{ij})_{1\leq i,j\leq n}$ by setting $\bar G_{ij}=G_{ij}/d_{n,i}$ if $d_{n,i}>0$ and $\bar G_{ij}=0$ otherwise. Write $Y_n\equiv(Y_{n,1},\ldots,Y_{n,n})'$. Agent $i$'s payoff is
\begin{equation}
u_{n,i}(Y_n;X^{(n)},G^{(n)},\varepsilon_i)=Y_{n,i}\left(X_i'\beta_0+\alpha_0\sum\nolimits_{j=1}^n\bar G_{ij}Y_{n,j}-\varepsilon_i\right).
\label{eq:binary_payoff}
\end{equation}
The payoff from choosing zero is normalized to zero. Let $\theta_0\equiv(\alpha_0,\beta_0')'\in\Theta\subseteq\mathbb R^{1+d_x}$ denote the utility parameter vector. The vector $\beta_0$ governs the effects of own covariates, and $\alpha_0$ measures endogenous social interactions \citep{manski1993identification}.

Every agent observes the public information $(X^{(n)},G^{(n)})$ and her own private payoff shock $\varepsilon_i$, but not the private shocks of other agents. The assumption below specifies the distribution of private shocks and restricts the strength of social interactions.

\begin{assumption}[Private payoff shocks and social interactions]~
\label{asm:dgp}
\begin{enumerate}
\item[(i)]
For every $n\geq2$, $\varepsilon^{(n)}\equiv(\varepsilon_1,\ldots,\varepsilon_n)'$ has i.i.d. components with cumulative distribution function (CDF) $F_\varepsilon$ and is independent of $(X^{(n)},G^{(n)})$. The distribution $F_\varepsilon$ is absolutely continuous with a bounded density $f_\varepsilon$.

\item[(ii)]
There exists some $\kappa\in(0,1)$ such that $|\alpha_0|\, \|f_\varepsilon\|_\infty\leq1-\kappa$. 
\end{enumerate}
\end{assumption}

These conditions are standard in discrete-choice games of incomplete information with social interactions \citep[e.g.,][]{lee2014binary,xu2018social}. Under Assumption \ref{asm:dgp}(i), an agent's private payoff shock provides no additional information about other agents' shocks, so her beliefs about their actions depend only on $(X^{(n)},G^{(n)})$. Continuity of $F_\varepsilon$ implies that indifference between the two actions occurs with probability zero. Boundedness of $f_\varepsilon$ makes $F_\varepsilon$ globally Lipschitz. \Cref{asm:dgp}(ii) then makes the following equilibrium mapping a contraction.

A pure strategy for agent $i$ maps her private payoff shock and the public information into an action in $\{0,1\}$. A strategy profile $(s_{n,i})_{i=1}^n$ is a Bayesian Nash equilibrium (BNE) if each $s_{n,i}$ is a best response to the beliefs induced by the other agents' strategies. Under \Cref{asm:dgp}(i), for every $j\neq i$,
\[
\mathbb E[s_{n,j}(\varepsilon_j,X^{(n)},G^{(n)})\mid\varepsilon_i,X^{(n)},G^{(n)}]=\mathbb E[s_{n,j}(\varepsilon_j,X^{(n)},G^{(n)})\mid X^{(n)},G^{(n)}]\equiv p_{n,j},
\]
so $p_{n,j}$ is both agent $j$'s conditional choice probability and agent $i$'s equilibrium belief that $j$ chooses one. For $\theta\equiv(\alpha,\beta')'\in\Theta$ and $p\in[0,1]^n$, define the equilibrium mapping componentwise by
\begin{equation}
\label{eq:equilibrium_mapping}
\Psi_{n,i}(p;\theta)\equiv F_\varepsilon\!\left(X_i'\beta+\alpha\sum\nolimits_{j=1}^n\bar G_{ij}p_j\right),
\end{equation}
where dependence on $(X^{(n)},G^{(n)})$ is suppressed. The best-response condition in any BNE therefore implies
$
p_{n,i}=F_\varepsilon(X_i'\beta_0+\alpha_0\sum\nolimits_{j=1}^n\bar G_{ij}p_{n,j}).
$
Thus, $p_n\equiv(p_{n,1},\ldots,p_{n,n})'$ satisfies $p_n=\Psi_n(p_n;\theta_0)$.

\begin{theorem}[BNE existence and uniqueness]
\label{thm:equilibrium_existence}
Suppose \Cref{asm:dgp} holds. For every $n\geq2$ and realization of $(X^{(n)},G^{(n)})$, the mapping $\Psi_n(\cdot;\theta_0)$ has a unique fixed point $p_n^*$. It induces a BNE $(s_{n,i}^*)_{i=1}^n$ defined by
\begin{equation}
s_{n,i}^*(\varepsilon_i,X^{(n)},G^{(n)})=\mathbf 1\left\{\varepsilon_i\leq X_i'\beta_0+\alpha_0\sum\nolimits_{j=1}^n\bar G_{ij}p_{n,j}^*\right\}.
\label{eq:strategy}
\end{equation}
This BNE is unique componentwise $F_\varepsilon$-almost surely.
\end{theorem}

The observed choices satisfy $Y_{n,i}=s_{n,i}^*(\varepsilon_i,X^{(n)},G^{(n)})$. Conditional on $(X^{(n)},G^{(n)})$, they are independent Bernoulli variables with $\mathbb E[Y_{n,i}\mid X^{(n)},G^{(n)}]=p_{n,i}^*$. For later use, the same existence-and-uniqueness result applies to any nonnegative zero-diagonal matrix with row sums at most one and any $\theta\in\Theta$ satisfying $|\alpha|\,\|f_\varepsilon\|_\infty<1$.

\subsection{Dyadic Link Formation and Egocentric Sampling}
\label{subsec:link_formation_sampling}

The network is generated by observed link-formation covariates $Z_i\in\mathcal Z\equiv\operatorname{supp}(Z_i)\subseteq\mathbb R^{d_z}$, a latent agent-specific link propensity $A_i\in\mathbb R$ that captures degree heterogeneity, and symmetric dyadic shocks $U_{ij}=U_{ji}\in\mathbb R$ for $i\neq j$. The vectors $X_i$ and $Z_i$ may share components, and $Z_i=X_i$ is allowed. Write $Z^{(n)}\equiv(Z_1',\ldots,Z_n')'$, $A^{(n)}\equiv(A_1,\ldots,A_n)'$, and $U^{(n)}\equiv(U_{ij})_{1\leq i<j\leq n}$. For every $1\leq i<j\leq n$, the link status is generated by
\begin{equation}
G_{ij}=\mathbf 1\left\{w(Z_i,Z_j)+A_i+A_j\geq U_{ij}\right\}.
\label{eq:link_formation}
\end{equation}
The dyadic surplus function $w:\mathcal Z\times\mathcal Z\to\mathbb R$ is unknown and symmetric. It captures homophily when similarity in observed covariates raises link surplus. Unlike models with strategic interactions in link formation \citep{leung2015two,mele2017structural,depaula2018identifying,sheng2020structural}, the present model abstracts from externalities across dyads.

\begin{assumption}[Link formation]
\label{asm:link}
For every $n\geq2$, the following conditions hold.
\begin{enumerate}
\item[(i)]
The vectors $(X_i',Z_i',A_i)'$ are i.i.d. across agents.

\item[(ii)]
The random elements $U^{(n)}$, $\varepsilon^{(n)}$, and $(X^{(n)},Z^{(n)},A^{(n)})$ are mutually independent.

\item[(iii)]
$U^{(n)}$ has i.i.d. components with the standard logistic CDF $\Lambda(t)=1/(1+e^{-t})$ for $t\in\mathbb R$.
\end{enumerate}
\end{assumption}

\Cref{asm:link}(i) allows arbitrary within-agent dependence among $X_i$, $Z_i$, and $A_i$, including dependence of $A_i$ on $(X_i,Z_i)$. \Cref{asm:link}(ii) makes the dyadic shocks independent of the agent-level primitives and also strengthens \Cref{asm:dgp}(i) by making the payoff shocks independent of the network-formation primitives. Following \citet{graham2017econometric}, \Cref{asm:link}(iii) posits standard logistic dyadic shocks. For every $i\neq j$, the conditional link probability $\pi_{ij}\equiv\Pr(G_{ij}=1\mid Z_i,Z_j,A_i,A_j)$ then satisfies
\begin{equation}\label{eq:link_odds}
\frac{\pi_{ij}}{1-\pi_{ij}} = \exp\!\left(w(Z_i,Z_j)+A_i+A_j\right).
\end{equation}
These conditional odds underlie the subsequent identification analysis. 

Under the fixed-distribution specification in \Cref{asm:link}, the unconditional link probability $\mathbb E[G_{ij}]$ is constant across network sizes and lies in $(0,1)$. Consequently, the expected degree of an agent is $(n-1)\mathbb E[G_{ij}]$, which grows proportionally with $n$. Thus, the model generates a dense-network sequence in the sense of \citet[Section~3.8]{graham2020network}.

Observing the entire network, however, requires collecting $n(n-1)/2$ link statuses, a number that grows quadratically with network size. An egocentric sampling design reduces this burden by collecting full link reports from only a subset of agents. Let $\mathcal M_n\subseteq\{1,\ldots,n\}$ denote the ego sample and $m_n\equiv|\mathcal M_n|$ its nonrandom size. An agent in $\mathcal M_n$ is a sampled ego.

\begin{assumption}[Egocentric sampling]
\label{asm:egocentric_sampling}
For every $n\geq2$, $\mathcal M_n$ consists of $m_n$ agents sampled uniformly without replacement from $\{1,\ldots,n\}$ and independently of $(X^{(n)},Z^{(n)},A^{(n)},\varepsilon^{(n)},U^{(n)})$. Moreover, $m_n\to\infty$ as $n\to\infty$.
\end{assumption}

The design collects outcomes and covariates for all agents, including those outside $\mathcal M_n$, and full link reports from sampled egos. Thus, the observed data are
\[
\mathcal O_n\equiv\left(Y_n,X^{(n)},Z^{(n)},\mathcal M_n,\{G_{ij}:1\leq i<j\leq n,\ i\in\mathcal M_n\text{ or }j\in\mathcal M_n\}\right).
\]
Unlike an induced-subgraph design, link statuses are observed for every ego-incident dyad rather than only among sampled agents.

\section{Identification}
\label{sec:identification}

This section studies identification in a single-large-network asymptotic framework, formalized by embedding the sequence of finite networks in a common probability space. The primitive arrays $\{(X_i,Z_i,A_i):i\in\mathbb N\}$, $\{\varepsilon_i:i\in\mathbb N\}$, and $\{U_{ij}:i<j,\ i,j\in\mathbb N\}$ are jointly defined on this space, and $G_{ij}$ for $i<j$ is defined by \eqref{eq:link_formation}. For every $n\geq2$, the restriction of these arrays to the first $n$ agents satisfies \Cref{asm:dgp,asm:link}. The sampled-ego sets $\{\mathcal M_n:n\geq2\}$ are defined on the same probability space and satisfy \Cref{asm:egocentric_sampling}, while they need not be nested across $n$.

\subsection{Identification of Conditional Link Probabilities}
\label{subsec:link_prob_id}

This subsection identifies the conditional link probability for each fixed dyad from the observed link statuses as $m_n\to\infty$. The next subsection replaces unobserved link statuses with these probabilities to identify the utility parameter $\theta_0$.

In the dyadic conditional odds \eqref{eq:link_odds}, $w(Z_i,Z_j)$, $A_i$, and $A_j$ enter additively in the exponent. Following \citet{graham2017econometric}, I eliminate the degree heterogeneity terms through comparisons within tetrads of sampled egos. Let $i$, $j$, $k$, and $\ell$ be four distinct sampled egos. For the tuple $(i,j,k,\ell)$, define the tetrad-configuration statistic
\begin{equation}
S_{ij,k\ell}=G_{ij}G_{k\ell}(1-G_{ik})(1-G_{j\ell})-(1-G_{ij})(1-G_{k\ell})G_{ik}G_{j\ell}.
\label{eq:tetrad_configuration}
\end{equation}
Because links are undirected, $S_{ij,k\ell}=S_{ji,\ell k}=S_{k\ell,ij}=S_{\ell k,ji}$. The statistic equals one when $(i,j)$ and $(k,\ell)$ are linked while $(i,k)$ and $(j,\ell)$ are not, minus one under the reverse configuration, and zero otherwise. Since all four agents are sampled egos, all link statuses entering \eqref{eq:tetrad_configuration}, and hence $S_{ij,k\ell}$, are observed.

Conditional independence across dyads and \eqref{eq:link_odds} give
\begin{equation*}
\frac{\Pr(S_{ij,k\ell}=1\mid Z_{(i,j,k,\ell)},A_{(i,j,k,\ell)})}{\Pr(S_{ij,k\ell}=-1\mid Z_{(i,j,k,\ell)},A_{(i,j,k,\ell)})}=\exp\!\left(\Delta_w(Z_i,Z_j,Z_k,Z_\ell)\right),
\end{equation*}
where $Z_{(i,j,k,\ell)}\equiv(Z_i,Z_j,Z_k,Z_\ell)$, $A_{(i,j,k,\ell)}\equiv(A_i,A_j,A_k,A_\ell)$, and $\Delta_w(t_1,t_2,t_3,t_4)\equiv w(t_1,t_2)+w(t_3,t_4)-w(t_1,t_3)-w(t_2,t_4)$. Each degree heterogeneity term appears with opposite signs in the exponent and hence cancels. Since the ratio does not depend on $A_{(i,j,k,\ell)}$, integrating them out preserves it. Moreover, the logistic specification gives both informative configurations positive conditional probability. Therefore,
\begin{equation*}
\Pr\!\left(S_{ij,k\ell}=1\,\middle|\,|S_{ij,k\ell}|=1,Z_{(i,j,k,\ell)}\right)=\Lambda\!\left(\Delta_w(Z_i,Z_j,Z_k,Z_\ell)\right).
\end{equation*}

By \Cref{asm:link,asm:egocentric_sampling}, restricting the four agents to sampled egos does not change the joint distribution of $(S_{ij,k\ell},Z_i,Z_j,Z_k,Z_\ell)$. By \Cref{lem:egocentric_recovery}(i), this distribution is asymptotically recovered from observed tetrads of sampled egos as $m_n\to\infty$. The recovered joint distribution then identifies
\begin{equation*}
\tau_w(t_1,t_2,t_3,t_4)\equiv\Pr\!\left(S_{ij,k\ell}=1\,\middle|\,|S_{ij,k\ell}|=1,Z_{(i,j,k,\ell)}=(t_1,t_2,t_3,t_4)\right)
\end{equation*}
almost everywhere on $\mathcal Z^4$ with respect to the distribution of $Z_{(i,j,k,\ell)}$. When the support $\mathcal Z$ consists of isolated points, this identification holds everywhere on $\mathcal Z^4$.

Identifying $w$ requires evaluating $\tau_w$ at points of the form $(z,z',z,z')$. When $\mathcal Z$ contains nonisolated points, some of these points may have zero probability, so almost-everywhere identification alone does not determine $\tau_w(z,z',z,z')$. The following conditions extend identification of $\tau_w$ to these points and allow $w$ to be identified.

\begin{assumption}[Continuity and diagonal normalization]~
\label{asm:link_probability_identification}
\begin{itemize}
    \item[(i)] The function $w:\mathcal Z\times\mathcal Z\to\mathbb R$ is continuous relative to $\mathcal Z^2$.
    \item[(ii)] For every $z\in\mathcal Z$, $w(z,z)=0$.
\end{itemize}
\end{assumption}

By \Cref{asm:link_probability_identification}(i) and continuity of $\Lambda$, $\tau_w$ admits a continuous version on $\mathcal Z^4$. For every $(z,z')\in\mathcal Z^2$, $\tau_w(z,z',z,z')$ is uniquely determined as the limit of identified values $\tau_w(t_{1r},t_{2r},t_{3r},t_{4r})$ along sequences converging to $(z,z',z,z')$. By \Cref{asm:link_probability_identification}(ii), $\Delta_w(z,z',z,z')=2w(z,z')$, so strict monotonicity of $\Lambda$ uniquely determines $w(z,z')$.

\begin{theorem}[Identification of systematic dyadic link surplus]
\label{thm:tetrad_identification}
Suppose \Cref{asm:link,asm:egocentric_sampling,asm:link_probability_identification} hold. Then $w:\mathcal Z\times\mathcal Z\to\mathbb R$ is nonparametrically identified. In particular, for every $(z,z')\in\mathcal Z^2$, $w(z,z')=\Lambda^{-1}\!\left(\tau_w(z,z',z,z')\right)/2$.
\end{theorem}

The preceding argument establishes \Cref{thm:tetrad_identification}, so a separate proof is omitted. Tetrad comparisons identify $w$ by eliminating the four agent-specific degree heterogeneity terms and therefore do not recover their realized values. Having identified $w$, I next introduce anchored-triad comparisons to identify $A_i$ for each fixed focal agent.

\begin{figure}[htbp]
    \centering
    \subfigure[$S_{i,jk}=1$]{
        \label{fig:anchored_triad_positive}
        \includegraphics[width=0.3\textwidth]{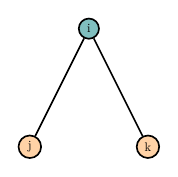}
    }
    \hspace{0.05\textwidth}
    \subfigure[$S_{i,jk}=-1$]{
        \label{fig:anchored_triad_negative}
        \includegraphics[width=0.3\textwidth]{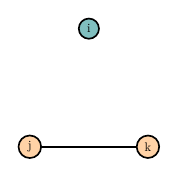}
    }
    \caption{Informative Anchored-Triad Configurations}
    \label{fig:anchored_triads_identification}
    \vspace{0.5em}
    \begin{minipage}{\textwidth}
    \footnotesize
    \textit{Note:} Agent $i$ is the focal agent and need not be a sampled ego. Agents $j$ and $k$ are sampled egos. Solid lines indicate social links.
    \end{minipage}
\end{figure}

Fix a focal agent $i\in\mathbb N$, who need not be a sampled ego, and two distinct sampled egos $j,k\neq i$, referred to as comparison egos. The tuple $\{i,j,k\}$ is an $i$-anchored triad. Define the anchored-triad configuration statistic
\begin{equation}
S_{i,jk}=G_{ij}G_{ik}(1-G_{jk})-(1-G_{ij})(1-G_{ik})G_{jk}.
\label{eq:anchored_triad_configuration}
\end{equation}
Because links are undirected, $S_{i,kj}=S_{i,jk}$. The statistic equals one when $i$ is linked to both sampled egos while they are not linked to each other, minus one under the reverse configuration, and zero otherwise. Since $j$ and $k$ are sampled egos, all three link statuses entering \eqref{eq:anchored_triad_configuration}, and hence $S_{i,jk}$, are observed. The two informative configurations are illustrated in \Cref{fig:anchored_triads_identification}.

For fixed $i$, define
$
\Delta_i(t_1,t_2)\equiv w(Z_i,t_1)+w(Z_i,t_2)-w(t_1,t_2),
$
which is identified by \Cref{thm:tetrad_identification}. Conditional independence across dyads and \eqref{eq:link_odds} give
\begin{equation*}
\frac{\Pr(S_{i,jk}=1\mid Z_{(i,j,k)},A_{(i,j,k)})}{\Pr(S_{i,jk}=-1\mid Z_{(i,j,k)},A_{(i,j,k)})}
=
\exp\!\left(\Delta_i(Z_j,Z_k)+2A_i\right),
\end{equation*}
where $Z_{(i,j,k)}\equiv(Z_i,Z_j,Z_k)$ and $A_{(i,j,k)}\equiv(A_i,A_j,A_k)$. The terms $A_j$ and $A_k$ enter the exponent with opposite signs and cancel, whereas $A_i$ remains. The odds ratio is constant in $(A_j,A_k)$, so integrating them out preserves it. By the logistic specification, both informative configurations have positive conditional probability. Thus,
\begin{equation*}
\Pr\!\left(S_{i,jk}=1\,\middle|\,|S_{i,jk}|=1,Z_{(i,j,k)},A_i\right)
=
\Lambda\!\left(\Delta_i(Z_j,Z_k)+2A_i\right).
\end{equation*}

For each fixed $i$, \Cref{asm:link,asm:egocentric_sampling} imply that restricting the distinct comparison agents $j,k\ne i$ to sampled egos does not change the conditional joint distribution of $(S_{i,jk},Z_j,Z_k)$ given $(Z_i,A_i)$. By \Cref{lem:egocentric_recovery}(ii), this conditional distribution is asymptotically recovered from observed anchored triads as $m_n\to\infty$, thus identifying
\begin{equation*}
\tau_i(t_1,t_2)\equiv\Pr\!\left(S_{i,jk}=1\,\middle|\,|S_{i,jk}|=1,Z_j=t_1,Z_k=t_2,Z_i,A_i\right)=\Lambda\!\left(\Delta_i(t_1,t_2)+2A_i\right)
\end{equation*}
almost everywhere on $\mathcal Z^2$ with respect to the distribution of $(Z_j,Z_k)$, for almost every realization of $(Z_i,A_i)$. By \Cref{asm:link_probability_identification}(i) and continuity of $\Lambda$, $\tau_i$ admits a continuous version, so the identified values uniquely determine $\tau_i$ everywhere on $\mathcal Z^2$.

\begin{theorem}[Identification of degree heterogeneity and link probability]
\label{thm:degree_heterogeneity_identification}
Suppose \Cref{asm:link,asm:egocentric_sampling,asm:link_probability_identification} hold. Then, for each fixed $i\in\mathbb N$ and almost every realization of $(Z_i,A_i)$, the asymptotically recovered $\tau_i$, together with the identified $w$, uniquely determines $A_i$. In particular, $A_i=\left[\Lambda^{-1}\!\left(\tau_i(t_1,t_2)\right)-\Delta_i(t_1,t_2)\right]/2$ for every $(t_1,t_2)\in\mathcal Z^2$. Consequently, $(A_i)_{i\in\mathbb N}$ is coordinatewise point identified, and the conditional link probability $\pi_{ij}$ is point identified for each fixed $i\neq j$.
\end{theorem}

\Cref{thm:degree_heterogeneity_identification} follows from the preceding argument, so a separate proof is omitted.

\subsection{Identification of the Utility Parameter}
\label{subsec:theta_id}

This subsection uses asymptotically recovered conditional link probabilities to identify the utility parameter $\theta_0$. For any symmetric matrix $P=(P_{ij})_{1\leq i,j\leq n}$ with entries in $[0,1]$ and zero diagonal, define the hybrid adjacency matrix $\Pi^{(n)}(P)$ by
\begin{equation*}
[\Pi^{(n)}(P)]_{ij}\equiv
\begin{cases}
G_{ij}, & \text{if } i\in\mathcal M_n \text{ or } j\in\mathcal M_n,\\
P_{ij}, & \text{if } i\notin\mathcal M_n \text{ and } j\notin\mathcal M_n.
\end{cases}
\end{equation*}
The completion map $\Pi^{(n)}(\cdot)$ preserves observed link statuses and uses its argument only for unobserved link statuses.

By \Cref{thm:degree_heterogeneity_identification}, each fixed $\pi_{ij}$ is identified as $m_n\to\infty$. For each $n$, let $\pi^{(n)}\equiv(\pi_{ij})_{1\leq i,j\leq n}$, with $\pi_{ii}=0$, and define the oracle hybrid adjacency matrix $\Pi_0^{(n)}\equiv\Pi^{(n)}(\pi^{(n)})$. Although $\Pi_0^{(n)}$ is unavailable from finite-network data alone, it serves as the benchmark for the following asymptotic analysis.

\begin{assumption}[Shock distribution and parameter space]
\label{asm:utility_parameter_identification}
\begin{enumerate}
    \item[(i)] ~ The CDF $F_\varepsilon$ is known and strictly increasing on $\mathbb R$.
    \item[(ii)] The parameter space $\Theta\subseteq\mathbb R^{1+d_x}$ is closed, $\theta_0\in\operatorname{int}(\Theta)$, and there exists $\kappa_c\in(0,\kappa)$, where $\kappa$ is given in \Cref{asm:dgp}(ii), such that $\{\theta=(\alpha,\beta')'\in\Theta:|\alpha|\lVert f_\varepsilon\rVert_\infty\leq1-\kappa_c\}$ is bounded.
\end{enumerate}
\end{assumption}

\Cref{asm:utility_parameter_identification}(i) allows payoff indices to be determined from conditional choice probabilities. Fix $\kappa_c$ as in \Cref{asm:utility_parameter_identification}(ii) and define
\begin{equation*}
\Theta_c\equiv\{\theta=(\alpha,\beta')'\in\Theta:|\alpha|\lVert f_\varepsilon\rVert_\infty\leq1-\kappa_c\}.
\end{equation*}
By \Cref{asm:utility_parameter_identification}(ii) and \Cref{asm:dgp}(ii), $\Theta_c$ is compact and $\theta_0\in\operatorname{int}(\Theta_c)$. The identification result below is established relative to $\Theta_c$.

To compare equilibrium conditional choice probabilities across network representations, consider any symmetric zero-diagonal matrix $H\in[0,1]^{n\times n}$. Define $d_i(H)\equiv\sum_{k=1}^n H_{ik}$ and $\bar H_{ij}\equiv H_{ij}/[d_i(H)+\mathbf 1\{d_i(H)=0\}]$. For $\theta\in\Theta_c$, let $\mu_n(\theta;H)$ denote the unique fixed point of \eqref{eq:equilibrium_mapping}, with $\bar G_{ij}$ replaced by $\bar H_{ij}$. In particular, $\mu_n^0\equiv\mu_n(\theta_0;G^{(n)})$ is the equilibrium choice-probability vector under the true adjacency matrix.

\begin{assumption}[Covariate moments and rank variation]~
\label{asm:primitive_utility_identification}
\begin{enumerate}
    \item[(i)] $\mathbb E[\lVert X_i\rVert^2]<\infty$.
    \item[(ii)] There exists $c_R>0$ such that $\Pr\!\left(\lambda_{\min}\!\left(n^{-1}\sum\nolimits_{i=1}^nR_{n,i}R_{n,i}'\right)\geq c_R\right)\to1$, where $q_{n,i}^0\equiv\sum\nolimits_{j=1}^n\bar G_{ij}\mu_{n,j}^0$, $R_{n,i}\equiv(q_{n,i}^0,X_i')'$, and $\lambda_{\min}(\cdot)$ denotes the smallest eigenvalue.
\end{enumerate}
\end{assumption}

\Cref{asm:primitive_utility_identification}(i) permits unbounded covariates with finite second moments. \Cref{asm:primitive_utility_identification}(ii) requires full-rank variation in own covariates and the network-weighted average of equilibrium choice probabilities $q_{n,i}^0$, computed using the true adjacency matrix $G^{(n)}$. Similar rank requirements arise in \citet{lee2014binary}, \citet{LinXu2017}, and \citet{xu2018social}.

The next theorem shows that, as $n\to\infty$, equilibrium choice probabilities under the oracle hybrid network approach those under the true network at $\theta_0$. It also establishes identification of $\theta_0$ relative to $\Theta_c$.

\begin{theorem}[Identification of the utility parameter]
\label{thm:theta_identification}
~Suppose Assumptions \ref{asm:dgp} to \ref{asm:egocentric_sampling} and \ref{asm:link_probability_identification} to \ref{asm:primitive_utility_identification} hold. Then $\lVert\mu_n(\theta_0;\Pi_0^{(n)})-\mu_n^0\rVert_{2,n}^2\xrightarrow{p}0$, where $\lVert v\rVert_{2,n}^2\equiv n^{-1}\sum_{i=1}^n v_i^2$. Moreover, $\theta_0$ is identified relative to $\Theta_c$ in the sense that, for every $\delta>0$, there exists $c_\delta>0$ such that 
$\Pr(\inf_{\theta\in\Theta_c:\,\lVert\theta-\theta_0\rVert\geq\delta}\lVert\mu_n(\theta;\Pi_0^{(n)})-\mu_n^0\rVert_{2,n}^2\geq c_\delta)\to1$.
\end{theorem}

\section{Estimation}
\label{sec:est}

This section develops the estimation procedure in two stages. Subsection~\ref{subsec:link_probability_estimation} uses tetrad and anchored-triad logit to estimate the link-surplus parameter, agent-specific degree heterogeneity, and conditional link probabilities. Subsection~\ref{subsec:utility_parameter_estimation} uses the resulting estimated hybrid network to estimate the utility parameter by nested pseudo-likelihood and constructs a feasible variance estimator. Subsection~\ref{subsec:independent_networks} extends the results to finitely many independent networks. 

\subsection{Estimation for Conditional Link Probabilities}
\label{subsec:link_probability_estimation}

The identification analysis recovers the dyadic link-surplus function $w$ nonparametrically. For estimation, the following finite-dimensional specification is imposed.

\begin{assumption}[Parametric link surplus]
\label{asm:parametric_link_estimation}
There is a known measurable function $W:\mathcal Z\times\mathcal Z\to\mathbb R^{d_\gamma}$ such that $W(z,z')=W(z',z)$ and $W(z,z)=0$ for each $z,z'\in\mathcal Z$, and $w(z,z')=W(z,z')'\gamma_0$ for some $\gamma_0$ in the interior of a compact parameter space $\Gamma\subset\mathbb R^{d_\gamma}$. Moreover, $w$ is continuous relative to $\mathcal Z^2$, and there exists some $\delta>0$ such that $\mathbb E[\lVert W(Z_i,Z_j)\rVert^{4+\delta}]<\infty$ for each $i\neq j$.
\end{assumption}

Write $W_{ij}\equiv W(Z_i,Z_j)$. \Cref{asm:parametric_link_estimation} implies \Cref{asm:link_probability_identification}. As in Assumption~2(i) of \citet{graham2017econometric}, $\Gamma$ is compact and $\gamma_0$ lies in its interior. The $(4+\delta)$th-moment condition replaces the compact-support restriction on $W_{ij}$ in his Assumption~2(ii), as noted there. The proof of \Cref{thm:tetrad_estimation} verifies that this moment condition provides the integrability needed to apply Graham's tetrad-logit asymptotic argument.

\paragraph{Tetrad logit.}
For four distinct sampled egos $i,j,k,\ell$, set $\widetilde W_{ij,k\ell}\equiv W_{ij}+W_{k\ell}-W_{ik}-W_{j\ell}$. For $\gamma\in\Gamma$, define the tetrad-logit contribution
\[
\mathcal L_{ij,k\ell}(\gamma)\equiv |S_{ij,k\ell}|\left[S_{ij,k\ell}\widetilde W_{ij,k\ell}'\gamma-\log\left(1+\exp\left(S_{ij,k\ell}\widetilde W_{ij,k\ell}'\gamma\right)\right)\right].
\]
Averaging the three distinct tetrad comparisons yields the symmetric contribution
\[
\mathcal L^s_{ijk\ell}(\gamma)\equiv\frac{1}{3}\left(\mathcal L_{ij,k\ell}(\gamma)+\mathcal L_{ij,\ell k}(\gamma)+\mathcal L_{ik,\ell j}(\gamma)\right).
\]
The tetrad-logit estimator maximizes the sample criterion $L_n^{\mathrm{tet}}$:
\[
\widehat\gamma\in\arg\max_{\gamma\in\Gamma}L_n^{\mathrm{tet}}(\gamma),\quad\text{where}\quad L_n^{\mathrm{tet}}(\gamma)\equiv\binom{m_n}{4}^{-1}\sum_{i,j,k,\ell\in\mathcal M_n:\,i<j<k<\ell}\mathcal L^s_{ijk\ell}(\gamma).
\]

Let $s_{ijk\ell}(\gamma)\equiv\nabla_\gamma\mathcal L^s_{ijk\ell}(\gamma)$ denote the tetrad score. Following \citet{graham2017econometric}, the asymptotic distribution of $\widehat\gamma$ is characterized by a dyad-level H\'ajek projection of the sample score. At $\gamma_0$, the tetrad score has zero conditional expectation given any single agent's link-formation primitives, whereas tetrads sharing a dyad generate the leading variance. For each sampled dyad $i<j$, define the projected score
\[
\bar s_{ij}\equiv\mathbb E\left[s_{ijk\ell}(\gamma_0)\mid Z_i,A_i,Z_j,A_j,U_{ij}\right],
\]
where $k$ and $\ell$ denote two generic agents distinct from $i$ and $j$, and the expectation integrates over their primitives and the remaining dyadic shocks. Define
\[
\Gamma_\gamma\equiv-\mathbb E\left[\nabla_{\gamma\gamma'}\mathcal L^s_{ijk\ell}(\gamma_0)\right],\qquad \Delta_\gamma\equiv\mathbb E\left[\bar s_{ij}\bar s_{ij}'\right].
\]
The matrices $\Gamma_\gamma$ and $\Delta_\gamma$ characterize the curvature of the population criterion and the covariance matrix of its leading dyadic score projection, respectively.

\begin{assumption}[Tetrad-logit regularity]
\label{asm:tetrad_logit_regular}
The matrices $\Gamma_\gamma$ and $\Delta_\gamma$ are finite and positive definite.
\end{assumption}

By \Cref{asm:egocentric_sampling}, the sampled-ego subnetwork has the random-sampling structure of Assumption~3 of \citet{graham2017econometric}, with network size $m_n$. Its expected degree is $(m_n-1)\mathbb E[G_{ij}]$, which grows proportionally to $m_n$, so the degree-growth conditions in Graham's Assumption~4(i)--(ii) hold. Positive definiteness of $\Gamma_\gamma$ corresponds to his normalized curvature condition in the dense-network case, while the additional condition on $\Delta_\gamma$ ensures a nondegenerate limiting covariance matrix. 

Let $N_{2,n}\equiv\binom{m_n}{2}$. Estimate $\bar s_{ij}$ by
$
\widehat{\bar s}_{ij}\equiv\binom{m_n-2}{2}^{-1}\sum_{k,\ell\in\mathcal M_n\setminus\{i,j\}:\,k<\ell}s_{ijk\ell}(\widehat\gamma).
$ 
The corresponding curvature and covariance estimators are
\[
\widehat\Gamma_\gamma\equiv-\nabla_{\gamma\gamma'}L_n^{\mathrm{tet}}(\widehat\gamma),\qquad \widehat\Delta_\gamma\equiv N_{2,n}^{-1}\sum_{i,j\in\mathcal M_n:\,i<j}\widehat{\bar s}_{ij}\widehat{\bar s}_{ij}'.
\]
Set $\widehat V_\gamma\equiv36\widehat\Gamma_\gamma^{-1}\widehat\Delta_\gamma\widehat\Gamma_\gamma^{-1}$ when $\widehat\Gamma_\gamma$ is nonsingular, and $\widehat V_\gamma=0$ otherwise.

\begin{theorem}[Tetrad-logit estimator]
\label{thm:tetrad_estimation}
Suppose \Cref{asm:link,asm:egocentric_sampling,asm:parametric_link_estimation,asm:tetrad_logit_regular} hold. Then $\widehat\gamma\xrightarrow{p}\gamma_0$, $\sqrt{N_{2,n}}(\widehat\gamma-\gamma_0)\xrightarrow{d}\mathcal N(0,V_\gamma)$, and $\widehat V_\gamma\xrightarrow{p}V_\gamma$, where $V_\gamma\equiv36\Gamma_\gamma^{-1}\Delta_\gamma\Gamma_\gamma^{-1}$. Consequently, for every fixed nonzero $c\in\mathbb R^{d_\gamma}$,
$
 c'(\widehat\gamma-\gamma_0)/\sqrt{c'\widehat V_\gamma c/N_{2,n}}\xrightarrow{d}\mathcal N(0,1).
$
\end{theorem}

The theorem gives $\widehat\gamma-\gamma_0=O_p(m_n^{-1})$. This rate is used below to show that replacing $\gamma_0$ with $\widehat\gamma$ has no first-order effect on the estimation of $A_i$ for each fixed $i$.

\paragraph{Anchored-triad logit.}
To estimate agent-specific degree heterogeneity, fix a focal agent $i$, who need not be sampled. Let $\mathcal M_{n,-i}\equiv\mathcal M_n\setminus\{i\}$ and $m_{i,n}\equiv|\mathcal M_{n,-i}|$. For distinct $j,k\in\mathcal M_{n,-i}$, set $\widetilde W_{i,jk}\equiv W_{ij}+W_{ik}-W_{jk}$. For $(a,\gamma)\in\mathbb R\times\Gamma$, define the anchored-triad logit contribution 
\begin{equation*}
\mathcal L^A_{i,jk}(a,\gamma)\equiv|S_{i,jk}|\left[S_{i,jk}(\widetilde W_{i,jk}'\gamma+2a)-\log\left(1+\exp\left(S_{i,jk}(\widetilde W_{i,jk}'\gamma+2a)\right)\right)\right].
\end{equation*}
When $S_{i,jk}=1$ for some $j<k$ and $S_{i,rs}=-1$ for some $r<s$, with $j,k,r,s\in\mathcal M_{n,-i}$, the anchored-triad logit estimator is defined by
\[
\widehat A_i\in\arg\max_{a\in\mathbb R}L^A_{i,n}(a,\widehat\gamma),\quad\text{where}\quad L^A_{i,n}(a,\gamma)\equiv\binom{m_{i,n}}{2}^{-1}\sum_{j,k\in\mathcal M_{n,-i}:\,j<k}\mathcal L^A_{i,jk}(a,\gamma).
\]
Otherwise, set $\widehat A_i=0$. When both informative configurations occur, the criterion is strictly concave in $a$ and tends to $-\infty$ as $a\to\pm\infty$, ensuring a unique maximizer.

Let $s^A_{i,jk}(a,\gamma)\equiv\partial_a\mathcal L^A_{i,jk}(a,\gamma)$ denote the anchored-triad score. Conditional on $(Z_i,A_i,\mathcal M_n)$, scores from disjoint comparison-ego pairs are independent, whereas pairs sharing a comparison ego generate the leading variance. For $j\in\mathcal M_{n,-i}$, define the projected score
\[
\bar s^A_{i,j}\equiv\mathbb E\left[s^A_{i,jk}(A_i,\gamma_0)\mid Z_i,A_i,Z_j,A_j,U_{ij}\right],
\]
where $k$ is a generic agent distinct from $i$ and $j$, and the expectation integrates over its primitives and the remaining dyadic shocks. The first-order H\'ajek projection of the sample score $\partial_a L^A_{i,n}(A_i,\gamma_0)$ is
\[
\binom{m_{i,n}}{2}^{-1}\sum_{j,k\in\mathcal M_{n,-i}:\, j<k}(\bar s^A_{i,j}+\bar s^A_{i,k})=\frac{m_{i,n}-1}{\binom{m_{i,n}}{2}}\sum_{j\in\mathcal M_{n,-i}}\bar s^A_{i,j}=\frac{2}{m_{i,n}}\sum_{j\in\mathcal M_{n,-i}}\bar s^A_{i,j}.
\]

Inference on $\pi_{ij}$ for $i\neq j$ requires the joint asymptotic distribution of $\widehat A_i$ and $\widehat A_j$. For a fixed finite set of focal agents $\mathcal I\subset\mathbb N$, write $\bar s^A_{\mathcal I,j}\equiv(\bar s^A_{i,j})_{i\in\mathcal I}$ for a generic comparison ego $j\notin\mathcal I$. Let $\lambda(t)\equiv\Lambda(t)\{1-\Lambda(t)\}$, and define the conditional curvature
\[
J_i\equiv4\mathbb E\left[|S_{i,jk}|\lambda(\widetilde W_{i,jk}'\gamma_0+2A_i)\mid Z_i,A_i\right].
\]
Define $J_{\mathcal I}\equiv\operatorname{diag}(J_i:i\in\mathcal I)$, $K_{\mathcal I}\equiv\mathbb E\left[\bar s^A_{\mathcal I,j}\bar s^{A\prime}_{\mathcal I,j}\mid(Z_i,A_i)_{i\in\mathcal I}\right]$, and $V^A_{\mathcal I}\equiv4J_{\mathcal I}^{-1}K_{\mathcal I}J_{\mathcal I}^{-1}$. 
The projected scores for distinct focal agents are uncorrelated conditional on the focal agents' link-formation primitives, so $K_{\mathcal I}$ is diagonal. Since both $K_{\mathcal I}$ and $J_{\mathcal I}$ have strictly positive diagonal entries almost surely, $V_{\mathcal I}^A$ is positive definite.

For feasible variance estimation, use the sampled egos outside the fixed focal set, $\mathcal J_{n,\mathcal I}\equiv\mathcal M_n\setminus\mathcal I$, of size $q_{n,\mathcal I}\equiv|\mathcal J_{n,\mathcal I}|$. When $q_{n,\mathcal I}\ge2$, estimate the projected scores by
\[
\widehat{\bar s}^{A,\mathcal I}_{i,j}\equiv\frac{1}{q_{n,\mathcal I}-1}\sum_{k\in\mathcal J_{n,\mathcal I}\setminus\{j\}}s^A_{i,jk}(\widehat A_i,\widehat\gamma),\qquad i\in\mathcal I,\quad j\in\mathcal J_{n,\mathcal I}.
\]
Stack these estimates as $\widehat{\bar s}^{A,\mathcal I}_{\mathcal I,j}\equiv(\widehat{\bar s}^{A,\mathcal I}_{i,j})_{i\in\mathcal I}$, and let $\widehat{\bar s}^{A,\mathcal I}_{\mathcal I,\cdot}\equiv q_{n,\mathcal I}^{-1}\sum_{j\in\mathcal J_{n,\mathcal I}}\widehat{\bar s}^{A,\mathcal I}_{\mathcal I,j}$ denote their sample mean. The covariance estimator is
\[
\widehat K_{\mathcal I}\equiv\frac{1}{q_{n,\mathcal I}}\sum_{j\in\mathcal J_{n,\mathcal I}}\left(\widehat{\bar s}^{A,\mathcal I}_{\mathcal I,j}-\widehat{\bar s}^{A,\mathcal I}_{\mathcal I,\cdot}\right)\left(\widehat{\bar s}^{A,\mathcal I}_{\mathcal I,j}-\widehat{\bar s}^{A,\mathcal I}_{\mathcal I,\cdot}\right)'.
\]

Estimate the conditional curvature by $\widehat J_i\equiv-\partial_{aa}L^A_{i,n}(\widehat A_i,\widehat\gamma)$ and set $\widehat J_{\mathcal I}\equiv\operatorname{diag}(\widehat J_i:i\in\mathcal I)$. Combining the curvature and covariance estimators gives $\widehat V_{\mathcal I}^A\equiv4\widehat J_{\mathcal I}^{-1}\widehat K_{\mathcal I}\widehat J_{\mathcal I}^{-1}$ when $q_{n,\mathcal I}\ge2$ and $\widehat J_{\mathcal I}$ is nonsingular. Otherwise, set $\widehat V_{\mathcal I}^A=0$. For the theorem below, write $A_{\mathcal I}\equiv(A_i)_{i\in\mathcal I}$ and $\widehat A_{\mathcal I}\equiv(\widehat A_i)_{i\in\mathcal I}$.

\begin{theorem}[Anchored-triad logit estimator]
\label{thm:triad_estimation}
Suppose \Cref{asm:link,asm:egocentric_sampling,asm:parametric_link_estimation,asm:tetrad_logit_regular} hold. For each fixed finite $\mathcal I$, the anchored-triad criteria have unique finite maximizers with probability approaching one, and $\widehat A_{\mathcal I}\xrightarrow{p}A_{\mathcal I}$.

Moreover, conditional on $(Z_i,A_i)_{i\in\mathcal I}$, the distribution of $\sqrt{m_n}(\widehat A_{\mathcal I}-A_{\mathcal I})$ converges weakly in probability to $\mathcal N(0,V_{\mathcal I}^A)$. That is, for every bounded Lipschitz function $h:\mathbb R^{|\mathcal I|}\to\mathbb R$,
\[
\mathbb E\left[h\left(\sqrt{m_n}(\widehat A_{\mathcal I}-A_{\mathcal I})\right)\mid(Z_i,A_i)_{i\in\mathcal I}\right]-\int h(v)\,d\Phi_{V_{\mathcal I}^A}(v)\xrightarrow{p}0,
\]
where $\Phi_{V_{\mathcal I}^A}$ denotes the Gaussian distribution with mean zero and covariance matrix $V_{\mathcal I}^A$. Furthermore, $\widehat V_{\mathcal I}^A\xrightarrow{p}V_{\mathcal I}^A$. Consequently, for every fixed nonzero $c\in\mathbb R^{|\mathcal I|}$, the conditional distribution of
$
 c'(\widehat A_{\mathcal I}-A_{\mathcal I})/\sqrt{c'\widehat V_{\mathcal I}^Ac/m_n}
$
given $(Z_i,A_i)_{i\in\mathcal I}$ converges weakly in probability to $\mathcal N(0,1)$.
\end{theorem}

For each fixed $i$, the theorem gives $\widehat A_i-A_i=O_p(m_n^{-1/2})$. The plug-in error from estimating $\gamma_0$ is $O_p(m_n^{-1})$ and therefore has no first-order effect. The joint result permits inference on conditional link probabilities for fixed dyads.

\paragraph{Conditional link probabilities.}
For $i\neq j$, let $\eta_{ij}\equiv W_{ij}'\gamma_0+A_i+A_j$ and $\widehat\eta_{ij}\equiv W_{ij}'\widehat\gamma+\widehat A_i+\widehat A_j$. Estimate $\pi_{ij}=\Lambda(\eta_{ij})$ by $\widehat\pi_{ij}\equiv\Lambda(\widehat\eta_{ij})$. With $\iota_2\equiv(1,1)'$, define
\[
V_{ij}^{\pi}\equiv\lambda(\eta_{ij})^2\iota_2'V_{\{i,j\}}^A\iota_2,\qquad \widehat V_{ij}^{\pi}\equiv\lambda(\widehat\eta_{ij})^2\iota_2'\widehat V_{\{i,j\}}^A\iota_2,
\]
where $\lambda(t)=\Lambda(t)\{1-\Lambda(t)\}$ and the covariance matrices are obtained by setting $\mathcal I=\{i,j\}$.

\begin{proposition}[Inference for a conditional link probability]
\label{prop:conditional_link_probability_inference}
~ Suppose \Cref{asm:link,asm:egocentric_sampling,asm:parametric_link_estimation,asm:tetrad_logit_regular} hold. For each fixed pair $i\neq j$, $\widehat\pi_{ij}\xrightarrow{p}\pi_{ij}$, $\widehat V_{ij}^{\pi}\xrightarrow{p}V_{ij}^{\pi}$, and $V_{ij}^{\pi}>0$ almost surely. Conditional on $(Z_i,A_i,Z_j,A_j)$, the distributions of
$
\sqrt{m_n}(\widehat\pi_{ij}-\pi_{ij})$ and $(\widehat\pi_{ij}-\pi_{ij})/\sqrt{\widehat V_{ij}^{\pi}/m_n}
$
converge weakly in probability to $\mathcal N(0,V_{ij}^{\pi})$ and $\mathcal N(0,1)$, respectively, in the sense of \Cref{thm:triad_estimation}.
\end{proposition}

Let $\widehat\pi^{(n)}\equiv(\widehat\pi_{ij})_{1\leq i,j\leq n}$, with $\widehat\pi_{ii}=0$. The utility estimator uses $\widehat\Pi^{(n)}\equiv\Pi^{(n)}(\widehat\pi^{(n)})$, where the completion map in \Cref{subsec:theta_id} retains observed link statuses and replaces only unobserved entries by their estimated probabilities. Controlling this matrix requires an average error bound for the growing collection $(\widehat A_i)_{i=1}^n$, rather than fixed-agent consistency alone.

\begin{assumption}[Average anchored-triad information]
\label{asm:triad_average_information}
For some $\delta_A>0$,
\[
\mathbb E\left[J_i^{-(4+\delta_A)}\left\{1+|A_i|^{4+\delta_A}+\mathbb E\left[\lVert\widetilde W_{i,jk}\rVert^{4+\delta_A}\mid Z_i,A_i\right]\right\}\right]<\infty.
\]
\end{assumption}

\Cref{asm:triad_average_information} controls the lower tail of the conditional curvature $J_i$ jointly with the tails of $A_i$ and $\widetilde W_{i,jk}$. These restrictions provide the integrability needed to control average squared estimation error, including errors arising when $\widehat A_i$ is set to zero or lies far from $A_i$.

\begin{proposition}[Aggregate first-stage rates]
\label{prop:first_stage_rates}
~ Suppose \Cref{asm:link,asm:egocentric_sampling,asm:parametric_link_estimation,asm:tetrad_logit_regular,asm:triad_average_information} hold. Then
\[
\frac1n\sum_{i=1}^n(\widehat A_i-A_i)^2=O_p(m_n^{-1}),\qquad \frac{1}{n(n-1)}\sum_{i\neq j}[\widehat\Pi^{(n)}-\Pi_0^{(n)}]_{ij}^{\,2}=O_p(m_n^{-1}).
\]
\end{proposition}

\subsection{Estimation for the Utility Parameter}
\label{subsec:utility_parameter_estimation}

This subsection estimates the utility parameter $\theta_0$ using the estimated hybrid adjacency matrix $\widehat\Pi^{(n)}$ and develops feasible inference. For $\theta=(\alpha,\beta')'\in\Theta_c$ and any symmetric zero-diagonal matrix $H\in[0,1]^{n\times n}$, define the equilibrium payoff index
\[
\eta_{n,i}(\theta;H)\equiv X_i'\beta+\alpha\sum\nolimits_{j=1}^n\bar H_{ij}\mu_{n,j}(\theta;H),
\]
where $\bar H$ denotes the row-normalized matrix and $\mu_n(\theta;H)$ the unique equilibrium choice-probability vector, as defined in \Cref{subsec:theta_id}.

Let $\ell(y,v)\equiv y\log F_\varepsilon(v)+(1-y)\log\{1-F_\varepsilon(v)\}$. The oracle and feasible sample criteria are
\[
Q_n(\theta)\equiv\frac1n\sum\nolimits_{i=1}^n\ell\{Y_{n,i},\eta_{n,i}(\theta;\Pi_0^{(n)})\},\qquad \widehat Q_n(\theta)\equiv\frac1n\sum\nolimits_{i=1}^n\ell\{Y_{n,i},\eta_{n,i}(\theta;\widehat\Pi^{(n)})\}.
\]
For the analysis of uniform convergence, let $\mathcal C_n\equiv\sigma(X^{(n)},Z^{(n)},A^{(n)},G^{(n)},\mathcal M_n)$ and define $\bar Q_n(\theta)\equiv\mathbb E[Q_n(\theta)\mid\mathcal C_n]$.

\paragraph{Nested pseudo-likelihood.}
Direct maximization of $\widehat Q_n$ requires solving the equilibrium at each candidate value of $\theta$. Following \citet{aguirregabiria2007sequential}, nested pseudo-likelihood (NPL) instead holds the probability vector fixed during maximization over $\theta$. For $p\in[0,1]^n$ and $\theta\in\Theta_c$, define
\[
\widehat\Psi_{n,i}(p;\theta)\equiv F_\varepsilon\left(X_i'\beta+\alpha\sum\nolimits_{j=1}^n\overline{\widehat\Pi}_{ij}p_j\right),
\]
and
\[
\widehat L_n(\theta,p)\equiv\frac1n\sum\nolimits_{i=1}^n\ell\left(Y_{n,i},X_i'\beta+\alpha\sum\nolimits_{j=1}^n\overline{\widehat\Pi}_{ij}p_j\right),
\]
where $\overline{\widehat\Pi}^{(n)}=(\overline{\widehat\Pi}_{ij})$ is the row-normalized estimated hybrid matrix. An NPL fixed point satisfies both parameter maximization and the equilibrium fixed-point restriction. Define
$
\widehat\Upsilon_n\equiv\{(\theta,p)\in\Theta_c\times[0,1]^n:\theta\in\operatorname*{argmax}_{\vartheta\in\Theta_c}\widehat L_n(\vartheta,p),~~ p=\widehat\Psi_n(p;\theta)\}.
$
When $\widehat\Upsilon_n$ is nonempty, define the NPL estimator by
\begin{equation}
(\widehat\theta,\widehat p)\in\operatorname*{argmax}_{(\theta,p)\in\widehat\Upsilon_n}\widehat L_n(\theta,p).
\label{eq:utility_npl_estimator}
\end{equation}
Otherwise, set $\widehat\theta$ equal to a fixed element of $\Theta_c$ and $\widehat p_i=1/2$ for every $i$. The theorem below shows that this case occurs with probability approaching zero.

At every NPL fixed point, uniqueness of equilibrium on $\Theta_c$ implies $p=\mu_n(\theta;\widehat\Pi^{(n)})$ and $\widehat L_n(\theta,p)=\widehat Q_n(\theta)$. Thus, \eqref{eq:utility_npl_estimator} selects the NPL fixed point with the highest feasible sample criterion. For implementation, starting from $p^{(0)}\in[0,1]^n$, iterate
\[
\theta^{(k)}\in\operatorname*{argmax}_{\theta\in\Theta_c}\widehat L_n(\theta,p^{(k-1)}),\qquad p^{(k)}=\widehat\Psi_n(p^{(k-1)};\theta^{(k)}).
\]
At each iteration, the parameter update holds fixed the network-weighted averages $\overline{\widehat\Pi}^{(n)}p^{(k-1)}$. For numerical implementation with a rectangular parameter space $\Theta_c=\prod_{j=1}^{1+d_x}[\underline\theta_j,\overline\theta_j]$, let $P_{\Theta_c}(x)$ denote the coordinatewise projection of $x\in\mathbb R^{1+d_x}$ onto $\Theta_c$, defined by $[P_{\Theta_c}(x)]_j=\min\{\overline\theta_j,\max\{\underline\theta_j,x_j\}\}$. The iterations stop when
\[
\max\left\{\|p^{(k)}-\widehat\Psi_n(p^{(k)};\theta^{(k)})\|_\infty,\|\theta^{(k)}-P_{\Theta_c}\{\theta^{(k)}+\nabla_\theta\widehat L_n(\theta^{(k)},p^{(k)})\}\|_\infty\right\}\leq\delta_{\mathrm{tol},n}.
\]
For root-$n$ inference, use $\delta_{\mathrm{tol},n}=o(n^{-1/2})$. Repeat the procedure from multiple initial probability vectors and select the pair with the highest pseudo-log-likelihood among the resulting pairs satisfying the stopping criterion.

\paragraph{Score and regularity.}
Define the feasible NPL score by
\[
\widehat{\mathbb S}_n(\theta)\equiv\left.\nabla_\theta\widehat L_n(\theta,p)\right|_{p=\mu_n(\theta;\widehat\Pi^{(n)})},
\]
and let $\mathbb S_n(\theta)$ denote its counterpart using $G^{(n)}$. Here $\nabla_\theta$ holds $p$ fixed, so $\widehat{\mathbb S}_n(\theta)$ generally differs from $\nabla_\theta\widehat Q_n(\theta)$. The dependence of the equilibrium probabilities on $\theta$ enters when differentiating the NPL score.

For the true-network benchmark, retain $\mu_n^0$, $q_{n,i}^0$, and $R_{n,i}=(q_{n,i}^0,X_i')'$ from \Cref{subsec:theta_id}. Let $\eta_{n,i}\equiv X_i'\beta_0+\alpha_0q_{n,i}^0$, $f_{n,i}\equiv f_\varepsilon(\eta_{n,i})$, and $\lambda_{n,i}\equiv f_{n,i}^2/\{\mu_{n,i}^0(1-\mu_{n,i}^0)\}$. The score satisfies $\mathbb S_n(\theta_0)=n^{-1}\sum\nolimits_{i=1}^n\xi_{n,i}$, where
\[
\xi_{n,i}\equiv\frac{f_{n,i}(Y_{n,i}-\mu_{n,i}^0)}{\mu_{n,i}^0(1-\mu_{n,i}^0)}R_{n,i},\qquad \Omega_n\equiv\frac1n\sum\nolimits_{i=1}^n\lambda_{n,i}R_{n,i}R_{n,i}'.
\]
Conditional on $\mathcal C_n$, the score contributions are independent and centered, so $\Omega_n$ is the conditional covariance matrix of $\sqrt n\mathbb S_n(\theta_0)$.

Let $R_n\equiv(R_{n,1},\ldots,R_{n,n})'$ and $D_{f,n}\equiv\operatorname{diag}(f_{n,1},\ldots,f_{n,n})$. Differentiating the equilibrium payoff indices with respect to $\theta$ at $\theta_0$ gives $D_{\eta,n}$, and the negative conditional mean Jacobian of the NPL score is $J_n$:
\[
D_{\eta,n}\equiv(I_n-\alpha_0\bar G^{(n)}D_{f,n})^{-1}R_n,\qquad J_n\equiv\frac1n\sum\nolimits_{i=1}^n\lambda_{n,i}R_{n,i}D_{\eta,n,i}'.
\]
Here $D_{\eta,n,i}'$ denotes row $i$ of $D_{\eta,n}$, and the inverse exists under the contraction condition on $\Theta_c$. While $\Omega_n$ measures the conditional variation of the NPL score at $\theta_0$, $J_n$ captures how its conditional expectation changes with $\theta$, accounting for the induced changes in equilibrium choice probabilities.

\begin{assumption}[Smoothness and local nonsingularity]
\label{asm:utility_npl_regular}
\begin{enumerate}
\item[(i)] For every $y\in\{0,1\}$, $\ell(y,\cdot)$ is three times continuously differentiable. There exist constants $C<\infty$ and $s\geq0$ such that $\max_{y\in\{0,1\},\,1\leq k\leq3}|\partial_v^k\ell(y,v)|\leq C(1+|v|^s)$ for every $v\in\mathbb R$. Moreover, there exist $\delta>0$ and $\zeta>\max\{s+3,(s+1)(2+\delta)\}$ such that $\mathbb E[(1+\lVert X_i\rVert)^\zeta]<\infty$.

\item[(ii)] There exists $c_0>0$ such that $\Pr\{\lambda_{\min}(\Omega_n)\geq c_0,\ \sigma_{\min}(J_n)\geq c_0\}\to1$, where $\sigma_{\min}$ denotes the smallest singular value.
\end{enumerate}
\end{assumption}

\Cref{asm:utility_npl_regular}(i) bounds the growth of the log-likelihood derivatives and imposes moment conditions for uniform convergence and asymptotic inference. \Cref{asm:utility_npl_regular}(ii) ensures that $\Omega_n$ is positive definite and $J_n$ is nonsingular, with their inverses bounded in probability. These conditions support local uniqueness and the asymptotic expansion of the NPL estimator.

\begin{proposition}[Uniform convergence of utility criteria]
\label{prop:utility_criterion_uniform}
~ Suppose \Cref{asm:dgp,asm:link,asm:egocentric_sampling,asm:utility_parameter_identification,asm:primitive_utility_identification,asm:parametric_link_estimation,asm:tetrad_logit_regular,asm:triad_average_information} and \Cref{asm:utility_npl_regular}(i) hold. Then
\[
\sup_{\theta\in\Theta_c}|Q_n(\theta)-\bar Q_n(\theta)|+\sup_{\theta\in\Theta_c}|\widehat Q_n(\theta)-Q_n(\theta)|=o_p(1).
\]
Consequently, $\sup_{\theta\in\Theta_c}|\widehat Q_n(\theta)-\bar Q_n(\theta)|=o_p(1)$, and every measurable maximizer of $\widehat Q_n$ over $\Theta_c$ is consistent for $\theta_0$.
\end{proposition}

\paragraph{Network replacement.}
Let $d(z,a)\equiv\mathbb E[G_{ij}\mid Z_i=z,A_i=a]$. The following assumption controls the effect of first-stage estimation on the NPL score.

\begin{assumption}[Weighted first-stage moment]
\label{asm:utility_weighted_first_stage}
There exists $\delta_R>0$ such that
\[
\mathbb E\left[\left\{\frac{(1+\lVert X_i\rVert)^{s+3}B_i^A}{d(Z_i,A_i)}\right\}^{4+\delta_R}\right]<\infty,
\]
where
$
B_i^A\equiv J_i^{-1}\{1+|A_i|+(\mathbb E[\lVert\widetilde W_{i,jk}\rVert^{4+\delta_R}\mid Z_i,A_i])^{1/(4+\delta_R)}\}.
$
\end{assumption}

\begin{assumption}[Ego-sample growth]
\label{asm:ego_growth_inference}
~ The number of sampled egos satisfies $m_n/\sqrt n\to\infty$.
\end{assumption}

\Cref{asm:utility_weighted_first_stage} controls how small conditional link propensities and covariate tails amplify the effect of estimation errors in $\widehat\Pi^{(n)}$ on the NPL score and its derivatives. Together with this condition, \Cref{asm:ego_growth_inference} makes network-replacement error negligible for root-$n$ inference, while allowing $m_n/n\to0$.

\begin{lemma}[Network replacement in the NPL score]
\label{lem:utility_npl_replacement}
~~~ Suppose \Cref{asm:dgp,asm:link,asm:egocentric_sampling,asm:utility_parameter_identification,asm:primitive_utility_identification,asm:parametric_link_estimation,asm:tetrad_logit_regular,asm:triad_average_information,asm:utility_npl_regular,asm:utility_weighted_first_stage,asm:ego_growth_inference} hold. There exists a fixed neighborhood $\mathcal N_0$ of $\theta_0$ whose closure is contained in the interior of $\Theta_c$ such that
\[
\sup_{\theta\in\mathcal N_0}\lVert\widehat{\mathbb S}_n(\theta)-\mathbb S_n(\theta)\rVert=o_p(1),\qquad \sup_{\theta\in\mathcal N_0}\lVert\nabla_{\theta'}\widehat{\mathbb S}_n(\theta)-\nabla_{\theta'}\mathbb S_n(\theta)\rVert=o_p(1).
\]
Moreover, $\sqrt n\{\widehat{\mathbb S}_n(\theta_0)-\mathbb S_n(\theta_0)\}=o_p(1)$.
\end{lemma}

\paragraph{Feasible variance estimation.}
To estimate $V_n$, replace the true-network quantities in $J_n$ and $\Omega_n$ with their feasible counterparts evaluated at $(\widehat\theta,\widehat p)$. Define
\[
\widehat q_i\equiv\sum\nolimits_{j=1}^n\overline{\widehat\Pi}_{ij}\widehat p_j,\quad \widehat R_i\equiv(\widehat q_i,X_i')',\quad \widehat\eta_i\equiv X_i'\widehat\beta+\widehat\alpha\widehat q_i,\quad \widehat\lambda_i\equiv\frac{f_\varepsilon(\widehat\eta_i)^2}{\widehat p_i(1-\widehat p_i)}.
\]
Let $\widehat R_n\equiv(\widehat R_1,\ldots,\widehat R_n)'$ and $\widehat D_{f,n}\equiv\operatorname{diag}(f_\varepsilon(\widehat\eta_1),\ldots,f_\varepsilon(\widehat\eta_n))$. The feasible counterpart of $D_{\eta,n}$ is
\[
\widehat D_{\eta,n}\equiv(I_n-\widehat\alpha\overline{\widehat\Pi}^{(n)}\widehat D_{f,n})^{-1}\widehat R_n,
\]
where $\widehat D_{\eta,n,i}'$ denotes its $i$th row. Accordingly, define
\[
\widehat J_n\equiv\frac1n\sum\nolimits_{i=1}^n\widehat\lambda_i\widehat R_i\widehat D_{\eta,n,i}',\qquad \widehat\Omega_n\equiv\frac1n\sum\nolimits_{i=1}^n\widehat\lambda_i\widehat R_i\widehat R_i'.
\]
When $\widehat J_n$ is nonsingular, set $\widehat V_n\equiv\widehat J_n^{-1}\widehat\Omega_n(\widehat J_n^{-1})'$. Otherwise, set $\widehat V_n=0$. The estimated covariance matrix of $\widehat\theta$ is $\widehat V_n/n$.

\begin{theorem}[NPL estimator of the utility parameter]
\label{thm:utility_parameter_estimation}
~~ Suppose \Cref{asm:dgp,asm:link,asm:egocentric_sampling,asm:utility_parameter_identification,asm:primitive_utility_identification,asm:parametric_link_estimation,asm:tetrad_logit_regular,asm:triad_average_information,asm:utility_npl_regular,asm:utility_weighted_first_stage,asm:ego_growth_inference} hold. Then $\Pr(\widehat\Upsilon_n\neq\varnothing)\to1$ and $\widehat\theta\xrightarrow{p}\theta_0$. For a sufficiently small neighborhood $\mathcal N_0$ in \Cref{lem:utility_npl_replacement}, $(\widehat\theta,\widehat p)$ is the unique NPL fixed point with parameter component in $\mathcal N_0$, with probability approaching one. 

Moreover,
\[
\sqrt n(\widehat\theta-\theta_0)=J_n^{-1}\frac1{\sqrt n}\sum\nolimits_{i=1}^n\xi_{n,i}+o_p(1),\qquad V_n^{-1/2}\sqrt n(\widehat\theta-\theta_0)\xrightarrow{d}\mathcal N(0,I_{1+d_x}),
\]
where $V_n\equiv J_n^{-1}\Omega_n(J_n^{-1})'$. Furthermore, $\widehat J_n-J_n=o_p(1)$, $\widehat\Omega_n-\Omega_n=o_p(1)$, and $\widehat V_n-V_n=o_p(1)$. Consequently, for every fixed nonzero $c\in\mathbb R^{1+d_x}$,
$
 \sqrt n\,c'(\widehat\theta-\theta_0)/\sqrt{c'\widehat V_n c}\xrightarrow{d}\mathcal N(0,1).
$
Let $\widehat\theta^G$ denote the NPL estimator based on the true adjacency matrix $G^{(n)}$. Then $\sqrt n(\widehat\theta-\widehat\theta^G)=o_p(1)$.
\end{theorem}

Thus, under the stated assumptions, replacing unobserved link statuses with estimated conditional probabilities has no first-order effect on inference for $\theta_0$.

\subsection{Extension to Finitely Many Independent Networks}
\label{subsec:independent_networks}

I next extend the analysis to a fixed number $V$ of independent networks, indexed by $v=1,\ldots,V$. Network $v$ contains $n_v$ agents and $m_v$ sampled egos, and $N\equiv\sum\nolimits_{v=1}^V n_v$. Within each network, the binary-choice game, link-formation model, and egocentric sampling design of Section~2 apply, with the maintained assumptions holding except where replaced by pooled conditions below. The primitive arrays and ego samples are independent across networks. Agent-type distributions may differ across networks, whereas $\gamma_0$, $\theta_0$, and $F_\varepsilon$ are common. Network-specific quantities carry a subscript $v$.

The tetrad-logit estimator pools within-network tetrads of sampled egos, i.e.,
$\widehat\gamma\in\arg\max_{\gamma\in\Gamma}\sum\nolimits_{v=1}^V\binom{m_v}{4}L_{n_v}^{\mathrm{tet}}(\gamma)$,
where $L_{n_v}^{\mathrm{tet}}$ is the normalized tetrad-logit criterion in Subsection~\ref{subsec:link_probability_estimation} applied to network $v$. Using $\widehat\gamma$, I estimate each $A_{v,i}$ by anchored-triad logit with comparison egos from network $v$ and construct the corresponding conditional link probabilities $\widehat\pi_{v,ij}$ and estimated hybrid adjacency matrix $\widehat\Pi_v$. 

For inference, let $N_{2,v}\equiv\binom{m_v}{2}$, $N_{2,N}\equiv\sum\nolimits_{v=1}^V N_{2,v}$, and $b_{v,N}\equiv\binom{m_v}{4}/\sum\nolimits_{u=1}^V\binom{m_u}{4}$. Let $\Gamma_{\gamma,v}$ and $\Delta_{\gamma,v}$ denote the network-specific counterparts of $\Gamma_\gamma$ and $\Delta_\gamma$ in Subsection~\ref{subsec:link_probability_estimation}. Define
\[
\Gamma_{\gamma,N}\equiv\sum\nolimits_{v=1}^V b_{v,N}\Gamma_{\gamma,v},\quad
\Delta_{\gamma,N}\equiv\sum\nolimits_{v=1}^V b_{v,N}^2\frac{N_{2,N}}{N_{2,v}}\Delta_{\gamma,v},\quad
V_{\gamma,N}\equiv36\Gamma_{\gamma,N}^{-1}\Delta_{\gamma,N}\Gamma_{\gamma,N}^{-1}.
\]
Define $\widehat\Gamma_{\gamma,N}$ and $\widehat\Delta_{\gamma,N}$ by replacing the network-specific matrices with their feasible counterparts evaluated at $\widehat\gamma$. Set $\widehat V_{\gamma,N}\equiv36\widehat\Gamma_{\gamma,N}^{-1}\widehat\Delta_{\gamma,N}\widehat\Gamma_{\gamma,N}^{-1}$ when $\widehat\Gamma_{\gamma,N}$ is nonsingular, and zero otherwise.

\begin{corollary}[Link-probability estimation across networks]~
\label{cor:link_independent_networks}
Suppose \Cref{asm:link,asm:egocentric_sampling,asm:parametric_link_estimation,asm:tetrad_logit_regular,asm:triad_average_information} hold within each network. Then $\widehat\gamma\xrightarrow{p}\gamma_0$, $\widehat V_{\gamma,N}-V_{\gamma,N}=o_p(1)$, and
$
V_{\gamma,N}^{-1/2}\sqrt{N_{2,N}}(\widehat\gamma-\gamma_0)\xrightarrow{d}\mathcal N(0,I_{d_\gamma}).
$ 
Consequently, for every fixed nonzero $c\in\mathbb R^{d_\gamma}$,
$
\sqrt{N_{2,N}}\,c'(\widehat\gamma-\gamma_0)/\sqrt{c'\widehat V_{\gamma,N}c}\xrightarrow{d}\mathcal N(0,1).
$
For each fixed network $v$, the conclusions of \Cref{thm:triad_estimation,prop:conditional_link_probability_inference} hold within network $v$, with $m_v$ in place of $m_n$.
\end{corollary}

For utility-parameter estimation, define the pooled NPL criterion $\widehat L_N(\theta,p)\equiv\sum\nolimits_{v=1}^V(n_v/N)\widehat L_{n_v}(\theta,p_v)$ for $p=(p_1',\ldots,p_V')'$, where $\widehat L_{n_v}$ is the network-specific version of $\widehat L_n$ in Subsection~\ref{subsec:utility_parameter_estimation}. Let $\widehat\Upsilon_N$ denote the set of $(\theta,p)\in\Theta_c\times[0,1]^N$ satisfying $\theta\in\arg\max_{\vartheta\in\Theta_c}\widehat L_N(\vartheta,p)$ and $p_v=\mu_{n_v}(\theta;\widehat\Pi_v)$ for every $v$. When $\widehat\Upsilon_N$ is nonempty, select $(\widehat\theta,\widehat p)$ to maximize $\widehat L_N$ over $\widehat\Upsilon_N$. Otherwise, set $\widehat\theta$ to a fixed element of $\Theta_c$ and $\widehat p_{v,i}=1/2$ for every $v,i$.

For inference, let $R_{v,i}$, $\xi_{v,i}$, $J_v$, and $\Omega_v$ denote the true-network quantities in Subsection~\ref{subsec:utility_parameter_estimation} for network $v$, with derivatives taken with respect to the full parameter vector. Define $J_N\equiv\sum\nolimits_{v=1}^V(n_v/N)J_v$, $\Omega_N\equiv\sum\nolimits_{v=1}^V(n_v/N)\Omega_v$, and $V_N\equiv J_N^{-1}\Omega_N(J_N^{-1})'$. Their feasible counterparts are $\widehat J_N\equiv\sum\nolimits_{v=1}^V(n_v/N)\widehat J_v$ and $\widehat\Omega_N\equiv\sum\nolimits_{v=1}^V(n_v/N)\widehat\Omega_v$, where $\widehat J_v$ and $\widehat\Omega_v$ are evaluated at $(\widehat\theta,\widehat p_v)$. Define $\widehat V_N\equiv\widehat J_N^{-1}\widehat\Omega_N(\widehat J_N^{-1})'$ when $\widehat J_N$ is nonsingular, and zero otherwise.

\begin{corollary}[NPL estimation across networks]
\label{cor:utility_independent_networks}
Suppose $n_v/N$ converges to a strictly positive constant for every $v$. Suppose \Cref{asm:dgp,asm:link,asm:egocentric_sampling}, \ref{asm:utility_parameter_identification}, \ref{asm:primitive_utility_identification}(i), \ref{asm:parametric_link_estimation} to \ref{asm:triad_average_information}, \ref{asm:utility_npl_regular}(i), and \ref{asm:utility_weighted_first_stage} to \ref{asm:ego_growth_inference} hold within each network. In place of \Cref{asm:primitive_utility_identification}(ii) and \Cref{asm:utility_npl_regular}(ii), suppose the pooled conditions
\[
\Pr\!\left\{\lambda_{\min}\!\left(N^{-1}\sum\nolimits_{v=1}^V\sum\nolimits_{i=1}^{n_v}R_{v,i}R_{v,i}'\right)\geq c_V,\ \lambda_{\min}(\Omega_N)\geq c_V,\ \sigma_{\min}(J_N)\geq c_V\right\}\to1
\] 
hold for some $c_V>0$. Then all conclusions of \Cref{thm:utility_parameter_estimation} hold for the pooled estimator, with $N$ in place of $n$ and the corresponding pooled matrices. In particular,
\[
\sqrt N(\widehat\theta-\theta_0)=J_N^{-1}N^{-1/2}\sum\nolimits_{v=1}^V\sum\nolimits_{i=1}^{n_v}\xi_{v,i}+o_p(1),\quad V_N^{-1/2}\sqrt N(\widehat\theta-\theta_0)\xrightarrow{d}\mathcal N(0,I_{1+d_x}).
\]
Moreover, $\widehat J_N-J_N=o_p(1)$, $\widehat\Omega_N-\Omega_N=o_p(1)$, and $\widehat V_N-V_N=o_p(1)$. Consequently, for every fixed nonzero $c\in\mathbb R^{1+d_x}$,
$
\sqrt N\,c'(\widehat\theta-\theta_0)/\sqrt{c'\widehat V_N c}\xrightarrow{d}\mathcal N(0,1).
$
Let $\widehat\theta^G$ denote the pooled NPL estimator based on the true adjacency matrices. Then $\sqrt N(\widehat\theta-\widehat\theta^G)=o_p(1)$.
\end{corollary}

The pooled conditions require full-rank variation in own covariates and network-weighted equilibrium choice probabilities, positive definiteness of the pooled score covariance matrix, and nonsingularity of the pooled NPL Jacobian. Unlike the single-network conditions, these requirements need not hold separately within each network.

\section{Monte Carlo Simulations}
\label{sec:monte_carlo}

This section evaluates the finite-sample performance of the proposed estimators via Monte Carlo simulations. First, I examine performance under three ego-sample growth rates: slower than, proportional to, and faster than $\sqrt n$. Second, under the faster-growth design, I compare estimates of the utility parameter obtained under alternative network representations.

For every network size $n\in\{250,500,1{,}000\}$, I draw $X_i\sim\mathcal N(-0.5,1)$ and $\nu_i\sim\mathcal N(0,1)$ independently of each other and across agents, and let $Z_i=X_i$ and $A_i=0.8X_i+0.5\nu_i$. I set $\gamma_0=-1.5$, $\beta_0=2$, and $\alpha_0=1.5$. The parameter spaces are $\Gamma=[-5,2]$ and $\Theta_c=[-2.5,2.5]\times[-5,5]$ for $\theta=(\alpha,\beta)'$. Conditional on the agent-specific variables, I draw
\[
G_{ij}\sim\operatorname{Bernoulli}(\pi_{ij}),
\qquad
\pi_{ij}
=
\Lambda\left(
\gamma_0|Z_i-Z_j|+A_i+A_j
\right),
\]
independently across unordered dyads $i<j$, and set $G_{ji}=G_{ij}$ and $G_{ii}=0$. Let $p_n^*=(p_{n,1}^*,\ldots,p_{n,n}^*)'$ denote the unique equilibrium conditional choice-probability vector such that, for every $i=1,\dots, n,$
\[
p_{n,i}^*
=
\Phi\left(
\beta_0X_i
+
\alpha_0\sum\nolimits_{j=1}^n
\bar G_{ij}p_{n,j}^*
\right),
\]
where $\Phi$ is the standard normal cumulative distribution function. Conditional on $(X^{(n)},G^{(n)})$, I draw the observed  choices independently as $ Y_{n,i}\sim\operatorname{Bernoulli}(p_{n,i}^*). $ Since $|\alpha_0|\sup_{t\in \mathbb R}\Phi'(t) = 1.5/\sqrt{2\pi} <1,$ the equilibrium mapping is a contraction.

For every $n$, I consider three choices of $m_n$,
\[
m_n=\left\lceil 3n^{0.4}\right\rceil,\qquad
m_n=\left\lceil 3n^{0.5}\right\rceil,\qquad
m_n=\left\lceil 3n^{0.6}\right\rceil,
\]
where $\lceil\cdot\rceil$ denotes the ceiling function. They satisfy $m_n/\sqrt n\to0$, $m_n/\sqrt n\to3$, and $m_n/\sqrt n\to\infty$, respectively, while $m_n/n\to0$ in all three cases. In particular, the third satisfies the sufficient sampling-rate condition in \Cref{asm:ego_growth_inference}. For each $n$, I draw the three ego samples independently, each uniformly without replacement from $\{1,\ldots,n\}$. Within each Monte Carlo replication, the agent-specific variables, true network, and outcome vector are held fixed across the three choices of $m_n$. I estimate $\gamma_0$ by tetrad logit, each $A_i$ by anchored-triad logit, construct the estimated hybrid matrix, and estimate $\theta_0=(\alpha_0,\beta_0')'$ by NPL. When the two informative anchored-triad configurations are not both observed for agent $i$, I set $\widehat A_i=0$. The NPL procedure uses six initial probability vectors, with a maximum of 1,000 iterations for each and a stopping tolerance of $10^{-4}$ divided by the number of agents used in estimation. All results are based on $1{,}000$ Monte Carlo replications and include NPL estimates on the boundary of $\Theta_c$.

\begin{table}[!htb]
\centering
\caption{Finite-Sample Performance of the Proposed Estimators}
\label{tab:monte_carlo_proposed}

\begingroup
\fontsize{10.5bp}{12.6bp}\selectfont
\setlength{\tabcolsep}{2.25pt}
\newcommand{\tripleheader}{%
  \begin{tikzpicture}[baseline=(current bounding box.center)]
    \path[use as bounding box] (0,0) rectangle (2.10,0.78);
    \draw[line width=0.4pt] (0,0.78) -- (2.10,0.39);
    \draw[line width=0.4pt] (0,0.78) -- (2.10,0);
    \node[anchor=north east,inner sep=0pt,outer sep=0pt]
      at (2.03,0.75) {$m_n$};
    \node[anchor=east,inner sep=0pt,outer sep=0pt]
      at (2.03,0.25) {$n$};
    \node[anchor=south west,inner sep=0pt,outer sep=0pt]
      at (0.03,0.02) {Stat.};
  \end{tikzpicture}%
}
\begin{tabular*}{\textwidth}{@{\extracolsep{\fill}}cl*{9}{c}@{}}
\toprule
& &
\multicolumn{3}{c}{$m_n=\lceil 3n^{0.4}\rceil$}
&
\multicolumn{3}{c}{$m_n=\lceil 3n^{0.5}\rceil$}
&
\multicolumn{3}{c}{$m_n=\lceil 3n^{0.6}\rceil$}
\\
\cmidrule(lr){3-5}\cmidrule(lr){6-8}\cmidrule(lr){9-11}
& \multirow{2}{*}{\tripleheader} & 28 & 37 & 48 & 48 & 68 & 95 & 83 & 125 & 190 \\
Param. & & 250 & 500 & 1,000 & 250 & 500 & 1,000 & 250 & 500 & 1,000 \\
\midrule
\multirow{3}{*}{$\gamma_0$} & Bias & -0.064 & -0.043 & -0.026 & -0.015 & -0.004 & 0.000 & -0.004 & -0.004 & 0.002 \\
 & RMSE & 0.442 & 0.317 & 0.227 & 0.222 & 0.157 & 0.111 & 0.127 & 0.081 & 0.052 \\
 & 95\% Cov. & 0.992 & 0.986 & 0.982 & 0.982 & 0.969 & 0.963 & 0.973 & 0.963 & 0.960 \\
\addlinespace
\multirow{4}{*}{$A_i$} & Bias & 0.386 & 0.309 & 0.250 & 0.243 & 0.181 & 0.135 & 0.151 & 0.105 & 0.069 \\
 & RMSE & 0.955 & 0.900 & 0.847 & 0.842 & 0.773 & 0.704 & 0.728 & 0.646 & 0.564 \\
 & 95\% Cov. & 0.933 & 0.940 & 0.943 & 0.943 & 0.944 & 0.947 & 0.946 & 0.947 & 0.948 \\
 & Success rate & 0.729 & 0.788 & 0.832 & 0.833 & 0.876 & 0.908 & 0.898 & 0.929 & 0.953 \\
\addlinespace
\multirow{4}{*}{$\pi_{ij}$} & Bias & 0.055 & 0.037 & 0.026 & 0.026 & 0.015 & 0.009 & 0.011 & 0.006 & 0.003 \\
 & RMSE & 0.147 & 0.125 & 0.108 & 0.107 & 0.088 & 0.071 & 0.077 & 0.060 & 0.046 \\
 & 95\% Cov. & 0.935 & 0.939 & 0.942 & 0.941 & 0.943 & 0.945 & 0.944 & 0.946 & 0.947 \\
 & Success rate & 0.532 & 0.622 & 0.692 & 0.694 & 0.768 & 0.825 & 0.806 & 0.863 & 0.907 \\
\addlinespace
\multirow{3}{*}{$\beta_0$} & Bias & -0.009 & -0.038 & -0.037 & 0.013 & -0.009 & -0.006 & 0.039 & 0.012 & 0.011 \\
 & RMSE & 0.251 & 0.173 & 0.126 & 0.250 & 0.167 & 0.119 & 0.254 & 0.167 & 0.118 \\
 & 95\% Cov. & 0.928 & 0.913 & 0.907 & 0.945 & 0.938 & 0.945 & 0.953 & 0.952 & 0.949 \\
\addlinespace
\multirow{3}{*}{$\alpha_0$} & Bias & 0.131 & 0.085 & 0.059 & 0.077 & 0.040 & 0.023 & 0.051 & 0.022 & 0.011 \\
 & RMSE & 0.277 & 0.181 & 0.125 & 0.239 & 0.155 & 0.107 & 0.227 & 0.147 & 0.104 \\
 & 95\% Cov. & 0.927 & 0.914 & 0.908 & 0.948 & 0.941 & 0.942 & 0.947 & 0.949 & 0.952 \\
\bottomrule
\end{tabular*}

\endgroup
\par\vspace{0.4\baselineskip}
\begin{minipage}{\textwidth}
\footnotesize
\justifying
\setlength{\parindent}{0pt}
\textit{Notes:} The simulation uses 1,000 Monte Carlo replications. Bias, RMSE, and 95\% Cov.\ denote mean bias, root mean squared error, and the empirical coverage rate of nominal 95\% confidence intervals, respectively. The success rates for $A_i$ and $\pi_{ij}$ are the proportions of agents with finite anchored-triad maximizers and dyads in which both agents have such maximizers, respectively. Bias and RMSE of $\widehat A_i$ and $\widehat\pi_{ij}$ are computed over all agents and dyads, respectively, whereas coverage is computed over successful estimates with valid variance estimates. Confidence intervals for $\pi_{ij}$ are obtained by transforming Wald intervals on the link-index scale through $\Lambda$.
\end{minipage}
\end{table}

\Cref{tab:monte_carlo_proposed} reports the performance of the proposed estimators. For $\widehat\gamma$, $\widehat A_i$, and $\widehat\pi_{ij}$, bias generally moves toward zero and RMSE declines as the ego sample grows. The success rates for $\widehat A_i$ and $\widehat\pi_{ij}$ also increase, as more sampled egos make informative anchored-triad configurations more likely to be observed. Coverage for $\gamma_0$ is conservative with smaller ego samples but approaches the nominal level as $m_n$ increases. For $A_i$ and $\pi_{ij}$, the conditional coverage rates are generally close to the nominal level.

The utility-parameter results highlight the role of the ego-sample growth rate. Bias generally moves toward zero, and RMSE declines with $n$ under all three sampling rules, whereas coverage differs more sharply across them. Under $m_n=\lceil3n^{0.4}\rceil$, coverage for $\beta_0$ deteriorates as $n$ increases, while the square-root growth rule yields better coverage. Under $m_n=\lceil3n^{0.6}\rceil$, coverage for both utility parameters is close to the nominal level at the two larger network sizes. Consistent with \Cref{thm:utility_parameter_estimation}, $m_n/\sqrt n\to\infty$ makes network-estimation error asymptotically negligible for root-$n$ inference under the maintained regularity conditions.

\begin{table}[!htb]
\centering
\caption{Finite-Sample Performance under Alternative Network Representations}
\label{tab:monte_carlo_benchmarks}
\begingroup
\fontsize{10.5bp}{12.6bp}\selectfont
\setlength{\tabcolsep}{2.85pt}
\begin{tabular*}{\textwidth}{@{\extracolsep{\fill}}ll*{6}{c}@{}}
\toprule
& &
\multicolumn{2}{c}{$m_n=83,\;n=250$} &
\multicolumn{2}{c}{$m_n=125,\;n=500$} &
\multicolumn{2}{c}{$m_n=190,\;n=1{,}000$} \\
\cmidrule(lr){3-4}
\cmidrule(lr){5-6}
\cmidrule(lr){7-8}
Method & Stat.
& $\beta_0$ & $\alpha_0$
& $\beta_0$ & $\alpha_0$
& $\beta_0$ & $\alpha_0$ \\
\midrule
\multirow{3}{*}{\makecell[l]{True\\network}} & Bias & 0.059 & 0.043 & 0.024 & 0.016 & 0.018 & 0.008 \\
 & RMSE & 0.260 & 0.225 & 0.168 & 0.146 & 0.119 & 0.104 \\
 & 95\% Cov. & 0.958 & 0.950 & 0.957 & 0.952 & 0.945 & 0.954 \\
\addlinespace
\multirow{3}{*}{\makecell[l]{Estimated hybrid\\network}} & Bias & 0.039 & 0.051 & 0.012 & 0.022 & 0.011 & 0.011 \\
 & RMSE & 0.254 & 0.227 & 0.167 & 0.147 & 0.118 & 0.104 \\
 & 95\% Cov. & 0.953 & 0.947 & 0.952 & 0.949 & 0.949 & 0.952 \\
\addlinespace
\multirow{3}{*}{\makecell[l]{Estimated \\link-probability\\matrix}} & Bias & 0.018 & 0.065 & 0.001 & 0.026 & 0.007 & 0.013 \\
 & RMSE & 0.252 & 0.233 & 0.168 & 0.149 & 0.118 & 0.104 \\
 & 95\% Cov. & 0.943 & 0.948 & 0.949 & 0.944 & 0.948 & 0.952 \\
\addlinespace
\multirow{3}{*}{\makecell[l]{Estimated hybrid\\without $A^{(n)}$}} & Bias & -0.007 & 0.148 & -0.046 & 0.156 & -0.058 & 0.176 \\
 & RMSE & 0.243 & 0.278 & 0.166 & 0.224 & 0.126 & 0.211 \\
 & 95\% Cov. & 0.934 & 0.923 & 0.921 & 0.853 & 0.892 & 0.674 \\
\addlinespace
\multirow{3}{*}{\makecell[l]{Ego-induced\\subnetwork}} & Bias & 0.170 & 0.098 & 0.092 & 0.051 & 0.073 & 0.033 \\
 & RMSE & 0.541 & 0.407 & 0.403 & 0.324 & 0.318 & 0.261 \\
 & 95\% Cov. & 0.971 & 0.974 & 0.964 & 0.960 & 0.949 & 0.944 \\
\bottomrule
\end{tabular*}

\endgroup
\par\vspace{0.4\baselineskip}
\begin{minipage}{\textwidth}
\footnotesize
\justifying
\setlength{\parindent}{0pt}
\textit{Notes:} The simulation uses 1,000 Monte Carlo replications with $m_n=\lceil3n^{0.6}\rceil$. Bias, RMSE, and 95\% Cov.\ are defined as in \Cref{tab:monte_carlo_proposed}. The first three methods use $G^{(n)}$, $\widehat\Pi^{(n)}$, and $\widehat\pi^{(n)}$, respectively. Estimated hybrid without $A^{(n)}$ retains observed link statuses and uses them to fit a dyadic logit with an intercept and $|Z_i-Z_j|$ but without agent-specific degree heterogeneity, then replaces unobserved link statuses with the fitted probabilities. Ego-induced subnetwork restricts estimation to sampled egos and the corresponding submatrix of $G^{(n)}$. All methods use the same NPL procedure and analytic variance formula, with $m_n$ in place of $n$ under the ego-induced subnetwork. 
\end{minipage}
\end{table}

To assess the finite-sample cost of partial network observation, I fix $m_n=\lceil3n^{0.6}\rceil$ and compare the performance of the utility-parameter estimator across alternative network representations. The fully observed true network provides an infeasible benchmark, while the remaining specifications vary how the missing links and nonsampled agents are treated.

\Cref{tab:monte_carlo_benchmarks} shows that the proposed estimated hybrid network closely tracks the true-network benchmark in RMSE and coverage. The estimated link-probability matrix, which replaces both observed and unobserved link statuses with their estimated conditional probabilities, performs similarly. Thus, using fitted link probabilities alone entails little finite-sample loss, while retaining observed ego-incident link statuses provides limited additional gains in the reported simulations.

When conditional link probabilities are instead estimated by a dyadic logit that excludes agent-specific degree heterogeneity, the utility-parameter estimates exhibit persistent bias and deteriorating coverage as $n$ increases. Thus, ignoring degree heterogeneity in link formation can materially distort estimation and inference.

Estimation based on the ego-induced subnetwork discards information from agents outside the ego sample and changes the network-weighted averages entering the payoff indices. The resulting estimates exhibit modest bias and near-nominal coverage but substantially larger RMSE than those based on the estimated hybrid network.

\Cref{tab:monte_carlo_proposed_multiple_networks} shows that pooling five independent networks improves the precision of the common link-surplus parameter $\gamma_0$, while the RMSEs of $\widehat A_i$ and $\widehat\pi_{ij}$ change little. Pooling also reduces the RMSEs of the utility-parameter estimates, but coverage is substantially lower than in the single-network experiments under $m_n=\lceil3n^{0.4}\rceil$ and generally lower under $m_n=\lceil3n^{0.5}\rceil$. This pattern suggests that pooling reduces sampling variability without proportionately reducing the bias induced by network estimation. Under $m_n=\lceil3n^{0.6}\rceil$, coverage remains close to the nominal level. \Cref{tab:monte_carlo_benchmarks_multiple_networks} yields conclusions similar to the single-network benchmarks, with the estimated hybrid network closely tracking the true-network benchmark under the faster-growth design, consistent with \Cref{cor:utility_independent_networks}.

Together, the simulations show that the proposed estimator closely tracks the true-network benchmark in RMSE and coverage under the sampling rule satisfying $m_n/\sqrt n\to\infty$. The results also illustrate the importance of accounting for agent-specific degree heterogeneity and retaining information from nonsampled agents.

\section{Empirical Application}
\label{sec:app}

This section uses the microfinance diffusion data of \citet{banerjee2013diffusion} to compare link-formation and utility-parameter estimates obtained using true and egocentric network data. 

\citet{banerjee2013diffusion} study the diffusion of a microfinance program introduced by Bharatha Swamukti Samsthe (BSS) in 43 villages in Karnataka, India. The data combine household microfinance participation and socioeconomic characteristics with network nominations covering twelve types of social and economic relationships. 

I define an undirected link between two households if either reports a relationship with the other and restrict each village network to its largest connected component. For this exercise, I treat the resulting 43 recorded networks as separate true-network benchmarks. The outcome is household microfinance participation. I use six household characteristics also available in the original study: private electricity, latrine ownership, beds, rooms, household size, and leader status, an indicator for whether the household contains an individual predesignated by BSS as a leader. These characteristics enter the utility specification directly, while their pairwise absolute differences enter the link-formation model.

\begin{table}[!htbp]
\centering
\caption{Summary Statistics for Microfinance Participation and Covariates}
\label{tab:application_summary}
\begingroup
\fontsize{10.5bp}{12.6bp}\selectfont
\setlength{\tabcolsep}{4pt}
\begin{tabularx}{\linewidth}{@{}Xccc@{\hspace{2.5em}}ccc@{}}
\toprule
& \multicolumn{3}{c}{All households} & \multicolumn{3}{c}{Sampled egos} \\
\cmidrule(lr){2-4}\cmidrule(lr){5-7}
Variable & Mean & Std. dev. & Median & Mean & Std. dev. & Median \\
\midrule
Microfinance participation & 0.184 & 0.387 & 0.000 & 0.191 & 0.393 & 0.000 \\
Private electricity & 0.628 & 0.483 & 1.000 & 0.627 & 0.484 & 1.000 \\
Latrine ownership & 0.273 & 0.446 & 0.000 & 0.276 & 0.447 & 0.000 \\
Beds & 0.874 & 1.424 & 0.000 & 0.881 & 1.600 & 0.000 \\
Rooms & 2.367 & 1.327 & 2.000 & 2.375 & 1.359 & 2.000 \\
Household size & 4.776 & 2.218 & 4.000 & 4.827 & 2.335 & 4.000 \\
Leader & 0.125 & 0.331 & 0.000 & 0.130 & 0.337 & 0.000 \\
\bottomrule
\end{tabularx}

\endgroup
\par\vspace{0.4\baselineskip}
\begin{minipage}{\textwidth}
\footnotesize
\justifying
\setlength{\parindent}{0pt}
\textit{Notes:} Statistics are reported for 9,126 households in the largest connected components of 43 village networks and for 3,208 sampled egos selected uniformly without replacement within each network. The true networks contain 44,367 undirected links. Degrees are calculated before egocentric sampling, with means and medians of 9.723 and 8 among all households and 9.690 and 8 among sampled egos, respectively.
\end{minipage}
\end{table}

After constructing the true networks, I draw $m_v=\lceil3n_v^{0.6}\rceil$ sampled egos uniformly without replacement from each network $v$ with $n_v$ households, matching the above-root-$n$ design in \Cref{sec:monte_carlo}. This yields 3,208 sampled egos in total, and the resulting 43 ego sets are held fixed for the main empirical analysis. Under this design, link statuses are observed for 56.8 percent of within-network dyads, while the remaining 43.2 percent are treated as unobserved. Outcomes and covariates remain observed for all households. \Cref{tab:application_summary} shows that the sampled egos have household characteristics similar to those of the full analysis sample.

\begin{table}[!htb]
\centering
\caption{Link-Formation Estimates with True and Egocentric Network Data}
\label{tab:application_link_formation}
\begingroup
\fontsize{10.5bp}{12.6bp}\selectfont
\setlength{\tabcolsep}{4pt}
\begin{tabularx}{\linewidth}{@{}Xccc@{\hspace{2.5em}}ccc@{}}
\toprule
& \multicolumn{3}{c}{True network data} & \multicolumn{3}{c}{Egocentric network data} \\
\cmidrule(lr){2-4}\cmidrule(lr){5-7}
Variable & Estimate & Std. error & $z$ & Estimate & Std. error & $z$ \\
\midrule
Private electricity & -0.296 & 0.013 & -22.331 & -0.267 & 0.041 & -6.469 \\
Latrine ownership & -0.302 & 0.014 & -21.861 & -0.249 & 0.042 & -5.998 \\
Beds & -0.094 & 0.007 & -12.760 & -0.082 & 0.023 & -3.610 \\
Rooms & -0.036 & 0.007 & -5.372 & -0.072 & 0.021 & -3.473 \\
Household size & -0.020 & 0.004 & -4.711 & -0.030 & 0.013 & -2.209 \\
Leader & -0.071 & 0.020 & -3.483 & 0.022 & 0.062 & 0.360 \\
\bottomrule
\end{tabularx}
\endgroup
\par\vspace{0.4\baselineskip}
\begin{minipage}{\linewidth}
\footnotesize
\justifying
\setlength{\parindent}{0pt}
\textit{Notes:} The link-formation variables are absolute differences in the corresponding household characteristics. A negative coefficient indicates homophily along the corresponding characteristic, conditional on agent-specific degree heterogeneity. Both columns use tetrad logit following \citet{graham2017econometric}. The true-network estimates use all eligible tetrads within each true network, whereas the egocentric estimates use only tetrads composed of sampled egos. Standard errors are the analytic tetrad-logit standard errors. Anchored-triad maximizers are finite for 62.6 percent of households outside the ego samples, with $\widehat A_i$ set to zero when a finite maximizer does not exist. 
\end{minipage}
\end{table}

\Cref{tab:application_link_formation} compares tetrad-logit estimates obtained from all eligible within-village tetrads with those obtained from tetrads composed entirely of sampled egos. The coefficients on the five non-leader characteristics are negative and statistically significant at the 5 percent level in both cases, indicating homophily along these characteristics conditional on agent-specific degree heterogeneity. The egocentric estimates have larger standard errors, consistent with the smaller number of tetrads used in estimation. The leader coefficient, in contrast, is negative and statistically significant under the true-network benchmark but is close to zero and statistically insignificant under egocentric sampling. The egocentric link-formation estimates, together with the anchored-triad estimates of household-specific degree heterogeneity, are then used to estimate conditional link probabilities. The resulting estimated hybrid adjacency matrices retain observed link statuses and replace only unobserved within-village entries with their estimated conditional probabilities.

\begin{table}[!htb]
\centering
\caption{Microfinance Participation with True and Estimated Hybrid Networks}
\label{tab:application_peer_effects}
\begingroup
\fontsize{10.5bp}{12.6bp}\selectfont
\setlength{\tabcolsep}{4.25pt}
\begin{tabular*}{\textwidth}{@{\extracolsep{\fill}}l*{4}{c}@{}}
\toprule
& \multicolumn{2}{c}{No village fixed effects} & \multicolumn{2}{c}{Village fixed effects} \\
\cmidrule(lr){2-3}\cmidrule(lr){4-5}
Variable & True & Estimated hybrid & True & Estimated hybrid \\
\midrule
Endogenous interaction & 1.303*** & 1.037*** & 1.902*** & 2.016*** \\
 & (0.275) & (0.363) & (0.277) & (0.499) \\
\addlinespace
Private electricity & -0.206*** & -0.218*** & -0.204*** & -0.215*** \\
 & (0.034) & (0.034) & (0.035) & (0.035) \\
\addlinespace
Latrine ownership & -0.144*** & -0.150*** & -0.212*** & -0.220*** \\
 & (0.038) & (0.039) & (0.041) & (0.042) \\
\addlinespace
Beds & -0.043*** & -0.046*** & -0.043*** & -0.046*** \\
 & (0.014) & (0.014) & (0.015) & (0.016) \\
\addlinespace
Rooms & -0.053*** & -0.055*** & -0.040*** & -0.041*** \\
 & (0.014) & (0.014) & (0.015) & (0.015) \\
\addlinespace
Household size & 0.074*** & 0.077*** & 0.075*** & 0.077*** \\
 & (0.007) & (0.007) & (0.008) & (0.007) \\
\addlinespace
Leader & 0.241*** & 0.244*** & 0.264*** & 0.267*** \\
 & (0.044) & (0.045) & (0.045) & (0.046) \\
\addlinespace
Constant & -1.235*** & -1.174*** & -1.337*** & -1.356*** \\
 & (0.068) & (0.083) & (0.089) & (0.134) \\
\midrule
Observations & 9,126 & 9,126 & 9,126 & 9,126 \\
Villages & 43 & 43 & 43 & 43 \\
\bottomrule
\end{tabular*}

\endgroup
\par\vspace{0.4\baselineskip}
\begin{minipage}{\linewidth}
\footnotesize
\justifying
\setlength{\parindent}{0pt}
\textit{Notes:} Endogenous interaction refers to the coefficient $\alpha$ in the payoff index. The estimated hybrid adjacency matrices retain observed link statuses and replace the remaining entries with estimated conditional link probabilities. Both hybrid specifications use the same egocentric link-formation estimates. Standard errors in parentheses are computed using the pooled analytic variance estimator in \Cref{cor:utility_independent_networks}. $^{*}p<0.10$, $^{**}p<0.05$, and $^{***}p<0.01$.
\end{minipage}
\end{table}

I treat microfinance participation as a binary choice, assume that the private payoff shocks follow a standard normal distribution, and estimate the utility parameters by NPL using either the true or the estimated hybrid networks. I use $\Gamma=[-5,2]^6$ and $\Theta_c=[-2.5,2.5]\times[-5,5]^{d_x}$. \Cref{tab:application_peer_effects} reports estimates without and with village fixed effects, for which $d_x=7$ and $d_x=49$, respectively. Within each specification, the outcomes, covariates, and payoff specification are held fixed, while the row-normalized network representation used to average equilibrium participation probabilities differs. The endogenous-interaction estimate is positive and statistically significant in all four specifications. Without village fixed effects, it is 1.303 using the true networks and 1.037 using the estimated hybrid networks. With village fixed effects, the corresponding estimates are 1.902 and 2.016. The coefficients on the household characteristics are also similar across the two networks.

The standard error of the endogenous-interaction estimate increases from 0.275 to 0.363 without village fixed effects and from 0.277 to 0.499 with village fixed effects. The standard error of the constant also increases, while those of the household characteristics change little. Relative to the true-network benchmark, the interaction estimate differs by approximately 20 percent without village fixed effects and 6 percent with village fixed effects. Across $100$ additional draws of the ego samples, holding the true networks, outcomes, and covariates fixed, the endogenous-interaction estimates have a mean of 1.161 and a standard deviation of 0.153 without village fixed effects. With village fixed effects, the corresponding mean and standard deviation are 2.143 and 0.308. Thus, the estimated hybrid networks yield similar household-characteristic estimates and preserve the positive and statistically significant endogenous-interaction estimates, although the magnitude and precision of the latter are more sensitive to partial network observation.

\section{Conclusion}
\label{sec:conclusion}

This paper develops methods for identifying and estimating social interactions in binary-choice games with egocentric network data. Tetrad and anchored-triad comparisons identify the dyadic surplus function and each fixed agent's degree heterogeneity, respectively, allowing conditional link probabilities to replace unobserved link statuses in an oracle hybrid adjacency matrix. The resulting equilibrium restrictions asymptotically identify the utility parameter.

The NPL estimator based on the estimated hybrid adjacency matrix is consistent and first-order equivalent to its true-network counterpart under the stated regularity conditions when $m_n/\sqrt{n}\to\infty$. Thus, a vanishing ego-sampling fraction can suffice for root-$n$ inference. Simulations and a microfinance application examine the performance of the proposed estimator. Extensions to sparse networks and more general sampling designs are left for future research.

\section*{Acknowledgements}

This paper is based on the first chapter of my doctoral dissertation,
\textit{Identification and Estimation of Discrete Choice Models with Spillovers Using Partial Network Data}. I am deeply grateful to Daniel Millimet, Hao Dong, and Ömer Özak for their guidance. I thank Victor Aguirregabiria, Yonghong An, Francis Annan, Julian Ashwin, Eric Auerbach, Vincent Boucher, Jiafeng Chen, Xiaohong Chen, Anne Fitzpatrick, Wayne Yuan Gao, Hidehiko Ichimura, Michael Leung, Yuhei Miyauchi, Ismael Mourifi\'e, Nathaniel Pattison, Tim Salmon, Xun Tang, Matthew
Thirkettle, Rui Wang, Yike Wang, Haiqing Xu, and Wan Zhang, as well as
participants at Network Science in Economics 2026, ESWC 2025, ASSA 2025,
GLO-JOPE 2024, NEUDC 2024, NASMES 2024, AMES 2024, TEXPOP 2024, Texas Camp
Econometrics 2024, SEA 2023, WashU Graduate Student Conference 2023, MEG 2023,
and seminars at Baruch College, UT Arlington, and Western Illinois University.
Financial support from the Cobb Fellowship, the Graduate Fellowship in
Computational Science and Engineering, and the Dean's Dissertation Fellowship
at Southern Methodist University is gratefully acknowledged. OpenAI's ChatGPT and Codex were used for language editing, LaTeX formatting, and assistance with the implementation and debugging of the replication code. All errors are mine.

\onehalfspacing
\numberwithin{equation}{section}
\numberwithin{table}{section}
\renewcommand{\theHequation}
    {appendix.\Alph{section}.\arabic{equation}}

\section*{Appendix}
\appendix
\section{Proofs for Sections \ref{sec:model} and \ref{sec:identification}}
\label{app:model_identification}
\begin{proof} [Proof of \Cref{thm:equilibrium_existence}]
    Since $F_\varepsilon$ takes values in $[0,1]$, $\Psi_n(\cdot;\theta_0)$ maps $[0,1]^n$ into itself. Under \Cref{asm:dgp}(i), $F_\varepsilon$ is globally Lipschitz with constant $\|f_\varepsilon\|_\infty$. For any $p,q\in[0,1]^n$, global Lipschitz continuity of $F_\varepsilon$ and \Cref{asm:dgp}(ii) yield 
    \[ \left|\Psi_{n,i}(p;\theta_0)-\Psi_{n,i}(q;\theta_0)\right|\leq|\alpha_0|\,\|f_\varepsilon\|_\infty\sum\nolimits_{j=1}^n\bar G_{ij}|p_j-q_j|\leq(1-\kappa)\|p-q\|_\infty, \] 
Thus, $\Psi_n(\cdot;\theta_0)$ is a contraction, and Banach's fixed-point theorem implies a unique fixed point. Under \Cref{asm:dgp}(i), the strategies in \eqref{eq:strategy} are mutual best responses, and continuity of $F_\varepsilon$ implies that equality in \eqref{eq:strategy} has probability zero. Hence, $(s_{n,i}^*)_{i=1}^n$ is unique componentwise $F_\varepsilon$-almost surely.
 \end{proof}

\begin{lemma}[Recovery under egocentric sampling]
\label{lem:egocentric_recovery}
Suppose \Cref{asm:link,asm:egocentric_sampling} hold. The following constructions yield weak convergence as $m_n\to\infty$:
\begin{itemize}
    \item[(i)] Group the sampled egos in $\mathcal M_n$ into disjoint tetrads, leaving at most three egos unused. The empirical distribution of $(S_{ij,k\ell},Z_i,Z_j,Z_k,Z_\ell)$ over these tetrads converges weakly in probability to its law for four distinct generic agents.
    \item[(ii)] For each fixed $i\in\mathbb N$, group the sampled egos in $\mathcal M_n\setminus\{i\}$ into disjoint pairs, leaving at most one ego unused. Conditional on almost every realization of $(Z_i,A_i)$, the empirical distribution of $(S_{i,jk},Z_j,Z_k)$ over the resulting anchored triads converges weakly in probability to its conditional law.
\end{itemize}
\end{lemma}

\begin{proof}[Proof of \Cref{lem:egocentric_recovery}]
Form the groups in (i) and (ii) using only the sampled indices. Conditional on $\mathcal M_n$, the tetrad observations in (i) are i.i.d. with the stated law, since disjoint tetrads involve independent agent primitives and dyadic shocks. Similarly, conditional on $(Z_i,A_i,\mathcal M_n)$, the anchored-triad observations in (ii) are i.i.d. with the stated conditional law.

For either collection, let $\widehat P$ denote its empirical distribution, $P$ its (possibly conditional) law, and $b$ the number of groups. Set $\mathcal C=\sigma(\mathcal M_n)$ in (i) and $\mathcal C=\sigma(Z_i,A_i,\mathcal M_n)$ in (ii). For every bounded continuous function $f$, conditional independence yields
$
\mathbb E\![(\int f\,d\widehat P-\int f\,dP)^2\mid \mathcal C]=\frac{\operatorname{Var}(f(T_1)\mid\mathcal C)}{b}\leq\frac{\|f\|_\infty^2}{b},$
where $T_1$ is the first observation in the collection. Since $b=\lfloor m_n/4\rfloor$ in (i) and $b\geq\lfloor(m_n-1)/2\rfloor$ in (ii), both counts diverge. The bound therefore implies weak convergence of the empirical distributions in conditional probability. Since the bound is uniform in $\mathcal M_n$, integrating out $\mathcal M_n$ establishes both conclusions.
\end{proof}

\begin{proof}[Proof of \Cref{thm:theta_identification}]
For brevity, write $d_i^H\equiv d_i(H)$ for any symmetric nonnegative matrix $H$, $d_i^G\equiv d_i(G^{(n)})$, $d_i^\Pi\equiv d_i(\Pi_0^{(n)})$, and $\mu_n^\Pi(\theta)\equiv\mu_n(\theta;\Pi_0^{(n)})$ for $\theta\in\Theta_c$.

\emph{Step 1: Control of low-degree agents.}
Let $D_i\equiv\mathbb E[G_{ij}\mid Z_i,A_i]$ and $H\in\{G^{(n)},\Pi_0^{(n)}\}$. By \Cref{asm:link}, $D_i\in(0,1)$ almost surely. Hence, $\Pr(D_1<2t)\to0$ as $t\downarrow0$.

Conditional on $(Z_i,A_i,\mathcal M_n)$, the off-diagonal entries in row $i$ of $H$ are independent, take values in $[0,1]$, and have common mean $D_i$ by \Cref{asm:link,asm:egocentric_sampling}. Thus, $d_i^H$ has conditional mean $(n-1)D_i$ and variance at most $(n-1)D_i$. For every $t>0$, conditional Chebyshev's inequality on $\{D_i\geq2t\}$ gives
\begin{align*}
&\Pr\!\left(d_i^H<(n-1)t\,\middle|\,Z_i,A_i,\mathcal M_n\right)\\
\leq~&\mathbf 1\{D_i<2t\}+\mathbf 1\{D_i\geq2t\}\Pr\!\left(|d_i^H-(n-1)D_i|>(n-1)(D_i-t)\,\middle|\,Z_i,A_i,\mathcal M_n\right)\\
\leq~&\mathbf 1\{D_i<2t\}+2((n-1)t)^{-1}.
\end{align*}

Define $L_n^H(t)\equiv n^{-1}\sum\nolimits_{i=1}^n\mathbf 1\{d_i^H<(n-1)t\}$. For fixed $t>0$, the preceding bound, Markov's inequality, and the law of large numbers imply
\begin{equation}
\label{eq:theta_proof_degree_truncation}
L_n^H(t)\leq\frac1n\sum\nolimits_{i=1}^n\mathbf 1\{D_i<2t\}+o_p(1)=\Pr(D_1<2t)+o_p(1).
\end{equation}
For $t_n=(n-1)^{-1/2}$, the same bound gives $\mathbb E[L_n^H(t_n)]\leq\Pr(D_1<2t_n)+2((n-1)t_n)^{-1}\to0$. Hence, agents with degrees below $(n-1)t_n$ constitute a vanishing fraction under either network:
\begin{equation}
\label{eq:theta_proof_small_degrees}
L_n^H(t_n)\xrightarrow{p}0,\qquad H\in\{G^{(n)},\Pi_0^{(n)}\}.
\end{equation}

\emph{Step 2: Convergence of equilibrium probabilities.}
Define $q_n^0\equiv\bar G^{(n)}\mu_n^0$, $q_n^\Pi\equiv\bar\Pi_0^{(n)}\mu_n^\Pi(\theta_0)$, and $e_n\equiv(\bar G^{(n)}-\bar\Pi_0^{(n)})\mu_n^\Pi(\theta_0)$. The difference in network-weighted averages of equilibrium choice probabilities satisfies
$
q_n^\Pi-q_n^0=\bar G^{(n)}(\mu_n^\Pi(\theta_0)-\mu_n^0)-e_n.
$
Moreover, the equilibrium equations and global Lipschitz continuity of $F_\varepsilon$ imply $|\mu_{n,i}^\Pi(\theta_0)-\mu_{n,i}^0|=\left|F_\varepsilon(X_i'\beta_0+\alpha_0q_{n,i}^\Pi)-F_\varepsilon(X_i'\beta_0+\alpha_0q_{n,i}^0)\right|\leq\rho_0|q_{n,i}^\Pi-q_{n,i}^0|$, where $\rho_0\equiv|\alpha_0|\lVert f_\varepsilon\rVert_\infty\leq1-\kappa<1$.

To control the differences, for any symmetric nonnegative matrix $H$, define the degree-weighted seminorm $\lVert v\rVert_H^2\equiv\sum\nolimits_{i=1}^n d_i^Hv_i^2$.
By Jensen's inequality and symmetry,
\begin{equation*}
\sum\nolimits_{i=1}^n d_i^H(\bar Hv)_i^2\leq\sum\nolimits_{i=1}^n d_i^H\sum\nolimits_{j=1}^n\bar H_{ij}v_j^2=\sum\nolimits_{i,j=1}^n H_{ij}v_j^2=\sum\nolimits_{i=1}^n d_i^Hv_i^2,
\end{equation*}
or $\lVert \bar{H}v\rVert_H^2 \le \lVert v\rVert_H^2$. The triangle inequality then implies 
$\lVert q_n^\Pi-q_n^0\rVert_{G^{(n)}}
\leq\lVert\bar G^{(n)}(\mu_n^\Pi(\theta_0)-\mu_n^0)\rVert_{G^{(n)}}+\lVert e_n\rVert_{G^{(n)}}\leq\lVert\mu_n^\Pi(\theta_0)-\mu_n^0\rVert_{G^{(n)}}+\lVert e_n\rVert_{G^{(n)}}\leq\rho_0\lVert q_n^\Pi-q_n^0\rVert_{G^{(n)}}+\lVert e_n\rVert_{G^{(n)}}.$ 
Rearranging and using $\rho_0<1$ yield $\lVert q_n^\Pi-q_n^0\rVert_{G^{(n)}}\leq\frac{1}{1-\rho_0}\lVert e_n\rVert_{G^{(n)}}$ and $\lVert\mu_n^\Pi(\theta_0)-\mu_n^0\rVert_{G^{(n)}}\leq\frac{\rho_0}{1-\rho_0}\lVert e_n\rVert_{G^{(n)}}$. Consequently,
\begin{equation}\label{eq:concentration_bound}
    \lVert\mu_n^\Pi(\theta_0)-\mu_n^0\rVert_{G^{(n)}}^2+\lVert q_n^\Pi-q_n^0\rVert_{G^{(n)}}^2\leq\frac{1+\rho_0^2}{(1-\rho_0)^2}\lVert e_n\rVert_{G^{(n)}}^2.
\end{equation}

It remains to bound $\lVert e_n\rVert_{G^{(n)}}^2$. Let $\mathcal F_n$ denote the sigma field generated by the agent primitives, $\mathcal M_n$, and the observed link statuses. Conditional on $\mathcal F_n$, the unobserved link statuses are independent Bernoulli variables with means $\pi_{ij}$, while $\Pi_0^{(n)}$ and $\mu_n^\Pi(\theta_0)$ are fixed.

When $d_i^\Pi>0$, row normalization gives $q_{n,i}^\Pi=(d_i^\Pi)^{-1}\sum_{j=1}^n[\Pi_0^{(n)}]_{ij}\mu_{n,j}^\Pi(\theta_0)$. Hence,
\begin{align*}
d_i^Ge_{n,i}&=\sum\nolimits_{j=1}^nG_{ij}[\mu_{n,j}^\Pi(\theta_0)-q_{n,i}^\Pi]=\sum\nolimits_{j=1}^n(G_{ij}-[\Pi_0^{(n)}]_{ij})[\mu_{n,j}^\Pi(\theta_0)-q_{n,i}^\Pi]\\
&=\sum\nolimits_{j\neq i,\;i,j\notin\mathcal M_n}(G_{ij}-\pi_{ij})[\mu_{n,j}^\Pi(\theta_0)-q_{n,i}^\Pi].
\end{align*}
Conditional on $\mathcal F_n$, the last term has mean zero with variance at most $d_i^\Pi$, since both $\mu_{n,j}^\Pi(\theta_0)$ and $q_{n,i}^\Pi$ belong to $[0,1]$. Moreover, $d_i^G$ has conditional mean $d_i^\Pi$ and variance at most $d_i^\Pi$. For $d_i^\Pi>0$, the preceding identity and $|e_{n,i}|\leq1$ give
$
d_i^G e_{n,i}^2\leq\frac{2(d_i^Ge_{n,i})^2}{d_i^\Pi}\mathbf 1\{d_i^G\geq \frac{d_i^\Pi}{2}\}+\frac{d_i^\Pi}{2}\mathbf 1\{d_i^G< \frac{d_i^\Pi}{2}\}.$ Since conditional Chebyshev's inequality gives $\Pr(d_i^G<d_i^\Pi/2\mid\mathcal F_n)\leq4/d_i^\Pi$, taking conditional expectations yields
$\mathbb E[d_i^Ge_{n,i}^2\mid\mathcal F_n]
\leq\frac{2}{d_i^\Pi}\mathbb E[(d_i^Ge_{n,i})^2\mid\mathcal F_n]+\frac{d_i^\Pi}{2}\Pr\left(d_i^G<\frac{d_i^\Pi}{2}\,\middle|\,\mathcal F_n\right)\leq2+\frac{d_i^\Pi}{2}\frac4{d_i^\Pi}=4.$ When $d_i^\Pi=0$, positivity of $\pi_{ij}$ implies that all link statuses incident to agent $i$ are observed and equal to zero. Hence $d_i^G=0$ and $e_{n,i}=0$. Summing over agents, taking expectations, and applying Markov's inequality therefore give
$
\lVert e_n\rVert_{G^{(n)}}^2=\sum\nolimits_{i=1}^n d_i^Ge_{n,i}^2=O_p(n).
$
The bound in \eqref{eq:concentration_bound} implies
$
\lVert\mu_n^\Pi(\theta_0)-\mu_n^0\rVert_{G^{(n)}}^2+\lVert q_n^\Pi-q_n^0\rVert_{G^{(n)}}^2=O_p(n).
$

Finally, the degree-weighted bounds can be converted into empirical $L_2$ convergence. Both $\mu_n^\Pi(\theta_0)-\mu_n^0$ and $q_n^\Pi-q_n^0$ have coordinates bounded in absolute value by one. For either vector $v$, setting $t_n=(n-1)^{-1/2}$ gives
$
\lVert v\rVert_{2,n}^2
= n^{-1}\sum_{i=1}^n v_i^2\mathbf 1\{d_i^G<(n-1)t_n\}+ n^{-1}\sum_{i=1}^n v_i^2\mathbf 1\{d_i^G\geq(n-1)t_n\}\leq L_n^{G^{(n)}}(t_n)+(n(n-1)t_n)^{-1}\lVert v\rVert_{G^{(n)}}^2=o_p(1).$ The first term converges to zero in probability by \eqref{eq:theta_proof_small_degrees}, while the second is $O_p(n^{-1/2})$ because $\lVert v\rVert_{G^{(n)}}^2=O_p(n)$, as established above. Applying this bound to both difference vectors yields the first conclusion and the convergence needed in Step 3:
\begin{equation}
\label{eq:theta_proof_oracle_approximation}
\lVert\mu_n^\Pi(\theta_0)-\mu_n^0\rVert_{2,n}^2+\lVert q_n^\Pi-q_n^0\rVert_{2,n}^2\xrightarrow{p}0.
\end{equation}

\emph{Step 3: Identification of $\theta_0$.}
First, the rank condition is transferred to the oracle hybrid network. 
Define $R_{n,i}^\Pi\equiv(q_{n,i}^\Pi,X_i')'$. By \eqref{eq:theta_proof_oracle_approximation}, $n^{-1}\sum\nolimits_{i=1}^n\|R_{n,i}^\Pi-R_{n,i}\|^2=o_p(1)$. Moreover, $n^{-1}\sum\nolimits_{i=1}^n(\|R_{n,i}^\Pi\|+\|R_{n,i}\|)^2=O_p(1)$ because the network-weighted averages of equilibrium choice probabilities belong to $[0,1]$ and $\mathbb E\|X_i\|^2<\infty$. For any vector $u$ with $\|u\|=1$, Cauchy--Schwarz therefore gives
\begin{align*}
&\left|\frac{\sum_{i=1}^n\left\{(u'R_{n,i}^\Pi)^2-(u'R_{n,i})^2\right\}}{n}\right|\leq\left(\frac{\sum_{i=1}^n\|R_{n,i}^\Pi-R_{n,i}\|^2}{n}\cdot\frac{\sum_{i=1}^n(\|R_{n,i}^\Pi\|+\|R_{n,i}\|)^2}{n}\right)^{\frac{1}{2}},
\end{align*}
which is $o_p(1)$. Since the bound is uniform over $\|u\|=1$, and the smallest eigenvalue of a symmetric matrix $S$ satisfies $\lambda_{\min}(S)=\inf_{\|u\|=1}u'Su$, \Cref{asm:primitive_utility_identification}(ii) implies
$
\Pr\!\left(\lambda_{\min}\!\left(n^{-1}\sum\nolimits_{i=1}^nR_{n,i}^\Pi (R_{n,i}^{\Pi})'\right)\geq c_R/2\right)\to1.
$

Next, the rank condition is preserved after restricting attention to agents with bounded covariates and sufficiently large degrees. For fixed $K>0$ and $t>0$, define $\mathcal I_n\equiv\{i:\|X_i\|\leq K,\ d_i^\Pi\geq(n-1)t\}$. Since $\|R_{n,i}^\Pi\|^2\leq1+\|X_i\|^2$, for every $\|u\|=1$,
\begin{equation*}
\frac1n\sum\nolimits_{i\notin\mathcal I_n}(u'R_{n,i}^\Pi)^2\leq\frac1n\sum\nolimits_{i=1}^n(1+\|X_i\|^2)\mathbf 1\{\|X_i\|>K\}+(1+K^2)L_n^{\Pi_0^{(n)}}(t).
\end{equation*}
The first term converges in probability to $\mathbb E[(1+\|X_1\|^2)\mathbf 1\{\|X_1\|>K\}]$. Choose $K$ sufficiently large that this expectation is smaller than $c_R/16$. With this $K$ fixed, choose $t$ sufficiently small that $(1+K^2)\Pr(D_1<2t)<c_R/16$, which is possible because $D_1>0$ almost surely. By \eqref{eq:theta_proof_degree_truncation}, the right-hand side is then less than $c_R/4$ with probability approaching one, uniformly over $\|u\|=1$. Subtracting this contribution from the full-sample quadratic form yields
\begin{equation}
\label{eq:theta_proof_restricted_rank}
\Pr\!\left(\lambda_{\min}\!\left(n^{-1}\sum\nolimits_{i\in\mathcal I_n}R_{n,i}^\Pi(R_{n,i}^\Pi)'\right)\geq c_R/4\right)\to1.
\end{equation}

The restricted rank condition is now used to establish uniform separation of equilibrium choice probabilities for parameters away from $\theta_0$. Fix $\delta>0$ and define $\Theta_{c,\delta}\equiv\{\theta\in\Theta_c:\|\theta-\theta_0\|\geq\delta\}$. If $\Theta_{c,\delta}$ is empty, the conclusion follows from the convention $\inf\varnothing=+\infty$. Otherwise, compactness of $\Theta_c$ and uniform contraction ensure continuity of $\mu_n^\Pi(\theta)$ in $\theta$ and measurability of the infima below.

For $\theta\in\Theta_c$, define $v_n(\theta)\equiv\mu_n^\Pi(\theta)-\mu_n^\Pi(\theta_0)$ and $\eta_i(\theta)\equiv X_i'\beta+\alpha(\bar\Pi_0^{(n)}\mu_n^\Pi(\theta))_i$. Since $(\bar\Pi_0^{(n)}\mu_n^\Pi(\theta_0))_i=q_{n,i}^\Pi$, the definitions above imply
\begin{align}\label{eq:bound_1}
(R_{n,i}^\Pi)'(\theta-\theta_0)&=X_i'(\beta-\beta_0)+(\alpha-\alpha_0)q_{n,i}^\Pi \\
 &=X_i'(\beta-\beta_0)+\alpha(\bar\Pi_0^{(n)}\mu_n^\Pi(\theta))_i-\alpha_0q_{n,i}^\Pi-\alpha(\bar\Pi_0^{(n)}v_n(\theta))_i \notag\\
&=\eta_i(\theta)-\eta_i(\theta_0)-\alpha(\bar\Pi_0^{(n)}v_n(\theta))_i. \notag
\end{align}
On the event in \eqref{eq:theta_proof_restricted_rank}, the restricted rank condition gives, uniformly over $\theta\in\Theta_{c,\delta}$,
$
n^{-1}\sum\nolimits_{i\in\mathcal I_n}\{(R_{n,i}^{\Pi})'(\theta-\theta_0)\}^2\geq c_R \|\theta-\theta_0\|^2/4 \geq c_R\delta^2/4.
$
To obtain a lower bound on $\|v_n(\theta)\|_{2,n}^2$, it remains to bound both terms on the right-hand side of \eqref{eq:bound_1}.

First, the payoff-index differences can be bounded by differences in equilibrium choice probabilities. Let $A_c\equiv\sup_{\theta\in\Theta_c}|\alpha|$, $B_c\equiv\sup_{\theta\in\Theta_c}\|\beta\|$, and $M\equiv KB_c+A_c$. Since $\|X_i\|\leq K$ on $\mathcal I_n$ and the network-weighted averages of equilibrium choice probabilities belong to $[0,1]$, $|\eta_i(\theta)|\leq M$ for every $i\in\mathcal I_n$ and $\theta\in\Theta_c$.

Define $a_\delta\equiv\min\{M,\sqrt{c_R}\delta/4\}>0$ and
$b_\delta\equiv\inf_{s,r\in[-M,M],\,|s-r|\geq a_\delta}|F_\varepsilon(s)-F_\varepsilon(r)|$.
$b_\delta>0$ follows from continuity and strict monotonicity of $F_\varepsilon$ on the compact interval $[-M,M]$. For any $i\in\mathcal I_n$ and $\theta\in\Theta_c$, it follows that 
$|\eta_i(\theta)-\eta_i(\theta_0)|^2
\leq a_\delta^2+4M^2\mathbf 1\{|\eta_i(\theta)-\eta_i(\theta_0)|\geq a_\delta\}\leq a_\delta^2+\frac{4M^2}{b_\delta^2}|F_\varepsilon(\eta_i(\theta))-F_\varepsilon(\eta_i(\theta_0))|^2
=a_\delta^2+\frac{4M^2}{b_\delta^2}|v_{n,i}(\theta)|^2,$
where the first inequality uses $|\eta_i(\theta)|\leq M$ for every $\theta\in \Theta_c$. 

Second, the change in network-weighted averages is controlled by $\|v_n(\theta)\|_{2,n}^2$. Since $d_i^\Pi\geq(n-1)t$ on $\mathcal I_n$ and $d_i^\Pi\leq n-1$, applying the degree-weighted inequality from Step 2 with $H=\Pi_0^{(n)}$ gives
\begin{align}
\label{eq:bound_2}
\frac{\sum\nolimits_{i\in\mathcal I_n}(\bar\Pi_0^{(n)}v_n(\theta))_i^2}{n}
&\leq\frac{\sum\nolimits_{i=1}^n d_i^\Pi(\bar\Pi_0^{(n)}v_n(\theta))_i^2}{n(n-1)t}
=\frac{\lVert\bar\Pi_0^{(n)}v_n(\theta)\rVert_{\Pi_0^{(n)}}^2}{n(n-1)t}\\
&\leq\frac{\lVert v_n(\theta)\rVert_{\Pi_0^{(n)}}^2}{n(n-1)t}
=\frac{\sum\nolimits_{i=1}^n d_i^\Pi v_{n,i}(\theta)^2}{n(n-1)t}
\leq\frac{\|v_n(\theta)\|_{2,n}^2}{t}.\notag
\end{align}

Combining \eqref{eq:bound_1}, \eqref{eq:bound_2}, and $(a+b)^2\leq2a^2+2b^2$ yields
$\frac{1}{n}\sum\nolimits_{i\in\mathcal I_n}\{(R_{n,i}^{\Pi})'(\theta-\theta_0)\}^2
\leq\frac2n\sum\nolimits_{i\in\mathcal I_n}|\eta_i(\theta)-\eta_i(\theta_0)|^2
+\frac{2A_c^2}{n}\sum\nolimits_{i\in\mathcal I_n}(\bar\Pi_0^{(n)}v_n(\theta))_i^2\leq2a_\delta^2+C_\delta\|v_n(\theta)\|_{2,n}^2,$
where $C_\delta\equiv8M^2/b_\delta^2+2A_c^2/t$. Together with the lower bound from the restricted rank condition, this implies  
$
C_\delta\|v_n(\theta)\|_{2,n}^2\geq c_R\delta^2/4-2a_\delta^2\geq c_R\delta^2/8$ for $\theta\in\Theta_{c,\delta} $ on the event in \eqref{eq:theta_proof_restricted_rank}. Hence, defining $c_\delta\equiv c_R\delta^2/(32C_\delta)>0$ gives
$
\inf_{\theta\in\Theta_{c,\delta}}\|\mu_n^\Pi(\theta)-\mu_n^\Pi(\theta_0)\|_{2,n}^2\geq4c_\delta
$
on the event in \eqref{eq:theta_proof_restricted_rank}, which has probability approaching one.

Moreover, \eqref{eq:theta_proof_oracle_approximation} implies that $\|\mu_n^\Pi(\theta_0)-\mu_n^0\|_{2,n}\leq\sqrt{c_\delta}$ with probability approaching one. Combining this bound with the preceding uniform separation bound yields
\begin{align*}
\inf_{\theta\in\Theta_{c,\delta}}\|\mu_n^\Pi(\theta)-\mu_n^0\|_{2,n}
&\geq\inf_{\theta\in\Theta_{c,\delta}}\|\mu_n^\Pi(\theta)-\mu_n^\Pi(\theta_0)\|_{2,n}
-\|\mu_n^\Pi(\theta_0)-\mu_n^0\|_{2,n}\geq\sqrt{c_\delta}
\end{align*}
with probability approaching one, proving the second conclusion of the theorem.
\end{proof}

\section{Simulations with Five Independent Networks}
\label{app:simulation}
\begin{table}[!htb]
\centering
\caption{Finite-Sample Performance of the Proposed Estimators}
\label{tab:monte_carlo_proposed_multiple_networks}

\begingroup
\fontsize{10.5bp}{12.6bp}\selectfont
\setlength{\tabcolsep}{2.25pt}
\newcommand{\tripleheader}{%
  \begin{tikzpicture}[baseline=(current bounding box.center)]
    \path[use as bounding box] (0,0) rectangle (2.10,0.78);
    \draw[line width=0.4pt] (0,0.78) -- (2.10,0.39);
    \draw[line width=0.4pt] (0,0.78) -- (2.10,0);
    \node[anchor=north east,inner sep=0pt,outer sep=0pt]
      at (2.03,0.75) {$m_n$};
    \node[anchor=east,inner sep=0pt,outer sep=0pt]
      at (2.03,0.25) {$n$};
    \node[anchor=south west,inner sep=0pt,outer sep=0pt]
      at (0.03,0.02) {Stat.};
  \end{tikzpicture}%
}
\begin{tabular*}{\textwidth}{@{\extracolsep{\fill}}cl*{9}{c}@{}}
\toprule
& &
\multicolumn{3}{c}{$m_n=\lceil 3n^{0.4}\rceil$}
&
\multicolumn{3}{c}{$m_n=\lceil 3n^{0.5}\rceil$}
&
\multicolumn{3}{c}{$m_n=\lceil 3n^{0.6}\rceil$}
\\
\cmidrule(lr){3-5}\cmidrule(lr){6-8}\cmidrule(lr){9-11}
& \multirow{2}{*}{\tripleheader} & 28 & 37 & 48 & 48 & 68 & 95 & 83 & 125 & 190 \\
Param. & & 250 & 500 & 1,000 & 250 & 500 & 1,000 & 250 & 500 & 1,000 \\
\midrule
\multirow{3}{*}{$\gamma_0$} & Bias & -0.010 & -0.010 & -0.005 & -0.006 & -0.004 & 0.002 & 0.000 & 0.000 & 0.001 \\
 & RMSE & 0.184 & 0.137 & 0.099 & 0.099 & 0.072 & 0.049 & 0.056 & 0.035 & 0.023 \\
 & 95\% Cov. & 0.990 & 0.982 & 0.984 & 0.984 & 0.969 & 0.967 & 0.967 & 0.978 & 0.957 \\
\addlinespace
\multirow{4}{*}{$A_i$} & Bias & 0.382 & 0.305 & 0.246 & 0.246 & 0.182 & 0.135 & 0.154 & 0.104 & 0.069 \\
 & RMSE & 0.943 & 0.892 & 0.842 & 0.843 & 0.770 & 0.702 & 0.731 & 0.645 & 0.564 \\
 & 95\% Cov. & 0.944 & 0.946 & 0.947 & 0.947 & 0.948 & 0.949 & 0.948 & 0.949 & 0.949 \\
 & Success rate & 0.727 & 0.788 & 0.832 & 0.831 & 0.876 & 0.909 & 0.896 & 0.929 & 0.953 \\
\addlinespace
\multirow{4}{*}{$\pi_{ij}$} & Bias & 0.056 & 0.038 & 0.026 & 0.026 & 0.015 & 0.009 & 0.011 & 0.006 & 0.003 \\
 & RMSE & 0.144 & 0.124 & 0.107 & 0.107 & 0.087 & 0.071 & 0.077 & 0.060 & 0.046 \\
 & 95\% Cov. & 0.941 & 0.944 & 0.945 & 0.944 & 0.946 & 0.947 & 0.946 & 0.947 & 0.948 \\
 & Success rate & 0.529 & 0.621 & 0.692 & 0.691 & 0.768 & 0.826 & 0.803 & 0.864 & 0.907 \\
\addlinespace
\multirow{3}{*}{$\beta_0$} & Bias & -0.048 & -0.053 & -0.049 & -0.029 & -0.028 & -0.020 & -0.004 & -0.006 & -0.003 \\
 & RMSE & 0.111 & 0.092 & 0.071 & 0.103 & 0.078 & 0.054 & 0.100 & 0.073 & 0.050 \\
 & 95\% Cov. & 0.910 & 0.842 & 0.815 & 0.938 & 0.915 & 0.925 & 0.960 & 0.946 & 0.960 \\
\addlinespace
\multirow{3}{*}{$\alpha_0$} & Bias & 0.094 & 0.074 & 0.054 & 0.042 & 0.028 & 0.017 & 0.017 & 0.011 & 0.005 \\
 & RMSE & 0.135 & 0.103 & 0.073 & 0.099 & 0.071 & 0.049 & 0.090 & 0.065 & 0.046 \\
 & 95\% Cov. & 0.853 & 0.800 & 0.784 & 0.948 & 0.936 & 0.925 & 0.952 & 0.948 & 0.937 \\
\bottomrule
\end{tabular*}

\endgroup
\par\vspace{0.4\baselineskip}
\begin{minipage}{\textwidth}
\footnotesize
\justifying
\setlength{\parindent}{0pt}
\textit{Notes:} The simulation uses 1,000 Monte Carlo replications of five independent networks, each with $n$ agents and $m_n$ sampled egos, so the total number of agents is $N=5n$. Bias, RMSE, and 95\% Cov.\ denote mean bias, root mean squared error, and the empirical coverage rate of nominal 95\% confidence intervals, respectively. The success rates for $A_i$ and $\pi_{ij}$ are the proportions of agents with finite anchored-triad maximizers and within-network dyads in which both agents have such maximizers, respectively. Bias and RMSE of $\widehat A_i$ and $\widehat\pi_{ij}$ are computed over all agents and within-network dyads, respectively, whereas coverage is computed over successful estimates with valid variance estimates. Confidence intervals for $\pi_{ij}$ are obtained by transforming Wald intervals on the link-index scale through $\Lambda$.
\end{minipage}
\end{table}

\begin{table}[!htb]
\centering
\caption{Finite-Sample Performance under Alternative Network Representations}
\label{tab:monte_carlo_benchmarks_multiple_networks}
\begingroup
\fontsize{10.5bp}{12.6bp}\selectfont
\setlength{\tabcolsep}{2.85pt}
\begin{tabular*}{\textwidth}{@{\extracolsep{\fill}}ll*{6}{c}@{}}
\toprule
& &
\multicolumn{2}{c}{$m_n=83,\;n=250$} &
\multicolumn{2}{c}{$m_n=125,\;n=500$} &
\multicolumn{2}{c}{$m_n=190,\;n=1{,}000$} \\
\cmidrule(lr){3-4}
\cmidrule(lr){5-6}
\cmidrule(lr){7-8}
Method & Stat.
& $\beta_0$ & $\alpha_0$
& $\beta_0$ & $\alpha_0$
& $\beta_0$ & $\alpha_0$ \\
\midrule
\multirow{3}{*}{\makecell[l]{True\\network}} & Bias & 0.015 & 0.009 & 0.006 & 0.006 & 0.004 & 0.002 \\
 & RMSE & 0.100 & 0.087 & 0.073 & 0.064 & 0.050 & 0.045 \\
 & 95\% Cov. & 0.966 & 0.955 & 0.951 & 0.950 & 0.958 & 0.932 \\
\addlinespace
\multirow{3}{*}{\makecell[l]{Estimated hybrid\\network}} & Bias & -0.004 & 0.017 & -0.006 & 0.011 & -0.003 & 0.005 \\
 & RMSE & 0.100 & 0.090 & 0.073 & 0.065 & 0.050 & 0.046 \\
 & 95\% Cov. & 0.960 & 0.952 & 0.946 & 0.948 & 0.960 & 0.937 \\
\addlinespace
\multirow{3}{*}{\makecell[l]{Estimated \\link-probability\\matrix}} & Bias & -0.024 & 0.030 & -0.016 & 0.015 & -0.007 & 0.006 \\
 & RMSE & 0.103 & 0.094 & 0.075 & 0.067 & 0.050 & 0.046 \\
 & 95\% Cov. & 0.939 & 0.951 & 0.948 & 0.951 & 0.959 & 0.935 \\
\addlinespace
\multirow{3}{*}{\makecell[l]{Estimated hybrid\\without $A^{(n)}$}} & Bias & -0.048 & 0.110 & -0.064 & 0.143 & -0.071 & 0.169 \\
 & RMSE & 0.108 & 0.145 & 0.095 & 0.159 & 0.085 & 0.176 \\
 & 95\% Cov. & 0.914 & 0.818 & 0.810 & 0.456 & 0.672 & 0.067 \\
\addlinespace
\multirow{3}{*}{\makecell[l]{Ego-induced\\subnetwork}} & Bias & 0.001 & -0.019 & -0.003 & -0.014 & -0.001 & -0.014 \\
 & RMSE & 0.183 & 0.156 & 0.149 & 0.132 & 0.118 & 0.107 \\
 & 95\% Cov. & 0.943 & 0.948 & 0.936 & 0.946 & 0.952 & 0.936 \\
\bottomrule
\end{tabular*}

\endgroup
\par\vspace{0.4\baselineskip}
\begin{minipage}{\textwidth}
\footnotesize
\justifying
\setlength{\parindent}{0pt}
\textit{Notes:} The simulation uses 1,000 Monte Carlo replications of five independent networks, each with $n$ agents and $m_n=\lceil3n^{0.6}\rceil$ sampled egos. Bias, RMSE, and 95\% Cov.\ are defined as in \Cref{tab:monte_carlo_proposed_multiple_networks}. The first three methods use the network-specific counterparts of $G^{(n)}$, $\widehat\Pi^{(n)}$, and $\widehat\pi^{(n)}$, respectively. Estimated hybrid without $A^{(n)}$ retains observed link statuses and pools them across networks to fit a dyadic logit with an intercept and $|Z_i-Z_j|$ but without agent-specific degree heterogeneity, then replaces unobserved within-network link statuses with the fitted probabilities. Ego-induced subnetwork restricts estimation to sampled egos and the corresponding submatrix within each network. All methods use the same pooled NPL procedure and analytic variance formula, with $5m_n$ in place of $5n$ under the ego-induced subnetwork.
\end{minipage}
\end{table}
\clearpage
\begin{singlespace}
\bibliographystyle{ecta}
\bibliography{references}
\end{singlespace}

\clearpage
\onehalfspacing
\begin{center}
    \Large\textbf{Online Appendix}
\end{center}
\section{Proofs for Section \ref{sec:est}}
\label{app:estimation}
\begin{proof}[Proof of \Cref{thm:tetrad_estimation}]
The sampling, degree-growth, and curvature conditions required for the dense-network tetrad-logit results of \citet{graham2017econometric} follow from the maintained assumptions, as explained in \Cref{subsec:link_probability_estimation}. It remains to verify that the moment condition in \Cref{asm:parametric_link_estimation} suffices in place of his compact-support restriction and to establish consistency of the feasible covariance estimator.

For each tetrad, define $B_{ijk\ell}\equiv1+\sum_{a,b\in\{i,j,k,\ell\}:\,a<b}\lVert W_{ab}\rVert$. By \Cref{asm:parametric_link_estimation}, $\mathbb E[B_{ijk\ell}^{4+\delta}]<\infty$. Compactness of $\Gamma$ and boundedness of the derivatives of the scalar logistic log-likelihood imply, for some finite $C$,
\[
\sup_{\gamma\in\Gamma}|\mathcal L^s_{ijk\ell}(\gamma)|\le CB_{ijk\ell},\qquad \sup_{\gamma\in\Gamma}\lVert\nabla_\gamma^r\mathcal L^s_{ijk\ell}(\gamma)\rVert\le CB_{ijk\ell}^r,\quad r=1,2,3.
\]
These bounds provide the integrable envelopes and equicontinuity conditions needed for the consistency and Hessian convergence arguments in the appendix of \citet{graham2017econometric}. Together with his overlap-variance bounds, they yield uniform convergence of the criterion and Hessian. The expected tetrad log-likelihood is maximized at $\gamma_0$. Concavity and positive definiteness of $\Gamma_\gamma$ ensure uniqueness. Consequently, $\widehat\gamma\xrightarrow{p}\gamma_0$ and $\widehat\Gamma_\gamma\xrightarrow{p}\Gamma_\gamma$.

For asymptotic normality, 
$
\mathbb E[s_{ijk\ell}(\gamma_0)\mid (Z_a,A_a)_{a\in\{i,j,k,\ell\}}]=0
$ holds. 
Moreover, conditional Jensen's inequality gives $\mathbb E[\lVert\bar s_{ij}\rVert^{4+\delta}]\le\mathbb E[\lVert s_{ijk\ell}(\gamma_0)\rVert^{4+\delta}]<\infty$. Conditional on $\mathcal M_n$ and the sampled agents' types, the projected scores are independent and centered, and their average conditional covariance converges in probability to $\Delta_\gamma$ by the law of large numbers for U-statistics of order two. Their average conditional third absolute moment is $O_p(1)$ by Markov's inequality. Hence, the sum of conditional third absolute moments of $N_{2,n}^{-1/2}\bar s_{ij}$ is $O_p(N_{2,n}^{-1/2})=o_p(1)$. Together with positive definiteness of $\Delta_\gamma$, this verifies the moment condition needed for Graham's conditional normal approximation. Thus, the projection and normal-approximation results in his Appendix~A.2, Steps~2a--2c, yield
\[
\sqrt{N_{2,n}}(\widehat\gamma-\gamma_0)=6\Gamma_\gamma^{-1}\frac{1}{\sqrt{N_{2,n}}}\sum_{i,j\in\mathcal M_n:\,i<j}\bar s_{ij}+o_p(1)\xrightarrow{d}\mathcal N(0,V_\gamma).
\]

It remains to establish $\widehat\Delta_\gamma\xrightarrow{p}\Delta_\gamma$. Let $\widetilde{\bar s}_{ij}$ denote $\widehat{\bar s}_{ij}$ evaluated at $\gamma_0$. Conditional on $\mathcal M_n$ and $(Z_i,A_i,Z_j,A_j,U_{ij})$, its expectation is $\bar s_{ij}$. Counting overlapping comparison-ego pairs and using the finite second moment of the score give
$
\mathbb E[N_{2,n}^{-1}\sum_{i,j\in\mathcal M_n:\,i<j}\lVert\widetilde{\bar s}_{ij}-\bar s_{ij}\rVert^2]=O(m_n^{-1}).
$ 
The Hessian envelope and Jensen's inequality also imply
$
N_{2,n}^{-1}\sum_{i,j\in\mathcal M_n:\,i<j}\lVert\widehat{\bar s}_{ij}-\widetilde{\bar s}_{ij}\rVert^2\le C\lVert\widehat\gamma-\gamma_0\rVert^2\binom{m_n}{4}^{-1}\sum_{i,j,k,\ell\in\mathcal M_n:\,i<j<k<\ell}B_{ijk\ell}^4$ $=o_p(1).$ 
Finally, the dyadic law of large numbers gives $N_{2,n}^{-1}\sum_{i,j\in\mathcal M_n:\,i<j}\bar s_{ij}\bar s_{ij}'\xrightarrow{p}\Delta_\gamma$. The preceding average-square bounds and Cauchy--Schwarz therefore yield $\widehat\Delta_\gamma\xrightarrow{p}\Delta_\gamma$, and hence $\widehat V_\gamma\xrightarrow{p}V_\gamma$. Since the conditional distribution of the sampled-ego subnetwork depends on $\mathcal M_n$ only through $m_n$, these conclusions also hold unconditionally. Positive definiteness of $V_\gamma$ and Slutsky's theorem then imply that the standardized statistic in \Cref{thm:tetrad_estimation} is asymptotically standard normal.
\end{proof}

\begin{proof}[Proof of \Cref{thm:triad_estimation}]
Fix a finite set $\mathcal I$. Write $\mathcal F_{\mathcal I}\equiv\sigma((Z_i,A_i)_{i\in\mathcal I})$, $S^A_{i,n}(a,\gamma)\equiv\partial_aL^A_{i,n}(a,\gamma)=\binom{m_{i,n}}{2}^{-1}\sum\nolimits_{j,k\in\mathcal M_{n,-i}:\,j<k}s^A_{i,jk}(a,\gamma)$, and $\mathcal H^A_{i,n}(a,\gamma)\equiv-\partial_aS^A_{i,n}(a,\gamma)$. Since $\mathcal I$ is fixed, $q_{n,\mathcal I}/m_n\to1$ and $m_{i,n}/m_n\to1$ for each $i\in\mathcal I$. In particular, $q_{n,\mathcal I}\ge2$ for all sufficiently large $n$.

\emph{Step 1: Existence, uniqueness, and consistency.}
This step establishes a unique finite maximizer near each $A_i$ with probability approaching one. For $i\in\mathcal I$, the individual score is
$
s^A_{i,jk}(a,\gamma)=2|S_{i,jk}|\{(1+S_{i,jk})/2-\Lambda(\widetilde W_{i,jk}'\gamma+2a)\}.
$
Let $v_{i,jk}\equiv\widetilde W_{i,jk}'\gamma_0+2A_i$ and $g_i(a)\equiv\mathbb E[s^A_{i,jk}(a,\gamma_0)\mid Z_i,A_i]$. Conditional on the three agents' link-formation primitives and $|S_{i,jk}|=1$, the probability of $S_{i,jk}=1$ is $\Lambda(v_{i,jk})$. Iterated expectations therefore give
$
g_i(a)=2\mathbb E\left[|S_{i,jk}|\{\Lambda(v_{i,jk})-\Lambda(v_{i,jk}+2(a-A_i))\}\mid Z_i,A_i\right].
$ 
Both informative configurations have positive conditional probability. Strict monotonicity of $\Lambda$ gives $g_i(a)>0$ for $a<A_i$, $g_i(A_i)=0$, and $g_i(a)<0$ for $a>A_i$. Moreover, $-g_i'(A_i)=J_i>0$ almost surely.

The individual score is bounded in absolute value by two. As $\Lambda'(t)=\lambda(t)\le1/4$,
\begin{equation}
\label{eq:triad_score_lipschitz}
|s^A_{i,jk}(a,\gamma)-s^A_{i,jk}(a',\gamma')|\le|a-a'|+\tfrac12\lVert\widetilde W_{i,jk}\rVert\lVert\gamma-\gamma'\rVert.
\end{equation}
Conditional on $(Z_i,A_i,\mathcal M_n)$, scores from disjoint comparison-ego pairs are independent. Each pair shares an ego with $2(m_{i,n}-2)$ other pairs. Including its own variance, at most $2m_{i,n}-3$ covariance terms can be nonzero. Boundedness of the scores gives
$
\operatorname{Var}(S^A_{i,n}(a,\gamma_0)\mid Z_i,A_i,\mathcal M_n)\leq \binom{m_{i,n}}24(2m_{i,n}-3)\binom{m_{i,n}}2^{-2} \leq 16/m_{i,n}.
$ 
Thus, for every $\epsilon>0$, the scores at $A_i-\epsilon$ and $A_i+\epsilon$ converge in probability to their respective conditional expectations. Also, the sample average of $\lVert\widetilde W_{i,jk}\rVert$ is $O_p(1)$ by \Cref{asm:parametric_link_estimation}. Together with \eqref{eq:triad_score_lipschitz} and \Cref{thm:tetrad_estimation}, this yields
$
\sup_{a\in\mathbb R}|S^A_{i,n}(a,\widehat\gamma)-S^A_{i,n}(a,\gamma_0)|=O_p(m_n^{-1}).
$ 
Since $g_i(A_i-\epsilon)>0>g_i(A_i+\epsilon)$ almost surely, these bounds imply $S^A_{i,n}(A_i-\epsilon,\widehat\gamma)>0>S^A_{i,n}(A_i+\epsilon,\widehat\gamma)$ with probability approaching one. Each individual score has the same sign as $S_{i,jk}$, so this sign change requires both informative configurations to occur. The sample score is then continuous and strictly decreasing, giving a unique finite maximizer in $(A_i-\epsilon,A_i+\epsilon)$. Since $\mathcal I$ is finite, the conclusions hold jointly, proving $\widehat A_{\mathcal I}\xrightarrow{p}A_{\mathcal I}$.

\emph{Step 2: Conditional asymptotic normality.}
This step derives a joint linear representation using the first-order H\'ajek projections of the anchored-triad scores, establishes that the projection remainders are asymptotically negligible, and shows that estimating $\gamma_0$ has no first-order effect. 

Since $-\partial_a s^A_{i,jk}(a,\gamma)=4|S_{i,jk}|\lambda(\widetilde W_{i,jk}'\gamma+2a)$, $\lambda(t)\le1/4$, and $|\lambda'(t)|\le1/4$, these derivatives are bounded in absolute value by one and Lipschitz in $a$ and $\gamma$ with constants $2$ and $\lVert\widetilde W_{i,jk}\rVert$, respectively. Their negative conditional expectation at $(A_i,\gamma_0)$ is $J_i$, so the variance argument in Step~1 gives $\mathcal H^A_{i,n}(A_i,\gamma_0)\xrightarrow{p}J_i$.

By Step~1, unique finite maximizers exist for all $i\in\mathcal I$ with probability approaching one. On this event, the first-order condition and the mean-value theorem yield
$
0=S^A_{i,n}(\widehat A_i,\widehat\gamma)=S^A_{i,n}(A_i,\widehat\gamma)-\mathcal H^A_{i,n}(a_i^*,\widehat\gamma)(\widehat A_i-A_i),
$
where $a_i^*$ lies between $A_i$ and $\widehat A_i$. Consistency and the Lipschitz bound imply both $\mathcal H^A_{i,n}(a_i^*,\widehat\gamma)\xrightarrow{p}J_i$ and $\widehat J_i\xrightarrow{p}J_i$. Step~1 also gives $S^A_{i,n}(A_i,\gamma_0)=O_p(m_n^{-1/2})$ and $S^A_{i,n}(A_i,\widehat\gamma)-S^A_{i,n}(A_i,\gamma_0)=O_p(m_n^{-1})$. Since $J_i>0$ almost surely,
$
\widehat A_i-A_i=J_i^{-1}S^A_{i,n}(A_i,\gamma_0)+o_p(m_n^{-1/2}).
$
This expansion holds jointly over the fixed set $\mathcal I$.

To quantify the plug-in error, let $\widetilde A_i$ maximize $L^A_{i,n}(a,\gamma_0)$ when both informative configurations occur, and set it to zero otherwise. The argument in Step~1 gives $\widetilde A_i\xrightarrow{p}A_i$. The event of unique finite maximizers is the same for $\widehat\gamma$ and $\gamma_0$. On this event, subtracting their first-order conditions gives
$0=S^A_{i,n}(\widehat A_i, \widehat \gamma) - S^A_{i,n}(\widehat A_i,\gamma_0) + S^A_{i,n}(\widehat A_i,\gamma_0)-S^A_{i,n}(\widetilde A_i,\gamma_0)=S^A_{i,n}(\widehat A_i,\widehat\gamma)-S^A_{i,n}(\widehat A_i,\gamma_0)-\mathcal H^A_{i,n}(a_i^\dagger,\gamma_0)(\widehat A_i-\widetilde A_i),$
where $a_i^\dagger$ lies between the two estimators. The curvature converges in probability to $J_i>0$, while the score difference is $O_p(m_n^{-1})$ by Step~1. Thus $\widehat A_i-\widetilde A_i=O_p(m_n^{-1})$.

To obtain the joint limit, restrict the comparison egos to $\mathcal J_{n,\mathcal I}$. Removing at most $|\mathcal I|$ agents and adjusting the normalization changes each true sample score by $O(m_n^{-1})$, since the individual scores are bounded. Conditional on $(\mathcal F_{\mathcal I},\mathcal M_n)$, the comparison-ego vectors $(Z_j,A_j,(U_{hj})_{h\in\mathcal I})$, $j\in\mathcal J_{n,\mathcal I}$, are i.i.d. The shocks $U_{jk}$ between these comparison egos are mutually independent and independent of those vectors.

By the conditional logit identity in Step~1 and iterated expectations, $\mathbb E[\bar s^A_{i,j}\mid Z_i,A_i,Z_j,A_j]=0$. Since $\bar s^A_{i,j}$ depends on $U_{ij}$ only through $G_{ij}$ and is strictly positive when $G_{ij}=1$, it can be written as $\bar s^A_{i,j}=c_{ij}^A(G_{ij}-\pi_{ij})$ for some positive $c_{ij}^A$ depending only on $(Z_i,A_i,Z_j,A_j)$. Conditional on $(\mathcal F_{\mathcal I},Z_j,A_j)$, the projected scores are therefore independent and centered across $i\in\mathcal I$, with positive variances. Hence, $K_{\mathcal I}$ is diagonal and positive definite almost surely.

For each $i\in\mathcal I$, the projection formula in Lemma~11.10 of \citet{vandervaart1998asymptotic} applies to the independent comparison-ego vectors $(Z_j,A_j,U_{ij})$, $j\in\mathcal J_{n,\mathcal I}$, conditional on $(\mathcal F_{\mathcal I},\mathcal M_n)$. The restricted score is centered. Given the vector for comparison ego $j$, only the $q_{n,\mathcal I}-1$ pairs containing $j$ contribute to the conditional expectation, each through $\bar s^A_{i,j}$. Since $(q_{n,\mathcal I}-1)/\binom{q_{n,\mathcal I}}{2}=2/q_{n,\mathcal I}$, the first-order H\'ajek projection is $2q_{n,\mathcal I}^{-1}\sum\nolimits_{j\in\mathcal J_{n,\mathcal I}}\bar s^A_{i,j}$.

To verify that the projection error is negligible, define $r^A_{i,jk}\equiv s^A_{i,jk}(A_i,\gamma_0)-\bar s^A_{i,j}-\bar s^A_{i,k}$. By iterated expectations and Step~1, $\mathbb E[\bar s^A_{i,k}\mid\mathcal F_{\mathcal I}]=g_i(A_i)=0$. The definition of the projected scores and conditional independence therefore give
$
\mathbb E[r^A_{i,jk}\mid\mathcal F_{\mathcal I},\mathcal M_n,Z_j,A_j,U_{ij}]=\bar s^A_{i,j}-\bar s^A_{i,j}-\mathbb E[\bar s^A_{i,k}\mid\mathcal F_{\mathcal I}]=0.
$ 
The same holds with $j$ and $k$ interchanged. Conditional on $(\mathcal F_{\mathcal I},\mathcal M_n)$, remainders from disjoint comparison pairs are independent. For pairs $\{j,k\}$ and $\{j,\ell\}$ sharing comparison ego $j$, conditioning additionally on $(Z_j,A_j,U_{ij})$ makes their remainders independent and centered. Thus, remainders from distinct comparison pairs are conditionally uncorrelated. Since $|r^A_{i,jk}|\leq6$,
$
\mathbb E[\{\binom{q_{n,\mathcal I}}{2}^{-1}\sum\nolimits_{j,k\in\mathcal J_{n,\mathcal I}:\,j<k}r^A_{i,jk}\}^2\mid\mathcal F_{\mathcal I},\mathcal M_n]\leq 36 \binom{q_{n,\mathcal I}}{2}^{-1}=\frac{72}{q_{n,\mathcal I}(q_{n,\mathcal I}-1)}.
$ 
The conditional second-moment bound implies that the restricted score differs from its H\'ajek projection by $O_p(q_{n,\mathcal I}^{-1})$. Removing the sampled focal agents changes the original score by $O(m_n^{-1})$. Since $q_{n,\mathcal I}/m_n\to1$, both errors are $o_p(m_n^{-1/2})$. Moreover, the centered projected-score sum is $O_p(\sqrt{q_{n,\mathcal I}})$. Combining these results with the preceding linear expansion yields
$
\sqrt{m_n}(\widehat A_{\mathcal I}-A_{\mathcal I})=T_n+o_p(1)$, where $T_n\equiv\frac{2J_{\mathcal I}^{-1}}{\sqrt{q_{n,\mathcal I}}}\sum\nolimits_{j\in\mathcal J_{n,\mathcal I}}\bar s^A_{\mathcal I,j}.
$

Conditional on $(\mathcal F_{\mathcal I},\mathcal M_n)$, the multivariate central limit theorem gives the Gaussian limit $\mathcal N(0,V_{\mathcal I}^A)$ for $T_n$. Since the conditional distribution of $T_n$ depends on $\mathcal M_n$ only through $q_{n,\mathcal I}\geq m_n-|\mathcal I|\to\infty$, the limit also holds conditional on $\mathcal F_{\mathcal I}$.

Let $\mathcal R_n\equiv\sqrt{m_n}(\widehat A_{\mathcal I}-A_{\mathcal I})-T_n=o_p(1)$. For any bounded Lipschitz function $h$ with Lipschitz constant $L_h$ and any $\epsilon>0$, $ \left|\mathbb E[h(T_n+\mathcal R_n)-h(T_n)\mid\mathcal F_{\mathcal I}]\right|\leq L_h\epsilon\Pr(\lVert\mathcal R_n\rVert\leq\epsilon\mid\mathcal F_{\mathcal I})+2\lVert h\rVert_\infty\Pr(\lVert\mathcal R_n\rVert>\epsilon\mid\mathcal F_{\mathcal I})\leq L_h\epsilon+2\lVert h\rVert_\infty\Pr(\lVert\mathcal R_n\rVert>\epsilon\mid\mathcal F_{\mathcal I}).$ By iterated expectations, $\mathbb E[\Pr(\lVert\mathcal R_n\rVert>\epsilon\mid\mathcal F_{\mathcal I})]=\Pr(\lVert\mathcal R_n\rVert>\epsilon)\to0$. Markov's inequality implies that the conditional probability converges to zero in probability. Letting $\epsilon\downarrow0$ yields the bounded-Lipschitz conditional convergence in the theorem. 

\emph{Step 3: Feasible covariance estimation and inference.}
For $i\in\mathcal I$ and $j\in\mathcal J_{n,\mathcal I}$, let $\widetilde{\bar s}^{A,\mathcal I}_{i,j}$ denote $\widehat{\bar s}^{A,\mathcal I}_{i,j}$ evaluated at $(A_i,\gamma_0)$. Conditional on $(\mathcal F_{\mathcal I},\mathcal M_n,Z_j,A_j,U_{ij})$, the scores $s^A_{i,jk}(A_i,\gamma_0)$ for $k\in\mathcal J_{n,\mathcal I}\setminus\{j\}$ are independent, have common mean $\bar s^A_{i,j}$, and are bounded in absolute value by two. Their conditional variances are therefore at most four, giving
$
\mathbb E[\frac{1}{q_{n,\mathcal I}}\sum\nolimits_{j\in\mathcal J_{n,\mathcal I}}|\widetilde{\bar s}^{A,\mathcal I}_{i,j}-\bar s^A_{i,j}|^2\mid\mathcal F_{\mathcal I},\mathcal M_n]\leq\frac{4}{q_{n,\mathcal I}-1}.
$ 
By Markov's inequality, the average squared error is $O_p(m_n^{-1})$. Moreover, \eqref{eq:triad_score_lipschitz} and Jensen's inequality give
$
\frac{1}{q_{n,\mathcal I}}\sum\nolimits_{j\in\mathcal J_{n,\mathcal I}}|\widehat{\bar s}^{A,\mathcal I}_{i,j}-\widetilde{\bar s}^{A,\mathcal I}_{i,j}|^2\leq 2|\widehat A_i-A_i|^2+\frac{\|\widehat\gamma-\gamma_0\|^2}{2\binom{q_{n,\mathcal I}}{2}}\sum\nolimits_{j,k\in\mathcal J_{n,\mathcal I}:\,j<k}\|\widetilde W_{i,jk}\|^2.
$
The average squared norm on the right is $O_p(1)$ by \Cref{asm:parametric_link_estimation}. Since $\widehat A_i-A_i=O_p(m_n^{-1/2})$ and $\widehat\gamma-\gamma_0=O_p(m_n^{-1})$, the right-hand side is $O_p(m_n^{-1})$. Combining both bounds yields
$
\frac{1}{q_{n,\mathcal I}}\sum\nolimits_{j\in\mathcal J_{n,\mathcal I}}|\widehat{\bar s}^{A,\mathcal I}_{i,j}-\bar s^A_{i,j}|^2=O_p(m_n^{-1}).
$ 

Since $\mathcal I$ is fixed, this bound also holds for the stacked projected-score vectors. Conditional on $(\mathcal F_{\mathcal I},\mathcal M_n)$, the true projected-score vectors are i.i.d., bounded, and centered, with covariance matrix $K_{\mathcal I}$. The conditional law of large numbers gives
$
\frac{1}{q_{n,\mathcal I}}\sum\nolimits_{j\in\mathcal J_{n,\mathcal I}}\bar s^A_{\mathcal I,j}\xrightarrow{p}0$, and $\frac{1}{q_{n,\mathcal I}}\sum\nolimits_{j\in\mathcal J_{n,\mathcal I}}\bar s^A_{\mathcal I,j}\bar s^{A\prime}_{\mathcal I,j}\xrightarrow{p}K_{\mathcal I}.
$ 
The average-square approximation and Cauchy--Schwarz imply $\widehat K_{\mathcal I}\xrightarrow{p}K_{\mathcal I}$. Together with $\widehat J_{\mathcal I}\xrightarrow{p}J_{\mathcal I}$ and the positive definiteness of $J_{\mathcal I}$, this yields $\widehat V_{\mathcal I}^A\xrightarrow{p}V_{\mathcal I}^A$. Since $q_{n,\mathcal I}\to\infty$ and $\widehat J_{\mathcal I}\xrightarrow{p}J_{\mathcal I}$, the probability that $\widehat V_{\mathcal I}^A$ is set to zero tends to zero.

Finally, covariance consistency holds conditionally in probability given $\mathcal F_{\mathcal I}$, by iterated expectations and Markov's inequality. Since $V_{\mathcal I}^A$ is $\mathcal F_{\mathcal I}$-measurable and positive definite almost surely, the conditional Gaussian limit in Step~2 and conditional Slutsky's theorem yield the stated standard normal limit for every nonzero $c$.
\end{proof}

\begin{proof}[Proof of \Cref{prop:conditional_link_probability_inference}]
Fix $i\neq j$ and let $\mathcal F_{ij}\equiv\sigma(Z_i,A_i,Z_j,A_j)$. By \Cref{thm:tetrad_estimation}, $\widehat\gamma-\gamma_0=O_p(m_n^{-1})$. Since $\lVert W_{ij}\rVert=O_p(1)$ for each fixed pair,
$
\widehat\eta_{ij}-\eta_{ij}=\iota_2'(\widehat A_{\{i,j\}}-A_{\{i,j\}})+O_p(m_n^{-1})=O_p(m_n^{-1/2}),
$
where the last equality follows from \Cref{thm:triad_estimation}. Continuity of $\Lambda$ gives $\widehat\pi_{ij}\xrightarrow{p}\pi_{ij}$. Since $\Lambda''(t)=\lambda(t)\{1-2\Lambda(t)\}$ is uniformly bounded, Taylor's theorem gives
$
\sqrt{m_n}(\widehat\pi_{ij}-\pi_{ij})
=\lambda(\eta_{ij})\sqrt{m_n}(\widehat\eta_{ij}-\eta_{ij})+\frac{\sqrt{m_n}}{2}\Lambda''(\eta_{ij}^*)(\widehat\eta_{ij}-\eta_{ij})^2=\lambda(\eta_{ij})\iota_2'\sqrt{m_n}(\widehat A_{\{i,j\}}-A_{\{i,j\}})+O_p(m_n^{-1/2}),
$
where $\eta_{ij}^*$ lies between $\eta_{ij}$ and $\widehat\eta_{ij}$. Since $m_n\to\infty$, the remainder is $o_p(1)$, and its conditional tail probabilities given $\mathcal F_{ij}$ also converge to zero in probability. The conditional Gaussian limit in \Cref{thm:triad_estimation} therefore yields the asserted distribution with variance $V_{ij}^{\pi}$. Moreover, applying \Cref{thm:triad_estimation} with $\mathcal I=\{i,j\}$ and using continuity of $\lambda$ give $\widehat V_{ij}^{\pi}\xrightarrow{p}V_{ij}^{\pi}$, which is strictly positive almost surely. Conditional Slutsky's theorem then yields the asserted standard normal limit.
\end{proof}

\begin{proof}[Proof of \Cref{prop:first_stage_rates}]
Let $p\equiv4+\delta_A$ and $B_i\equiv1+|A_i|^p+\mathbb E[\lVert\widetilde W_{i,jk}\rVert^p\mid Z_i,A_i]$. By \Cref{asm:triad_average_information}, $\mathbb E[J_i^{-p}B_i]<\infty$. Retain $v_{i,jk}$, $S^A_{i,n}$, $\mathcal H^A_{i,n}$, and $\widetilde A_i$ from the proof of \Cref{thm:triad_estimation}. Constants $C,c>0$ below are independent of $i$ and $n$.

\emph{Step 1: Mean-square control of the degree-effect estimates at $\gamma_0$.}
For each $i$, let $\mathbb E_i$ and $\Pr_i$ denote expectation and probability conditional on $(Z_i,A_i,\mathcal M_n)$. Applying the conditional logit information identity to the individual score $s^A_{i,jk}(A_i,\gamma_0)$, using the conditional probability established in Step~1 of \Cref{thm:triad_estimation} and the fact that the score and its derivative vanish when $|S_{i,jk}|=0$, gives
$
\mathbb E_i[s^A_{i,jk}(A_i,\gamma_0)]=0$ and $\mathbb E_i[(s^A_{i,jk}(A_i,\gamma_0))^2]=\mathbb E_i[-\partial_a s^A_{i,jk}(A_i,\gamma_0)]=J_i.
$
Moreover, since $0\leq-\partial_a s^A_{i,jk}(A_i,\gamma_0)\leq1$, its conditional variance is bounded by $J_i$.

To account for overlapping comparison pairs, let $\sigma=(\sigma_1,\ldots,\sigma_{m_{i,n}})$ range over all permutations of $\mathcal M_{n,-i}$. Group successive egos into $\lfloor m_{i,n}/2\rfloor$ disjoint pairs, leaving one unpaired if $m_{i,n}$ is odd. Since every unordered pair occurs equally often,
\begin{equation}\label{eq:permutation}
    S^A_{i,n}(A_i,\gamma_0)=\frac{1}{m_{i,n}!}\sum\nolimits_{\sigma}\frac{1}{\lfloor m_{i,n}/2\rfloor}\sum\nolimits_{t=1}^{\lfloor m_{i,n}/2\rfloor}s^A_{i,\sigma_{2t-1},\sigma_{2t}}(A_i,\gamma_0).
\end{equation}
Conditional on $(Z_i,A_i,\mathcal M_n)$, the scores within each inner sum are independent and centered, with second moment $J_i$. Jensen's inequality therefore gives $\mathbb E_i[(S^A_{i,n}(A_i,\gamma_0))^2]$ $\leq  \sum\nolimits_{\sigma}\mathbb E_i[(\frac{1}{\lfloor m_{i,n}/2\rfloor}\sum\nolimits_{t=1}^{\lfloor m_{i,n}/2\rfloor}s^A_{i,\sigma_{2t-1},\sigma_{2t}}(A_i,\gamma_0))^2]/(m_{i,n}!)\leq  J_i/\lfloor m_{i,n}/2\rfloor.$ The same permutation argument applies to exponential moments of the sample score and curvature. Bernstein's inequality for bounded independent variables gives
$
\Pr\nolimits_i(|S^A_{i,n}(A_i,\gamma_0)|>t)\leq2\exp\{-\frac{\lfloor m_{i,n}/2\rfloor t^2}{2(J_i+2t/3)}\}
$
for $t>0$. Taking $t=e^{-2}J_i/4$ and using $32(1+e^{-2}/6)<33$ yield
$
\Pr\nolimits_i(|S^A_{i,n}(A_i,\gamma_0)|>\frac{e^{-2}J_i}{4})\leq2\exp\{-\frac{e^{-4}\lfloor m_{i,n}/2\rfloor J_i}{33}\}.
$
Similarly, since the individual negative score derivatives lie in $[0,1]$, have conditional mean $J_i$, and variance at most $J_i(1-J_i)$, the one-sided Bernstein inequality gives
$
\Pr\nolimits_i(\mathcal H^A_{i,n}(A_i,\gamma_0)<\frac{J_i}{2})\leq\exp\{-\frac{\lfloor m_{i,n}/2\rfloor J_i}{8(1-5J_i/6)}\}\leq\exp\{-\frac{\lfloor m_{i,n}/2\rfloor J_i}{8}\}.
$ 
For $\mathcal E_{i,n}\equiv\{|S^A_{i,n}(A_i,\gamma_0)|\leq e^{-2}J_i/4,~ \mathcal H^A_{i,n}(A_i,\gamma_0)$ $\geq J_i/2\}$, the union bound gives
\begin{equation}\label{eq:prob_complement}
    \Pr\nolimits_i(\mathcal E_{i,n}^c)\leq3\exp\left\{- e^{-4}\lfloor m_{i,n}/2\rfloor J_i/33\right\}.
\end{equation}

Since $(\log\lambda)'(t)=1-2\Lambda(t)$, $|(\log\lambda)'(t)|\leq1$ and hence $\lambda(t)\geq e^{-|t-t'|}\lambda(t')$. For $|a-A_i|\leq1$, this implies
$
4|S_{i,jk}|\lambda(\widetilde W_{i,jk}'\gamma_0+2a)\geq e^{-2}4|S_{i,jk}|\lambda(\widetilde W_{i,jk}'\gamma_0+2A_i).
$
Averaging over comparison pairs gives $\mathcal H^A_{i,n}(a,\gamma_0)\geq e^{-2}\mathcal H^A_{i,n}(A_i,\gamma_0)$ for $|a-A_i|\leq1$. On $\mathcal E_{i,n}$, the curvature is therefore at least $e^{-2}J_i/2$ throughout $(A_i-1,A_i+1)$, while $|S^A_{i,n}(A_i,\gamma_0)|\leq e^{-2}J_i/4$. Consequently, 
\begin{align*}
S^A_{i,n}(A_i-1,\gamma_0)
&=S^A_{i,n}(A_i,\gamma_0)+\int_{A_i-1}^{A_i}\mathcal H^A_{i,n}(a,\gamma_0)\,da\geq-\frac{e^{-2}J_i}{4}+\frac{e^{-2}J_i}{2}=\frac{e^{-2}J_i}{4}>0,\\
S^A_{i,n}(A_i+1,\gamma_0)
&=S^A_{i,n}(A_i,\gamma_0)-\int_{A_i}^{A_i+1}\mathcal H^A_{i,n}(a,\gamma_0)\,da\leq\frac{e^{-2}J_i}{4}-\frac{e^{-2}J_i}{2}=-\frac{e^{-2}J_i}{4}<0.
\end{align*}
Thus, $\widetilde A_i$, the unique root of the sample score, lies in $(A_i-1,A_i+1)$. 

On $\mathcal E_{i,n}$, the first-order condition $S^A_{i,n}(\widetilde A_i,\gamma_0)=0$ and the mean-value theorem give
\begin{equation}\label{eq:A_i_bound}
    S^A_{i,n}(A_i,\gamma_0)=\mathcal H^A_{i,n}(a_i^*,\gamma_0)(\widetilde A_i-A_i),\qquad |\widetilde A_i-A_i|\leq 2e^2 |S^A_{i,n}(A_i,\gamma_0)|/J_i,
\end{equation}
where $a_i^*$ lies between $A_i$ and $\widetilde A_i$. Applying the preceding bound $\mathbb E_i[(S^A_{i,n}(A_i,\gamma_0))^2]\leq J_i/\lfloor m_{i,n}/2\rfloor$ yields
$
\mathbb E_i[(\widetilde A_i-A_i)^2\mathbf1_{\mathcal E_{i,n}}]\leq\frac{4e^4}{J_i\lfloor m_{i,n}/2\rfloor}.
$

To control the error on $\mathcal E_{i,n}^c$, let $W_{i,n}^{\max}\equiv\max_{j,k\in\mathcal M_{n,-i}:\,j<k}\lVert\widetilde W_{i,jk}\rVert$. Suppose both informative configurations occur. If $a>\{\lVert\gamma_0\rVert W_{i,n}^{\max}+\log(2\binom{m_{i,n}}2)\}/2$, then $\widetilde W_{i,jk}'\gamma_0+2a>\log(2\binom{m_{i,n}}2)$ for every comparison pair. The individual scores therefore satisfy
$
0<s^A_{i,jk}(a,\gamma_0)<\binom{m_{i,n}}2^{-1}$ if $S_{i,jk}=1$, and $s^A_{i,jk}(a,\gamma_0)<-1$ if $S_{i,jk}=-1.$ 
There are at most $\binom{m_{i,n}}2-1$ positive contributions and at least one negative contribution, so $S^A_{i,n}(a,\gamma_0)<0$. Similarly, the sample score is strictly positive when $a<-\{\lVert\gamma_0\rVert W_{i,n}^{\max}+\log(2\binom{m_{i,n}}2)\}/2$. Since the sample score is strictly decreasing, its unique root $\widetilde A_i$ satisfies
$
|\widetilde A_i|\leq\tfrac12\{\lVert\gamma_0\rVert W_{i,n}^{\max}+\log(2\binom{m_{i,n}}2)\}.
$
When no unique finite maximizer exists, $\widetilde A_i$ is set to zero, so the bound holds trivially.

To bound the estimation error on $\mathcal E_{i,n}^c$, note that
$
(W_{i,n}^{\max})^p\leq\sum\nolimits_{j,k\in\mathcal M_{n,-i}:\,j<k}\lVert\widetilde W_{i,jk}\rVert^p.
$
By the identical distribution of the comparison egos, 
\begin{equation}\label{eq:W_max_moment}
    \mathbb E_i[(W_{i,n}^{\max})^p]\leq\binom{m_{i,n}}2\mathbb E[\lVert\widetilde W_{i,jk}\rVert^p\mid Z_i,A_i]\leq\binom{m_{i,n}}2B_i.
\end{equation}
Moreover, $\{\log(2\binom{m_{i,n}}2)\}^p\leq C_pm_{i,n}^2$ for $m_{i,n}\geq2$. Combining these bounds with the preceding inequality for $\widetilde A_i$ and $|a-b|^p\leq2^{p-1}(|a|^p+|b|^p)$ yields
\begin{equation}\label{eq:remainder_pth}
\mathbb E_i[|\widetilde A_i-A_i|^p]
\leq C_p\left\{\lVert\gamma_0\rVert^p\mathbb E_i[(W_{i,n}^{\max})^p]+\left[\log\left(2\binom{m_{i,n}}2\right)\right]^p+|A_i|^p\right\},
\end{equation}
which is bounded by $C_pm_{i,n}^2B_i$ for $C_p\equiv2^{p-1}\left\{1+\lVert\gamma_0\rVert^p/4+(p/e)^p/2\right\}<\infty$. H\"older's inequality, the preceding moment bound, and \eqref{eq:prob_complement} give
\begin{align*}
\mathbb E_i[(\widetilde A_i-A_i)^2\mathbf1_{\mathcal E_{i,n}^c}]
&\leq \left(C_pm_{i,n}^2B_i\right)^{2/p}3^{1-2/p}\exp\left\{-\frac{(1-2/p)e^{-4}\lfloor m_{i,n}/2\rfloor J_i}{33}\right\}\\
&\leq \frac{3^{1-2/p}C_p^{2/p}J_i^{-p}B_i}{m_{i,n}}(m_{i,n}J_i)^{1+4/p}e^{-cm_{i,n}J_i}\leq\frac{D_pJ_i^{-p}B_i}{m_{i,n}},
\end{align*}
where $c\equiv(1-2/p)e^{-4}/99>0$ and $D_p\equiv3^{1-2/p}C_p^{2/p}\{(1+4/p)/(ec)\}^{1+4/p}<\infty$. The second inequality uses $\lfloor m_{i,n}/2\rfloor\geq m_{i,n}/3$, $0<J_i\leq1$, $B_i\geq1$, and $p>1+4/p$. The last follows from $\sup_{t>0}t^{1+4/p}e^{-ct}=\{(1+4/p)/(ec)\}^{1+4/p}$. 

Combining the bounds on $\mathcal E_{i,n}$ and $\mathcal E_{i,n}^c$ gives
$
\mathbb E_i[(\widetilde A_i-A_i)^2]\leq (12e^4+D_p)J_i^{-p}B_i /m_{i,n}.
$
Since $m_{i,n}\in\{m_n-1,m_n\}$ and $\mathbb E[J_i^{-p}B_i]<\infty$ by \Cref{asm:triad_average_information}, averaging over agents and applying Markov's inequality give
$
n^{-1}\sum\nolimits_{i=1}^n(\widetilde A_i-A_i)^2=O_p(m_n^{-1}).
$

\emph{Step 2: Effect of estimating $\gamma_0$.}
For every comparison pair, $|\widetilde W_{i,jk}'(\widehat\gamma-\gamma_0)|\leq W_{i,n}^{\max}\lVert\widehat\gamma-\gamma_0\rVert$. When both informative configurations occur, the sample score is strictly decreasing in $a$ and $S^A_{i,n}(\widetilde A_i,\gamma_0)=0$. By monotonicity of $\Lambda$, the score evaluated at $\widehat\gamma$ is nonnegative at $\widetilde A_i-W_{i,n}^{\max}\lVert\widehat\gamma-\gamma_0\rVert/2$ and nonpositive at $\widetilde A_i+W_{i,n}^{\max}\lVert\widehat\gamma-\gamma_0\rVert/2$. Thus, its unique root $\widehat A_i$ lies between these values. When no unique finite maximizer exists, both estimators are set to zero. Hence,
$
|\widehat A_i-\widetilde A_i|\leq W_{i,n}^{\max}\lVert\widehat\gamma-\gamma_0\rVert/2.
$

The bound in \eqref{eq:W_max_moment} and Jensen's inequality give $\mathbb E_i[(W_{i,n}^{\max})^2]\leq\{\binom{m_{i,n}}2B_i\}^{2/p}$. Since $p>4$, $B_i\geq1$, and $0<J_i\leq1$, we have $B_i^{2/p}\leq B_i\leq J_i^{-p}B_i$ and hence $\mathbb E[B_i^{2/p}]<\infty$ by \Cref{asm:triad_average_information}. Averaging over agents and applying Markov's inequality yield $n^{-1}\sum\nolimits_{i=1}^n(W_{i,n}^{\max})^2=O_p(m_n^{4/p})$. This bound and \Cref{thm:tetrad_estimation} imply
$
\frac1n\sum\nolimits_{i=1}^n(\widehat A_i-\widetilde A_i)^2\leq\frac{\lVert\widehat\gamma-\gamma_0\rVert^2}{4n}\sum\nolimits_{i=1}^n(W_{i,n}^{\max})^2=O_p(m_n^{-2+4/p})=o_p(m_n^{-1}).
$ 
Combining this bound with the conclusion of Step~1 and $(a+b)^2\leq2a^2+2b^2$ yields the first asserted rate, $n^{-1}\sum\nolimits_{i=1}^n(\widehat A_i-A_i)^2=O_p(m_n^{-1})$.

\emph{Step 3: The estimated hybrid adjacency matrix.}
Since $\sup_t\Lambda'(t)=1/4$ and $(a+b+c)^2\leq3(a^2+b^2+c^2)$,
$
|\widehat\pi_{ij}-\pi_{ij}|^2\leq\frac3{16}\{\lVert W_{ij}\rVert^2\lVert\widehat\gamma-\gamma_0\rVert^2+(\widehat A_i-A_i)^2+(\widehat A_j-A_j)^2\}.
$
The estimated and oracle hybrid matrices coincide at entries with $i$ or $j$ in $\mathcal M_n$, while their difference at the remaining off-diagonal entries equals $\widehat\pi_{ij}-\pi_{ij}$. Therefore,
$
\frac{\sum\nolimits_{i\neq j}[\widehat\Pi^{(n)}-\Pi_0^{(n)}]_{ij}^2}{n(n-1)}\leq\frac3{16}\{\lVert\widehat\gamma-\gamma_0\rVert^2\frac{\sum\nolimits_{i\neq j}\lVert W_{ij}\rVert^2}{n(n-1)}+\frac2n\sum\nolimits_{i=1}^n(\widehat A_i-A_i)^2\}.
$ 
The dyadic covariate average is $O_p(1)$ by \Cref{asm:parametric_link_estimation}. The first asserted rate and $\widehat\gamma-\gamma_0=O_p(m_n^{-1})$ then establish the second asserted rate.
\end{proof}

\begin{proof}[Proof of \Cref{prop:utility_criterion_uniform}]
For $H\in\{\Pi_0^{(n)},\widehat\Pi^{(n)}\}$, write $\mu_n^H(\theta)\equiv\mu_n(\theta;H)$, $q_n^H(\theta)\equiv\bar H\mu_n^H(\theta)$, and $\eta_n^H(\theta)\equiv X^{(n)}\beta+\alpha q_n^H(\theta)$. Superscripts $\Pi$ and $\widehat\Pi$ denote $H=\Pi_0^{(n)}$ and $H=\widehat\Pi^{(n)}$, respectively. Let $A_c\equiv\sup_{\theta\in\Theta_c}|\alpha|$ and $B_c\equiv\sup_{\theta\in\Theta_c}\lVert\beta\rVert$. By the definition of $\Theta_c$ in \Cref{subsec:theta_id}, $A_c\lVert f_\varepsilon\rVert_\infty\leq1-\kappa_c$. Define $h(v)\equiv\log\{F_\varepsilon(v)/(1-F_\varepsilon(v))\}$ and $w_i\equiv(1+\lVert X_i\rVert)^{2s+2}$. Since $h(v)=\ell(1,v)-\ell(0,v)$, integrating the derivative bound in \Cref{asm:utility_npl_regular}(i) gives
$|\ell(y,v)|\leq|\ell(y,0)|+C\int_0^{|v|}(1+t^s)\,dt=|\ell(y,0)|+C|v|+ C|v|^{s+1}/(s+1)\leq C_\ell(1+|v|^{s+1}),$ 
for some $C_\ell<\infty$. Hence,
$
|h(v)|+\max_{y\in\{0,1\}}|\ell(y,v)|\leq3C_\ell(1+|v|^{s+1}).
$
Since $|\eta_i^H(\theta)|\leq B_c\lVert X_i\rVert+A_c$, it follows that
\begin{align}\label{eq:w_i}
|h(\eta_i^H(\theta))|^2+\max_{y\in\{0,1\}}|\ell(y,\eta_i^H(\theta))|^2 &\leq 9C_\ell^2(1+|\eta_i^H(\theta)|^{s+1})^2\\
&\leq 18C_\ell^2\left\{1+(B_c\lVert X_i\rVert+A_c)^{2s+2}\right\}\leq C_0w_i,\notag
\end{align}
where $C_0<\infty$ is independent of $i,n,H$, and $\theta$. Since $\zeta>2s+2$, the covariate moment condition implies $\mathbb E[w_i]<\infty$.

\emph{Step 1: Uniform convergence of the oracle criterion.}
For $\theta=(\alpha,\beta')'$ and $\widetilde\theta=(\widetilde\alpha,\widetilde\beta')'$ in $\Theta_c$, subtracting the oracle equilibrium payoff-index equations gives
$
\eta_n^\Pi(\theta)-\eta_n^\Pi(\widetilde\theta)=X^{(n)}(\beta-\widetilde\beta)+(\alpha-\widetilde\alpha)q_n^\Pi(\widetilde\theta)+\alpha\bar\Pi_0^{(n)}\{\mu_n^\Pi(\theta)-\mu_n^\Pi(\widetilde\theta)\}.
$ 
Since $q_{n,i}^\Pi(\widetilde\theta)\in[0,1]$, the Cauchy--Schwarz inequality gives $
|X_i'(\beta-\widetilde\beta)+(\alpha-\widetilde\alpha)q_{n,i}^\Pi(\widetilde\theta)|
\leq\lVert\theta-\widetilde\theta\rVert\{\lVert X_i\rVert^2+(q_{n,i}^\Pi(\widetilde\theta))^2\}^{1/2}.
$ 
Applying the Lipschitz continuity of $F_\varepsilon$ and the degree-weighted inequality established in the proof of \Cref{thm:theta_identification} then yields 
$\lVert\eta_n^\Pi(\theta)-\eta_n^\Pi(\widetilde\theta)\rVert_{\Pi_0^{(n)}}
\leq\lVert\theta-\widetilde\theta\rVert\left\{\sum\nolimits_{i=1}^n d_i^\Pi(1+\lVert X_i\rVert^2)\right\}^{1/2}+|\alpha| \lVert\mu_n^\Pi(\theta)-\mu_n^\Pi(\widetilde\theta)\rVert_{\Pi_0^{(n)}}\leq \lVert\theta-\widetilde\theta\rVert\left\{\sum\nolimits_{i=1}^n d_i^\Pi(1+\lVert X_i\rVert^2)\right\}^{1/2}+ A_c \lVert f_\varepsilon\rVert_\infty\lVert\eta_n^\Pi(\theta)-\eta_n^\Pi(\widetilde\theta)\rVert_{\Pi_0^{(n)}}.$ Since $A_c\lVert f_\varepsilon\rVert_\infty\leq1-\kappa_c$, rearranging gives
$
\lVert\eta_n^\Pi(\theta)-\eta_n^\Pi(\widetilde\theta)\rVert_{\Pi_0^{(n)}}\leq\frac{\lVert\theta-\widetilde\theta\rVert}{\kappa_c}\{\sum\nolimits_{i=1}^n d_i^\Pi(1+\lVert X_i\rVert^2)\}^{1/2}.
$
Because $d_i^\Pi\leq n-1$ and $\mathbb E\lVert X_i\rVert^2<\infty$,
\begin{equation}\label{eq:index_bound}
    \frac{\lVert\eta_n^\Pi(\theta)-\eta_n^\Pi(\widetilde\theta)\rVert_{\Pi_0^{(n)}}}{\sqrt{n(n-1)}}\leq\frac{\lVert\theta-\widetilde\theta\rVert}{\kappa_c}\left\{\frac1n\sum\nolimits_{i=1}^n(1+\lVert X_i\rVert^2)\right\}^{1/2}=O_p(1)\lVert\theta-\widetilde\theta\rVert.
\end{equation}

To control the contribution of low-degree agents, retain $D_i$ and $L_n^H(t)$ from Step~1 of the proof of \Cref{thm:theta_identification}. Since $\mathbb E[w_i^{1+\delta/2}]<\infty$ by \Cref{asm:utility_npl_regular}(i), H\"older's inequality gives 
$
\frac1n\sum\nolimits_{i=1}^nw_i\mathbf1\{d_i^\Pi<(n-1)t\}\leq\{\frac1n\sum\nolimits_{i=1}^nw_i^{1+\delta/2}\}^{2/(2+\delta)}(L_n^{\Pi_0^{(n)}}(t))^{\delta/(2+\delta)}.
$ 
The first factor is $O_p(1)$, while \eqref{eq:theta_proof_degree_truncation} gives $L_n^{\Pi_0^{(n)}}(t)\leq\Pr(D_1<2t)+o_p(1)$. Since $D_1>0$ almost surely, the fraction $L_n^{\Pi_0^{(n)}}(t)$ of low-degree agents, and hence their weighted contribution, vanishes as $n\to\infty$ followed by $t\downarrow0$. Moreover, $\mathbb E[w_1\mathbf1\{\lVert X_1\rVert>K\}]\to0$ as $K\to\infty$ by dominated convergence.

For fixed $K>0$, let $L_K\equiv\sup_{|v|\leq A_c+B_cK}|h'(v)|<\infty$. On the set $\{i:d_i^\Pi\geq(n-1)t,\ \lVert X_i\rVert\leq K\}$, the mean-value theorem gives
$
|h(\eta_{n,i}^\Pi(\theta))-h(\eta_{n,i}^\Pi(\widetilde\theta))|\leq L_K|\eta_{n,i}^\Pi(\theta)-\eta_{n,i}^\Pi(\widetilde\theta)|.
$
For the remaining agents, \eqref{eq:w_i} implies that the squared difference is bounded by $4C_0w_i$. Consequently,
\begin{align}\label{eq:h_truncation}
\frac{\sum\nolimits_{i=1}^n|h(\eta_{n,i}^\Pi(\theta))-h(\eta_{n,i}^\Pi(\widetilde\theta))|^2}{n}&\leq \frac{L_K^2}{(n-1)t}\frac{\sum\nolimits_{i=1}^n d_i^\Pi|\eta_{n,i}^\Pi(\theta)-\eta_{n,i}^\Pi(\widetilde\theta)|^2}{n} \\
& +\frac{4C_0\sum\nolimits_{i=1}^nw_i\left\{\mathbf1\{d_i^\Pi<(n-1)t\}+\mathbf1\{\lVert X_i\rVert>K\}\right\}}{n}.\notag
\end{align}
The first term on the right-hand side is $L_K^2\lVert\eta_n^\Pi(\theta)-\eta_n^\Pi(\widetilde\theta)\rVert_{\Pi_0^{(n)}}^2/(tn(n-1))$ and hence is $O_p(\lVert\theta-\widetilde\theta\rVert^2/t)$ by the bound in \eqref{eq:index_bound}.  The second term can be made arbitrarily small in probability by the weighted low-degree bound and covariate-tail integrability, taking $n\to\infty$, followed by $t\downarrow0$ and $K\to\infty$. Thus, the oracle log odds are stochastically equicontinuous in empirical mean square.

Conditional on $\mathcal C_n$, the outcomes $Y_{n,i}$ are independent Bernoulli variables with means $\mu_{n,i}^0$ and variances bounded by $1/4$. Hence,
$
Q_n(\theta)-\bar Q_n(\theta)=n^{-1}\sum\nolimits_{i=1}^n(Y_{n,i}-\mu_{n,i}^0)h(\eta_{n,i}^\Pi(\theta)).
$
For each fixed $\theta$, $\text{Var}(Q_n(\theta)-\bar Q_n(\theta)\mid \mathcal C_n)\leq C_0(4n^2)^{-1}\sum\nolimits_{i=1}^nw_i=O_p(n^{-1})$. Since $|Y_{n,i}-\mu_{n,i}^0|\leq1$, Cauchy--Schwarz inequality gives
$
|(Q_n-\bar Q_n)(\theta)-(Q_n-\bar Q_n)(\widetilde\theta)|\leq\{\frac1n\sum\nolimits_{i=1}^n|h(\eta_{n,i}^\Pi(\theta))-h(\eta_{n,i}^\Pi(\widetilde\theta))|^2\}^{1/2}.
$ 
A finite cover of the compact parameter space $\Theta_c$, conditional Chebyshev's inequality, and the preceding stochastic equicontinuity yield
$
\sup_{\theta\in\Theta_c}|Q_n(\theta)-\bar Q_n(\theta)|=o_p(1).
$

\emph{Step 2: Uniform approximation of the feasible criterion.}
For $v\in[0,1]^n$ and $d_i^\Pi>0$, row normalization gives
$
d_i^\Pi[(\overline{\widehat\Pi}^{(n)}-\bar\Pi_0^{(n)})v]_i=\sum\nolimits_{j=1}^n[\widehat\Pi^{(n)}-\Pi_0^{(n)}]_{ij}\{v_j-(\overline{\widehat\Pi}^{(n)}v)_i\}.
$
Since $\pi_{ij}>0$ for $i\neq j$, $d_i^\Pi=0$ implies that all link statuses incident to agent $i$ are observed and equal to zero. The corresponding row of $\widehat\Pi^{(n)}$ has only zeros. As the squared difference between row-normalized averages lies in $[0,1]$, the preceding identity gives
\[
d_i^\Pi|[(\overline{\widehat\Pi}^{(n)}-\bar\Pi_0^{(n)})v]_i|^2\leq |\sum\nolimits_{j=1}^n[\widehat\Pi^{(n)}-\Pi_0^{(n)}]_{ij}\{v_j-(\overline{\widehat\Pi}^{(n)}v)_i\}|\leq\sum\nolimits_{j=1}^n |[\widehat\Pi^{(n)}-\Pi_0^{(n)}]_{ij}  |.
\]
Summing over agents and applying Cauchy--Schwarz inequality then yield 
$\sup_{v\in[0,1]^n}$ $(n(n-1))^{-1}\lVert(\overline{\widehat\Pi}^{(n)}-\bar\Pi_0^{(n)})v\rVert_{\Pi_0^{(n)}}^2 \leq(n(n-1))^{-1}\sum\nolimits_{i\neq j}|[\widehat\Pi^{(n)}-\Pi_0^{(n)}]_{ij}|\leq \{(n(n-1))^{-1}\sum\nolimits_{i\neq j}[\widehat\Pi^{(n)}-\Pi_0^{(n)}]_{ij}^2 \}^{1/2},$ 
where the last term is $O_p(m_n^{-1/2})$ by \Cref{prop:first_stage_rates}.

For each $\theta\in\Theta_c$, subtracting the equilibrium payoff-index equations gives
$
\eta_n^{\widehat\Pi}(\theta)-\eta_n^\Pi(\theta)=\alpha\bar\Pi_0^{(n)}\{\mu_n^{\widehat\Pi}(\theta)-\mu_n^\Pi(\theta)\}+\alpha(\overline{\widehat\Pi}^{(n)}-\bar\Pi_0^{(n)})\mu_n^{\widehat\Pi}(\theta).
$
The degree-weighted inequality established in the proof of \Cref{thm:theta_identification} and the Lipschitz continuity of $F_\varepsilon$ give
\begin{align*}
\lVert\eta_n^{\widehat\Pi}(\theta)-\eta_n^\Pi(\theta)\rVert_{\Pi_0^{(n)}}
&\leq|\alpha|\lVert\mu_n^{\widehat\Pi}(\theta)-\mu_n^\Pi(\theta)\rVert_{\Pi_0^{(n)}} +|\alpha|\lVert(\overline{\widehat\Pi}^{(n)}-\bar\Pi_0^{(n)})\mu_n^{\widehat\Pi}(\theta)\rVert_{\Pi_0^{(n)}}\\
&\leq|\alpha|\lVert f_\varepsilon\rVert_\infty\lVert\eta_n^{\widehat\Pi}(\theta)-\eta_n^\Pi(\theta)\rVert_{\Pi_0^{(n)}}+|\alpha|\lVert(\overline{\widehat\Pi}^{(n)}-\bar\Pi_0^{(n)})\mu_n^{\widehat\Pi}(\theta)\rVert_{\Pi_0^{(n)}}.
\end{align*}
Since $|\alpha|\lVert f_\varepsilon\rVert_\infty\leq1-\kappa_c$ and $\mu_n^{\widehat\Pi}(\theta)\in[0,1]^n$, rearranging yields
\[
\sup_{\theta\in\Theta_c} \lVert\eta_n^{\widehat\Pi}(\theta)-\eta_n^\Pi(\theta)\rVert_{\Pi_0^{(n)}}\leq \frac{A_c}{\kappa_c} \sup_{v\in[0,1]^n} \lVert(\overline{\widehat\Pi}^{(n)}-\bar\Pi_0^{(n)})v\rVert_{\Pi_0^{(n)}} = o_p(\sqrt{n(n-1)}).
\]
Applying the truncation argument in \eqref{eq:h_truncation} with $\eta_n^\Pi(\widetilde\theta)$ replaced by $\eta_n^{\widehat\Pi}(\theta)$ then gives
$
\sup_{\theta\in\Theta_c}\frac1n\sum\nolimits_{i=1}^n|h(\eta_{n,i}^{\widehat\Pi}(\theta))-h(\eta_{n,i}^\Pi(\theta))|^2=o_p(1).
$
Finally, $\ell(y,v)=yh(v)-\log\{1+\exp(h(v))\}$ is one-Lipschitz as a function of $h(v)$ for $y\in\{0,1\}$. Thus,
$
\sup_{\theta\in\Theta_c}|\widehat Q_n(\theta)-Q_n(\theta)|\leq\{\sup_{\theta\in\Theta_c}\frac1n\sum\nolimits_{i=1}^n|h(\eta_{n,i}^{\widehat\Pi}(\theta))-h(\eta_{n,i}^\Pi(\theta))|^2\}^{1/2}=o_p(1).
$
Together with Step~1, this establishes uniform convergence of $\widehat Q_n$ to $\bar Q_n$.

\emph{Step 3: Consistency of the equilibrium-criterion maximizer.}
Define the log-likelihood benchmark $B_n\equiv n^{-1}\sum\nolimits_{i=1}^n\{\mu_{n,i}^0\log\mu_{n,i}^0+(1-\mu_{n,i}^0)\log(1-\mu_{n,i}^0)\}$. For $u,v\in(0,1)$, let $\mathrm{KL}(u\|v)\equiv u\log(u/v)+(1-u)\log\{(1-u)/(1-v)\}$ denote the Bernoulli Kullback--Leibler divergence. Then
$
B_n-\bar Q_n(\theta)=n^{-1}\sum\nolimits_{i=1}^n\mathrm{KL}(\mu_{n,i}^0\|\mu_{n,i}^\Pi(\theta))\geq0.
$
Fix $K>0$ and let $b_K\equiv F_\varepsilon(-A_c-B_cK)\{1-F_\varepsilon(A_c+B_cK)\}>0$. On $\{\lVert X_i\rVert\leq K\}$, $\mu_{n,i}^\Pi(\theta_0)\{1-\mu_{n,i}^\Pi(\theta_0)\}\geq b_K$, so the inequality $\mathrm{KL}(u\|v)\leq(u-v)^2/\{v(1-v)\}$ bounds the corresponding divergence by $b_K^{-1}|\mu_{n,i}^0-\mu_{n,i}^\Pi(\theta_0)|^2$.

On $\{\lVert X_i\rVert>K\}$, the negative Bernoulli entropy $u\log u+(1-u)\log(1-u)\leq 0$, so $\mathrm{KL}(u\|v)\leq-u\log v-(1-u)\log(1-v)$. Taking $u=\mu_{n,i}^0$ and $v=\mu_{n,i}^\Pi(\theta_0)$, the right-hand side is bounded by $\max_{y\in\{0,1\}}|\ell(y,\eta_{n,i}^\Pi(\theta_0))|\leq\sqrt{C_0}w_i^{1/2}$ by \eqref{eq:w_i}. Combining the two bounds gives
$
0\leq B_n-\bar Q_n(\theta_0)\leq b_K^{-1}\lVert\mu_n^\Pi(\theta_0)-\mu_n^0\rVert_{2,n}^2+\sqrt{C_0}\sum\nolimits_{i=1}^nw_i^{1/2}\mathbf1\{\lVert X_i\rVert>K\}/n.
$
The first term is $o_p(1)$ for fixed $K$ by \Cref{thm:theta_identification}. The second vanishes as $n\to\infty$ and then $K\to\infty$ by the law of large numbers and dominated convergence, since $\mathbb E[w_1^{1/2}]\leq (\mathbb E[w_1])^{1/2}<\infty$. Hence $B_n-\bar Q_n(\theta_0)=o_p(1)$.

For every $\delta>0$, Pinsker's inequality (Lemma~2.5 of \citet{tsybakov2009introduction}) and \Cref{thm:theta_identification} imply, with probability approaching one,
$
\inf_{\theta\in\Theta_c:\,\lVert\theta-\theta_0\rVert\geq\delta}\{B_n-\bar Q_n(\theta)\}\geq2\inf_{\theta\in\Theta_c:\,\lVert\theta-\theta_0\rVert\geq\delta}\lVert\mu_n^\Pi(\theta)-\mu_n^0\rVert_{2,n}^2\geq2c_\delta.
$ 
Since $B_n-\bar Q_n(\theta_0)=o_p(1)$, $\bar Q_n(\theta_0)-\bar Q_n(\theta)\geq c_\delta$ uniformly over $\{\theta\in\Theta_c:\lVert\theta-\theta_0\rVert\geq\delta\}$, with probability approaching one. Uniform convergence in Steps~1--2 and compactness then establish consistency of every measurable maximizer of $\widehat Q_n$.
\end{proof}

\begin{lemma}[Weighted anchored-triad expansion]
\label{lem:utility_weighted_triad_expansion}
Suppose \Cref{asm:link,asm:egocentric_sampling,asm:parametric_link_estimation,asm:tetrad_logit_regular,asm:utility_weighted_first_stage} hold. Let $p\equiv4+\delta_R$. 
For any fixed $1<b<2$ and $4<r<p$, define $r_{i,n}\equiv\widehat A_i-A_i-2(m_{i,n}J_i)^{-1}\sum\nolimits_{k\in\mathcal M_{n,-i}}\bar s^A_{i,k}$. Then
$
n^{-1}\sum_{i=1}^n \big[( m_n|r_{i,n}|/B_i^A )^b+( m_n(\widehat A_i-A_i)^2/B_i^A)^b \big]=O_p(1)$ and $n^{-1}\sum_{i=1}^n|\widehat A_i-A_i|^r=O_p(m_n^{-r/2})$.
\end{lemma}

\begin{proof}[Proof of \Cref{lem:utility_weighted_triad_expansion}]
Retain $\mathbb E_i$, $\Pr_i$, $\mathcal E_{i,n}$, and $W_{i,n}^{\max}$ from the proof of \Cref{prop:first_stage_rates}, and $S^A_{i,n}$, $\mathcal H^A_{i,n}$, and $\widetilde A_i$ from the proof of \Cref{thm:triad_estimation}. Since $0<d(Z_i,A_i)\leq1$, \Cref{asm:utility_weighted_first_stage} implies $\mathbb E[(B_i^A)^p]<\infty$. Moreover, $J_iB_i^A\geq1$ and $0<J_i\leq1$ almost surely. Define
$
\bar S^A_{i,n}\equiv 2m_{i,n}^{-1}\sum\nolimits_{k\in\mathcal M_{n,-i}}\bar s^A_{i,k}$, $\widetilde e_{i,n}\equiv\widetilde A_i-A_i$, and $\widetilde r_{i,n}\equiv\widetilde e_{i,n}-J_i^{-1}\bar S^A_{i,n}.
$ 
Throughout the proof, $C_u$, $C_b$, $C_p$, $C_r$, and $C_K$ denote generic finite positive constants that may change from line to line but do not depend on $i$ or $n$. The same convention applies to the positive constants $c_b$ and $c_r$ in exponential bounds.

\emph{Step 1: Linearization and weighted error bounds for $\widetilde A_i$.} 
For $u\geq2$, let $T_{i,jk}$ denote either $s^A_{i,jk}(A_i,\gamma_0)$ or $-\partial_a s^A_{i,jk}(A_i,\gamma_0)-J_i$. The conditional information identity established in the proof of \Cref{prop:first_stage_rates} gives
$
\mathbb E_i[s^A_{i,jk}(A_i,\gamma_0)]=0$, $\mathbb E_i[(s^A_{i,jk}(A_i,\gamma_0))^2]=\mathbb E_i[-\partial_a s^A_{i,jk}(A_i,\gamma_0)]=J_i.$
Since $|s^A_{i,jk}(A_i,\gamma_0)|\leq2$ and $0\leq-\partial_a s^A_{i,jk}(A_i,\gamma_0)\leq1$, both choices of $T_{i,jk}$ satisfy
$
\mathbb E_i[T_{i,jk}]=0$, $\mathbb E_i[T_{i,jk}^2]\leq J_i$, and $\mathbb E_i[|T_{i,jk}|^u]\leq2^{u-2}J_i.$

The permutation identity in \eqref{eq:permutation} remains valid when $s^A_{i,jk}(A_i,\gamma_0)$ is replaced by either choice of $T_{i,jk}$, since every unordered comparison pair appears equally often. Conditional on $(Z_i,A_i,\mathcal M_n)$, the $\lfloor m_{i,n}/2\rfloor$ terms in each inner average are independent and centered. Applying Rosenthal's inequality \citep{rosenthal1970subspaces} to these terms and Jensen's inequality to the permutation average gives
$\mathbb E_i[|\binom{m_{i,n}}{2}^{-1}\sum\nolimits_{j,k\in\mathcal M_{n,-i}:\,j<k}T_{i,jk}|^u]$ $ 
\leq R_u\{(\frac{J_i}{\lfloor m_{i,n}/2\rfloor})^{u/2}+\frac{\mathbb E_i[|T_{i,jk}|^u]}{\lfloor m_{i,n}/2\rfloor^{u-1}}\}\leq C_u\{(J_i/m_{i,n})^{u/2}+J_im_{i,n}^{1-u}\},$
where $R_u,C_u<\infty$ depend only on $u$, and the last inequality uses  $\mathbb E_i[|T_{i,jk}|^u]\leq2^{u-2}J_i$ and $\lfloor m_{i,n}/2\rfloor\geq m_{i,n}/3$ for $m_{i,n}\geq2$. Applying this bound to both choices of $T_{i,jk}$ establishes the required moment bounds for $S^A_{i,n}(A_i,\gamma_0)$ and $\mathcal H^A_{i,n}(A_i,\gamma_0)-J_i$.

Conditional on $(Z_i,A_i,\mathcal M_n)$, the projected scores $\bar s^A_{i,k}$ are independent and centered. By conditional Jensen's inequality, $\mathbb E_i[|\bar s^A_{i,k}|^u]\leq\mathbb E_i[|s^A_{i,jk}(A_i,\gamma_0)|^u]\leq2^{u-2}J_i$ for $u\ge 2$. Applying Rosenthal's inequality also to $\bar S^A_{i,n}$ and combining the bounds yield
\[
\mathbb E_i\left[|S^A_{i,n}(A_i,\gamma_0)|^u+|\mathcal H^A_{i,n}(A_i,\gamma_0)-J_i|^u+|\bar S^A_{i,n}|^u\right]\leq 3C_u\left\{\left(J_i/m_{i,n}\right)^{u/2}+J_im_{i,n}^{1-u}\right\},
\]
which is referred to as the combined conditional moment bound. Taking $\mathcal I=\{i\}$ in Step~2 of the proof of \Cref{thm:triad_estimation} gives
$
\mathbb E_i[|S^A_{i,n}(A_i,\gamma_0)-\bar S^A_{i,n}|^2]\leq36\binom{m_{i,n}}{2}^{-1}.
$

On $\mathcal E_{i,n}$, \eqref{eq:A_i_bound} and the definition of $\mathcal E_{i,n}$ give $|\widetilde e_{i,n}|\leq1/2$. Moreover, applying the mean-value theorem yields 
$
\widetilde r_{i,n}=(S^A_{i,n}(A_i,\gamma_0)-\bar S^A_{i,n})/J_i+S^A_{i,n}(A_i,\gamma_0)(\mathcal H^A_{i,n}(a_i^*,\gamma_0)^{-1}- J_i^{-1}),
$
where $a_i^*$ is defined in \eqref{eq:A_i_bound}. The first term is the H\'ajek projection remainder. To bound the second, recall that $\mathcal H^A_{i,n}(a_i^*,\gamma_0)\geq e^{-2}\mathcal H^A_{i,n}(A_i,\gamma_0)\geq e^{-2}J_i/2$, where the first inequality is shown in Step 1 of the proof of \Cref{prop:first_stage_rates}. Moreover, $|\partial_a\mathcal H^A_{i,n}(a,\gamma_0)|\leq2\mathcal H^A_{i,n}(a,\gamma_0)$ implies
$
\left|\log\frac{\mathcal H^A_{i,n}(A_i,\gamma_0)}{\mathcal H^A_{i,n}(a_i^*,\gamma_0)}\right|\leq 2|\widetilde e_{i,n}|
$ and 
$
\left|\frac{\mathcal H^A_{i,n}(A_i,\gamma_0)}{\mathcal H^A_{i,n}(a_i^*,\gamma_0)}-1\right|\leq e^{2|\widetilde e_{i,n}|}-1\leq2e|\widetilde e_{i,n}|.
$
Combining these bounds with \eqref{eq:A_i_bound} gives
\[
|\widetilde r_{i,n}|\leq\frac{|S^A_{i,n}(A_i,\gamma_0)-\bar S^A_{i,n}|}{J_i}+\frac{2e^2|S^A_{i,n}(A_i,\gamma_0)|\,|\mathcal H^A_{i,n}(A_i,\gamma_0)-J_i|+4e^3|S^A_{i,n}(A_i,\gamma_0)|^2}{J_i^2}.
\]

When $m_{i,n}J_i\geq1$, $J_im_{i,n}^{1-2b}=(J_i/m_{i,n})^b(m_{i,n}J_i)^{1-b}\leq(J_i/m_{i,n})^b$. The preceding conditional moment bound gives
$
\mathbb E_i\left[|S^A_{i,n}(A_i,\gamma_0)|^{2b}+|\mathcal H^A_{i,n}(A_i,\gamma_0)-J_i|^{2b}+|\bar S^A_{i,n}|^{2b}\right]\leq 6C_u J_i^bm_{i,n}^{-b}
$ with $u=2b$. Because $b<2$, the above second moment and the Lyapunov's inequality yield 
$
\mathbb E_i\left[|S^A_{i,n}(A_i,\gamma_0)-\bar S^A_{i,n}|^b\right]\leq C_bm_{i,n}^{-b}.
$ 
Cauchy--Schwarz inequality also gives
$
\mathbb E_i[|S^A_{i,n}(A_i,\gamma_0)|^b|\mathcal H^A_{i,n}(A_i,\gamma_0)-J_i|^b]\leq 6C_uJ_i^bm_{i,n}^{-b}.
$
Applying these bounds to the preceding inequality for $|\widetilde r_{i,n}|$, together with $|\widetilde e_{i,n}|\leq 2e^2J_i^{-1}|S^A_{i,n}(A_i,\gamma_0)|$ on $\mathcal E_{i,n}$ from \eqref{eq:A_i_bound}, yields
$
\mathbb E_i[\{( m_{i,n}|\widetilde r_{i,n}|/B_i^A )^b+( m_{i,n}\widetilde e_{i,n}^2/B_i^A )^b\}\mathbf1_{\mathcal E_{i,n}}]\leq C_b\{(J_iB_i^A)^{-b}+(m_{i,n}/(J_i^2B_i^A))^b( J_i/m_{i,n} )^b\}\leq C_b
$ since $J_iB_i^A\geq 1$.  

When $m_{i,n}J_i<1$, use $|\widetilde e_{i,n}|\leq1/2$ on $\mathcal E_{i,n}$. Since $\mathbb E_i[|\bar S^A_{i,n}|^2]\leq4J_i/m_{i,n}$, the triangle inequality and Lyapunov's inequality give
$
\mathbb E_i[\{( m_{i,n}|\widetilde r_{i,n}|/B_i^A )^b+( m_{i,n}\widetilde e_{i,n}^2/B_i^A )^b\}\mathbf1_{\mathcal E_{i,n}}]$ $\leq   C_b \{ ( m_{i,n}/(J_iB_i^A) )^b ( J_i/m_{i,n}  )^{b/2}+ ( m_{i,n}/B_i^A )^b \}\leq C_b
$, where the last inequality follows from $m_{i,n}J_i<1$ and $J_iB_i^A\geq1$. Thus, the normalized moments are bounded on $\mathcal E_{i,n}$ in both cases.

On $\mathcal E_{i,n}^c$, the argument leading to \eqref{eq:remainder_pth}, applied with $p=4+\delta_R$, yields
$\mathbb E_i[|\widetilde e_{i,n}|^p]\leq C_pm_{i,n}^2(J_iB_i^A)^p$,
by the definition of $B_i^A$. 
Combining this bound with \eqref{eq:prob_complement} and applying H\"older's inequality with $p>2b$ yields, for some $C_b,c_b>0$,
\begin{align*}
\mathbb E_i\left[\left(m_{i,n}|\widetilde e_{i,n}|/B_i^A\right)^b\mathbf1_{\mathcal E_{i,n}^c}\right] &\leq C_bJ_i^{-2b/p}(m_{i,n}J_i)^{b+2b/p}e^{-c_bm_{i,n}J_i}\leq C_b(B_i^A)^b, \\
\mathbb E_i\left[\left( m_{i,n}\widetilde e_{i,n}^2/B_i^A\right)^b\mathbf1_{\mathcal E_{i,n}^c}\right] &\leq C_b(B_i^A)^bJ_i^{b-4b/p}(m_{i,n}J_i)^{b+4b/p}e^{-c_bm_{i,n}J_i}\leq C_b(B_i^A)^b.
\end{align*}
The last inequalities use $\sup_{t>0}t^ae^{-ct}<\infty$ for $a,c>0$, $J_i^{-2b/p}\leq(B_i^A)^b$ since $J_iB_i^A\geq1$ and $p>2$, and $J_i^{b-4b/p}\leq1$ since $p>4$ and $0<J_i\leq1$.

It remains to control the projected score on $\mathcal E_{i,n}^c$. By Cauchy--Schwarz inequality, the preceding conditional moment bound with $u=2b$, and \eqref{eq:prob_complement},
\[
\mathbb E_i\left[\left(m_{i,n}|\bar S^A_{i,n}|/(J_iB_i^A)\right)^b\mathbf1_{\mathcal E_{i,n}^c}\right] \leq C_b (J_iB_i^A)^{-b}\left\{(m_{i,n}J_i)^{b/2}+(m_{i,n}J_i)^{1/2}\right\}e^{-c_bm_{i,n}J_i},
\]
which is bounded by $C_b$ by $J_iB_i^A\geq1$ and $\sup_{t>0}t^ae^{-ct}<\infty$ for $a,c>0$. Since $\widetilde r_{i,n}=\widetilde e_{i,n}-J_i^{-1}\bar S^A_{i,n}$, the triangle inequality and the preceding bounds, together with $J_i^{-2b/p}\leq(B_i^A)^b$ and $B_i^A\geq1$, yield
$
\mathbb E_i[ \{ ( m_{i,n}|\widetilde r_{i,n}|/B_i^A  )^b+ ( m_{i,n}\widetilde e_{i,n}^2/B_i^A  )^b\}\mathbf1_{\mathcal E_{i,n}^c}]\leq (2^b+1)C_b(B_i^A)^b.
$
Combining the bounds on $\mathcal E_{i,n}$ and $\mathcal E_{i,n}^c$, using $\mathbb E[(B_i^A)^p]<\infty$ and $m_{i,n}\in\{m_n-1,m_n\}$, and applying Markov's inequality after averaging over agents give
$
n^{-1}\sum_{i=1}^n\left[\left( m_n|\widetilde r_{i,n}|/B_i^A \right)^b+\left( m_n\widetilde e_{i,n}^2/B_i^A \right)^b\right]=O_p(1).
$

\emph{Step 2: Effect of estimating $\gamma_0$.}
Write $\delta_{i,n}\equiv\widehat A_i-\widetilde A_i$ and, for $K>0$, let $\mathcal G_K\equiv\{m_n\lVert\widehat\gamma-\gamma_0\rVert\leq K\}$. 
Throughout this step, $C_K>0$ denotes a generic finite constant that may change from line to line and depend on $K$ and other fixed constants, but not on $i$ or $n$. By \Cref{thm:tetrad_estimation}, $\lim_{K\to\infty}\limsup_{n\to\infty}\Pr(\mathcal G_K^c)=0$. Define
$
W_{i,n}^*\equiv\binom{m_{i,n}}2^{-1}\sum\nolimits_{j,k\in\mathcal M_{n,-i}:\,j<k}|S_{i,jk}|\lVert\widetilde W_{i,jk}\rVert.
$
Jensen's inequality, the definition of $B_i^A$, and \eqref{eq:W_max_moment} imply
$
\mathbb E_i[(W_{i,n}^*)^p]\leq(J_iB_i^A)^p$ and $\mathbb E_i[(W_{i,n}^{\max})^p]\leq\binom{m_{i,n}}2(J_iB_i^A)^p.$

On $\mathcal G_K$, \eqref{eq:triad_score_lipschitz} gives $\sup_a|S^A_{i,n}(a,\widehat\gamma)-S^A_{i,n}(a,\gamma_0)|\leq KW_{i,n}^*/(2m_n)$. 
On $\mathcal E_{i,n}$, Step~1 of the proof of \Cref{prop:first_stage_rates} establishes that $\widetilde A_i\in(A_i-1,A_i+1)$ and that $S^A_{i,n}(a,\gamma_0)$ has opposite signs at $a=A_i-1$ and $a=A_i+1$, each with absolute value at least $e^{-2}J_i/4$. Hence, on $\mathcal G_K\cap\mathcal E_{i,n}\cap\{KW_{i,n}^*/m_n\leq e^{-2}J_i/4\}$, replacing $\gamma_0$ with $\widehat\gamma$ changes the score by at most $e^{-2}J_i/8$, so the score remains positive at $A_i-1$ and negative at $A_i+1$. Thus, $\widehat A_i$ also lies in $(A_i-1,A_i+1)$. Applying the mean-value theorem to $S^A_{i,n}(\cdot,\gamma_0)$ and using the established curvature bound $\mathcal H^A_{i,n}(a,\gamma_0)\geq e^{-2}J_i/2$ throughout this interval yield
$
|\delta_{i,n}|\leq
|S^A_{i,n}(\widehat A_i,\widehat\gamma)-S^A_{i,n}(\widehat A_i,\gamma_0)|/\mathcal H^A_{i,n}(a_i^\dagger,\gamma_0)\leq (KW_{i,n}^*/(2m_n))/(e^{-2}J_i/2) = e^2KW_{i,n}^*/(m_nJ_i). 
$ 
The conditional moment bound for $W_{i,n}^*$ yields
\[
\mathbb E_i\left[\left(m_n|\delta_{i,n}|/B_i^A\right)^b\mathbf1_{\mathcal G_K\cap\mathcal E_{i,n}\cap\{KW_{i,n}^*/m_n\leq e^{-2}J_i/4\}}\right]\leq (e^2K)^b\mathbb E_i[(W_{i,n}^*)^b]/(J_iB_i^A)^b\leq C_{K}.
\]

On $\mathcal G_K$, the argument in Step 2 of the proof of \Cref{prop:first_stage_rates} gives $|\delta_{i,n}|\leq W_{i,n}^{\max}\lVert\widehat\gamma-\gamma_0\rVert/2\leq  KW_{i,n}^{\max}/(2m_n)$. 
By H\"older's inequality, \eqref{eq:prob_complement}, and the conditional $p$th-moment bound for $W_{i,n}^{\max}$, 
$
\mathbb E_i[ (m_n|\delta_{i,n}|/B_i^A )^b\mathbf1_{\mathcal G_K\cap\mathcal E_{i,n}^c}] \leq C_{K}(B_i^A)^{-b}\mathbb E_i[(W_{i,n}^{\max})^p]^{b/p}$ $\Pr\nolimits_i(\mathcal E_{i,n}^c)^{1-b/p}
 \leq C_{K}(m_{i,n}J_i)^{2b/p}J_i^{b-2b/p}e^{-c_bm_{i,n}J_i}\leq C_{K},
$
where the last inequality uses $p>2$, $J_i\leq1$, and $\sup_{t>0}t^ae^{-ct}<\infty$ for $a,c>0$.

For the event $\mathcal G_K\cap\mathcal E_{i,n}\cap\{KW_{i,n}^*/m_n>e^{-2}J_i/4\}$, Markov's inequality and the conditional moment bound for $W_{i,n}^*$ give
$
\Pr_i( KW_{i,n}^*/m_n> e^{-2}J_i/4)\leq C_{K}(B_i^A)^pm_n^{-p}.
$
This probability bound, H\"older's inequality, and the $p$th moment of $W_{i,n}^{\max}$ yield
$
\mathbb E_i [ ( m_n|\delta_{i,n}|/B_i^A )^b\mathbf1_{\mathcal G_K\cap\{KW_{i,n}^*m_n^{-1}>e^{-2}J_i/4\}} ]\leq C_Km_n^{b+2b/p-p}J_i^b(B_i^A)^{p-b}\leq C_K(B_i^A)^p,
$ 
because $b+2b/p-p<0$, $J_i\leq1$, and $B_i^A\geq1$. Combining the three bounds gives
$
\mathbb E_i [\left( m_n|\delta_{i,n}|/B_i^A\right)^b\mathbf1_{\mathcal G_K} ]\leq C_K\{1+(B_i^A)^p\}.
$

For the quadratic error $\delta_{i,n}^2$, Lyapunov's inequality gives 
$
\mathbb E_i[( m_n\delta_{i,n}^2/B_i^A)^b\mathbf1_{\mathcal G_K}]
\leq C_K\mathbb E_i[(W_{i,n}^{\max})^p]^{2b/p}m_n^{-b}(B_i^A)^{-b}
\leq C_Km_n^{-b+4b/p}J_i^{2b}(B_i^A)^b\leq C_K(B_i^A)^b,
$
since $p>4$ and $J_i\leq1$. Since $\mathbb E[(B_i^A)^p]<\infty$ and $\lim_{K\to\infty}\limsup_{n\to\infty}\Pr(\mathcal G_K^c)=0$, Markov's inequality yields 
$
n^{-1}\sum_{i=1}^n[ (m_n|\delta_{i,n}|/B_i^A)^b+(m_n\delta_{i,n}^2/B_i^A )^b]=O_p(1).
$
Since $\widehat A_i-A_i=\widetilde e_{i,n}+\delta_{i,n}$ and $r_{i,n}=\widetilde r_{i,n}+\delta_{i,n}$, this result and Step~1 establish the first assertion.

\emph{Step 3: Higher empirical moments.} 
On $\mathcal E_{i,n}$, \eqref{eq:A_i_bound} and the combined conditional moment bound with $u=r$ give $\mathbb E_i[|\widetilde e_{i,n}|^r\mathbf1_{\mathcal E_{i,n}}]\leq C_r\{(m_{i,n}J_i)^{-r/2}+(m_{i,n}J_i)^{1-r}\}\leq C_r(m_{i,n}J_i)^{-r/2}$ when $m_{i,n}J_i\geq1$, since $r>2$. When $m_{i,n}J_i<1$, $\mathbb E_i[|\widetilde e_{i,n}|^r\mathbf1_{\mathcal E_{i,n}}]\leq 2^{-r}\Pr_i(\mathcal E_{i,n})\leq 2^{-r}\leq (m_{i,n}J_i)^{-r/2}$,  since $|\widetilde e_{i,n}|\leq1/2$ on $\mathcal E_{i,n}$. On $\mathcal E_{i,n}^c$, H\"older's inequality, the conditional $p$th-moment bound $\mathbb E_i[|\widetilde e_{i,n}|^p]\leq C_pm_{i,n}^2(J_iB_i^A)^p$ established in Step~1, and \eqref{eq:prob_complement} imply
$\mathbb E_i[|\widetilde e_{i,n}|^r\mathbf1_{\mathcal E_{i,n}^c}]\leq C_rm_{i,n}^{2r/p}(J_iB_i^A)^r\exp(-c_rm_{i,n}J_i)\leq C_rm_{i,n}^{-r/2}(B_i^A)^r$.
The last inequality uses $J_i^{r(1/2-2/p)}\leq1$, since $p>4$ and $J_i\leq1$, and $\sup_{t>0}t^{r/2+2r/p}e^{-c_rt}<\infty$. By $\mathbb E[(B_i^A)^r]<\infty$, averaging over agents and applying Markov's inequality give
$
n^{-1}\sum\nolimits_{i=1}^n|\widetilde e_{i,n}|^r=O_p(m_n^{-r/2}).
$

For the plug-in error, the bound $|\delta_{i,n}|\leq KW_{i,n}^{\max}/(2m_n)$ on $\mathcal G_K$ established in Step~2, \eqref{eq:W_max_moment}, and Lyapunov's inequality give
$
\mathbb E_i[|\delta_{i,n}|^r\mathbf1_{\mathcal G_K}]\leq C_Km_n^{-r}\mathbb E_i[(W_{i,n}^{\max})^p]^{r/p}\leq C_Km_n^{-r+2r/p}(J_iB_i^A)^r.
$ 
Since $p>4$, $-r+2r/p<-r/2$, and $\mathbb E[(J_iB_i^A)^r]<\infty$ by Assumption~4.5. Applying Markov's inequality yields $n^{-1}\sum_{i=1}^n|\delta_{i,n}|^r\mathbf1_{\mathcal G_K}=o_p(m_n^{-r/2})$ for each fixed $K$. Together with $\lim_{K\to\infty}\limsup_{n\to\infty}\Pr(\mathcal G_K^c)=0$, this implies $n^{-1}\sum_{i=1}^n|\delta_{i,n}|^r=o_p(m_n^{-r/2})$. Combining this result with the oracle bound and $|\widehat A_i-A_i|^r\leq2^{r-1}(|\widetilde e_{i,n}|^r+|\delta_{i,n}|^r)$ establishes
$
n^{-1}\sum_{i=1}^n|\widehat A_i-A_i|^r=O_p(m_n^{-r/2}).
$
\end{proof}

\begin{proof}[Proof of \Cref{lem:utility_npl_replacement}]
Retain $r_{i,n}$ from \Cref{lem:utility_weighted_triad_expansion}. Let $p\equiv4+\min\{\delta,\delta_R\}$, where $\delta$ and $\delta_R$ are specified in \Cref{asm:parametric_link_estimation,asm:utility_weighted_first_stage}, respectively. For $H\in\{G^{(n)},\widehat\Pi^{(n)},\pi^{(n)}\}$, write $d_i^H\equiv d_i(H)$, abbreviated as $d_i^G$, $d_i^{\widehat\Pi}$, and $d_i^\pi$, respectively. For $t\geq1$ and $v=(v_i)_{i=1}^n$, define $\|v\|_{H,t}\equiv\{(n(n-1))^{-1}\sum_{i=1}^n d_i^H\|v_i\|^t\}^{1/t}$, where the Frobenius norm is used when $v_i$ is matrix-valued. For any matrix $M$, let $\|M\|_{\mathrm{op}}\equiv\sup_{\|x\|=1}\|Mx\|$. Let $C>0$ denote a generic finite constant that may change from line to line but does not depend on $i$ or $n$.

\emph{Step 1: First-stage estimation errors and degree bounds.}
Fix $r\in(4,p)$ and $b\in(p/(p-2),2)$. By \Cref{thm:tetrad_estimation,lem:utility_weighted_triad_expansion}, $\|\widehat\gamma-\gamma_0\|=O_p(m_n^{-1})$, $n^{-1}\sum_{i=1}^n|\widehat A_i-A_i|^r=O_p(m_n^{-r/2})$, and $n^{-1}\sum_{i=1}^n\{(m_n|r_{i,n}|/B_i^A)^b+(m_n(\widehat A_i-A_i)^2/B_i^A)^b\}=O_p(1)$.

Since $\max_i|\widehat A_i-A_i|^r\leq\sum_{i=1}^n|\widehat A_i-A_i|^r=O_p(nm_n^{-r/2})$, it follows that $\max_i|\widehat A_i-A_i|=O_p(n^{1/r}m_n^{-1/2})=o_p(1)$. The $p$th-moment condition in \Cref{asm:parametric_link_estimation} and a union bound give $\max_{i<j}\|W_{ij}\|=O_p(n^{2/p})$, so $\max_{i<j}|W_{ij}'(\widehat\gamma-\gamma_0)|=o_p(1)$. It then follows from $|(\log\Lambda)'|\leq1$ that $\max_{i<j}|\widehat\pi_{ij}/\pi_{ij}-1|=o_p(1)$.

Choose $\nu\in(1/p,1/4)$. $\Pr(\min_i d(Z_i,A_i)<n^{-\nu})\leq\sum_{i=1}^n\Pr(d(Z_i,A_i)^{-p}>n^{\nu p})\leq n^{1-\nu p}\mathbb E[d(Z_i,A_i)^{-p}]\to0$, where $\mathbb E[d(Z_i,A_i)^{-p}]<\infty$ follows from \Cref{asm:utility_weighted_first_stage}. Conditional on $(Z_i,A_i)$, the variables $\{\pi_{ij}:j\ne i\}$ are independent, bounded by one, and have common mean $d(Z_i,A_i)$. Bernstein's inequality gives, for every $\varepsilon\in(0,1)$,
\[
\Pr\left(\left|\frac{d_i^\pi}{(n-1)d(Z_i,A_i)}-1\right|>\varepsilon\mid Z_i,A_i\right)\leq2\exp\left\{-\frac{\varepsilon^2(n-1)d(Z_i,A_i)}{2(1+\varepsilon/3)}\right\}.
\]
A union bound yields
$
\Pr(\max_i|\frac{d_i^\pi}{(n-1)d(Z_i,A_i)}-1|>\varepsilon)\leq o(1)+2n\exp(-c_\varepsilon n^{1-\nu})\to0,
$ 
since $\Pr(\min_i d(Z_i,A_i)<n^{-\nu})=o(1)$. Hence, $d_i^\pi\geq(n-1)d(Z_i,A_i)/2$ uniformly with probability approaching one, implying $\min_i d_i^\pi\geq cn^{1-\nu}$ for some $c>0$.

Conditional on the agent primitives and $\mathcal M_n$, the centered link indicators $G_{ij}-\pi_{ij}$ are independent across unordered dyads. Applying the same Bernstein argument to the link indicators entering $G^{(n)}$ and $\widehat\Pi^{(n)}$, and using $\max_{i<j}|\widehat\pi_{ij}/\pi_{ij}-1|=o_p(1)$ for the remaining entries, yields
$
\max_{H\in\{G^{(n)},\widehat\Pi^{(n)}\}}\max_i|d_i^H/d_i^\pi-1|=o_p(1).
$ 
Combined with the uniform degree lower bound, this ensures positive degrees and $\|v\|_{H,t}=(1+o_p(1))\|v\|_{\pi,t}$ uniformly in $v$ for each fixed $t\geq1$.

Moreover, $d_i^\pi\geq(n-1)d(Z_i,A_i)/2$ gives, with probability approaching one,
\[
n^{-1}\sum_{i=1}^n\left\{\frac{(n-1)(1+\|X_i\|)^{s+3}B_i^A}{d_i^\pi}\right\}^p\leq2^pn^{-1}\sum_{i=1}^n\left\{\frac{(1+\|X_i\|)^{s+3}B_i^A}{d(Z_i,A_i)}\right\}^p=O_p(1),
\]
where the last equality follows from the law of large numbers and \Cref{asm:utility_weighted_first_stage}.

\emph{Step 2: Bounds on differences between row-normalized network matrices.}
For $H\in\{G^{(n)},\widehat\Pi^{(n)}\}$, define $\mathsf m_{ij}(H)\equiv\mathbf1\{H=G^{(n)}\text{ or }i\in\mathcal M_n\text{ or }j\in\mathcal M_n\}$ for $i\ne j$, and set $\mathsf m_{ii}(H)=0$. Then $H_{ij}-\pi_{ij}=\mathsf m_{ij}(H)(G_{ij}-\pi_{ij})+\{1-\mathsf m_{ij}(H)\}(\widehat\pi_{ij}-\pi_{ij})$.

For each $i<j$, consider the symmetric random matrix with $(i,j)$ and $(j,i)$ entries equal to $\mathsf m_{ij}(H)(G_{ij}-\pi_{ij})/\sqrt{d_i^\pi d_j^\pi}$ and all other entries zero. Conditional on the agent primitives and $\mathcal M_n$, these matrices are independent and centered, each with operator norm at most $(\min_i d_i^\pi)^{-1}$. Their squared matrices are diagonal, so the sum of their conditional second-moment matrices has operator norm bounded by $\max_i\sum_{j\ne i}\pi_{ij}(1-\pi_{ij})/(d_i^\pi d_j^\pi)\leq(\min_i d_i^\pi)^{-1}$. The matrix Bernstein inequality of \citet[Theorem~6.1]{tropp2012user} therefore gives, for $t>0$,
\[
\Pr\Big(\Big\|\Big(\frac{\mathsf m_{ij}(H)(G_{ij}-\pi_{ij})}{\sqrt{d_i^\pi d_j^\pi}}\Big)_{i,j=1}^n\Big\|_{\mathrm{op}}>t\mid(Z_i,A_i)_{i=1}^n,\mathcal M_n\Big)\leq2n\exp\left\{-\frac{(\min_i d_i^\pi)t^2}{2(1+t/3)}\right\}.
\]
By the degree lower bound, choosing $t=K\sqrt{n^{\nu-1}\log n}$ for sufficiently large fixed $K$ makes the right-hand side tend to zero with probability approaching one. Hence, the operator norm is $O_p(\sqrt{n^{\nu-1}\log n})$. Similarly, scalar Bernstein's inequality and a union bound give
\[
\Pr\left(\max_i\frac{|\sum_{j\ne i}\mathsf m_{ij}(H)(G_{ij}-\pi_{ij})|}{d_i^\pi}>t\mid(Z_i,A_i)_{i=1}^n,\mathcal M_n\right)\leq2n\exp\left\{-\frac{(\min_i d_i^\pi)t^2}{2(1+t/3)}\right\},
\]
so the maximum normalized row sum is also $O_p(\sqrt{n^{\nu-1}\log n})$.

The bound $\max_{i<j}|\widehat\pi_{ij}/\pi_{ij}-1|=o_p(1)$ from Step~1 and $|(\log\Lambda)'|\leq1$ imply, with probability approaching one,
$
|\widehat\pi_{ij}-\pi_{ij}|\leq C\pi_{ij}(|\widehat A_i-A_i|+|\widehat A_j-A_j|+\|W_{ij}\|\|\widehat\gamma-\gamma_0\|).
$ 
The degree bound in Step~1 and H\"older's inequality give
\[
\sum_{i=1}^n\frac{(\widehat A_i-A_i)^2}{d_i^\pi}\leq \frac{C}{m_n}\Big\{\frac{1}{n}\sum_{i=1}^n\Big(\frac{m_n(\widehat A_i-A_i)^2}{B_i^A}\Big)^b\Big\}^{\frac{1}{b}} \times\Big\{n^{-1}\sum_{i=1}^n\Big(\frac{B_i^A}{d(Z_i,A_i)}\Big)^{\frac{b}{b-1}}\Big\}^{\frac{b-1}{b}},
\]
which is $O_p(m_n^{-1})$ by \Cref{lem:utility_weighted_triad_expansion,asm:utility_weighted_first_stage}. Likewise, $\sum_{i=1}^n(d_i^\pi)^{-1}=O_p(1)$ by Step~1 and the law of large numbers. Bounding the operator norm by the Frobenius norm yields
\[
\begin{aligned}
&\Big\|\Big(\frac{\{1-\mathsf m_{ij}(H)\}(\widehat\pi_{ij}-\pi_{ij})}{\sqrt{d_i^\pi d_j^\pi}}\Big)_{i,j=1}^n\Big\|_{\mathrm{op}}^2\leq\sum_{i\ne j}\frac{(\widehat\pi_{ij}-\pi_{ij})^2}{d_i^\pi d_j^\pi}\\
&\leq C\sum_{i\ne j}\frac{(\widehat A_i-A_i)^2+(\widehat A_j-A_j)^2}{d_i^\pi d_j^\pi}+C\|\widehat\gamma-\gamma_0\|^2\sum_{i\ne j}\frac{\|W_{ij}\|^2}{d_i^\pi d_j^\pi}.
\end{aligned}
\]
The first term is $O_p(m_n^{-1})$ since $2(\sum_{i=1}^n(\widehat A_i-A_i)^2/d_i^\pi)(\sum_{j=1}^n1/d_j^\pi)=O_p(m_n^{-1})$. The second is $o_p(m_n^{-1})$ because $\sum_{i\ne j}\|W_{ij}\|^2/(d_i^\pi d_j^\pi)\leq Cn^{-2+2\nu}\sum_{i\ne j}\|W_{ij}\|^2=O_p(n^{2\nu})$, $\|\widehat\gamma-\gamma_0\|=O_p(m_n^{-1})$, and $n^{2\nu}/m_n\to0$. Consequently, the operator norm is $O_p(m_n^{-1/2})$.

The preceding bound on $|\widehat\pi_{ij}-\pi_{ij}|$ also gives
$
(d_i^\pi)^{-1}\sum_{j\ne i}\{1-\mathsf m_{ij}(H)\}|\widehat\pi_{ij}-\pi_{ij}|\leq C\{|\widehat A_i-A_i|+\sum_{j\ne i}\bar\pi_{ij}^{(n)}|\widehat A_j-A_j|+\|\widehat\gamma-\gamma_0\|\sum_{j\ne i}\bar\pi_{ij}^{(n)}\|W_{ij}\|\}.
$ 
By \Cref{lem:utility_weighted_triad_expansion} and $d_i^\pi\leq n-1$, $\|(\widehat A_i-A_i)_{i=1}^n\|_{\pi,r}^r\leq n^{-1}\sum_{i=1}^n|\widehat A_i-A_i|^r=O_p(m_n^{-r/2})$. Jensen's inequality and symmetry of $\pi^{(n)}$ give $\|(\sum_{j\ne i}\bar\pi_{ij}^{(n)}|\widehat A_j-A_j|)_{i=1}^n\|_{\pi,r}^r\leq\|(\widehat A_i-A_i)_{i=1}^n\|_{\pi,r}^r=O_p(m_n^{-r/2})$. Similarly, $\|(\sum_{j\ne i}\bar\pi_{ij}^{(n)}\|W_{ij}\|)_{i=1}^n\|_{\pi,r}^r\leq[n(n-1)]^{-1}\sum_{i\ne j}\pi_{ij}\|W_{ij}\|^r=O_p(1)$ by \Cref{asm:parametric_link_estimation} and $r<p$. Since $\|\widehat\gamma-\gamma_0\|=O_p(m_n^{-1})$, these bounds yield $\|((d_i^\pi)^{-1}\sum_{j\ne i}\{1-\mathsf m_{ij}(H)\}|\widehat\pi_{ij}-\pi_{ij}|)_{i=1}^n\|_{\pi,r}=O_p(m_n^{-1/2})$.

For any vector $v$, the row-normalization identity gives $[(\bar H-\bar\pi^{(n)})v]_i=(d_i^H)^{-1}\sum_{j=1}^n$ $(H_{ij}-\pi_{ij})\{v_j-(\bar\pi^{(n)}v)_i\}$. By the operator-norm bound above and $\max_i d_i^\pi/d_i^H=1+o_p(1)$, the first term on the right has $\|\cdot\|_{\pi,2}$ norm bounded by $O_p(\sqrt{n^{\nu-1}\log n}+m_n^{-1/2})\|v\|_{\pi,2}$. For the remaining term, the centered-link component of $|\sum_{j\ne i}(H_{ij}-\pi_{ij})|/d_i^H$ is uniformly $O_p(\sqrt{n^{\nu-1}\log n})$, while its estimated-probability component has $\|\cdot\|_{\pi,r}$ norm $O_p(m_n^{-1/2})$. Applying the degree-weighted Jensen inequality $\|\bar\pi^{(n)}v\|_{\pi,t}\leq\|v\|_{\pi,t}$ and H\"older's inequality with exponents $r$ and $2r/(r-2)$ therefore gives
\begin{equation}\label{eq:replacement_random_argument}
\|(\bar H-\bar\pi^{(n)})v\|_{\pi,2}\leq O_p(\sqrt{n^{\nu-1}\log n}+m_n^{-1/2})\|v\|_{\pi,2}+O_p(m_n^{-1/2})\|v\|_{\pi,2r/(r-2)}.
\end{equation}
The stochastic coefficients do not depend on $v$, so this inequality holds simultaneously for all $v$, including vectors depending on $H$. For $H=G^{(n)}$, the estimated-probability component vanishes, and the terms involving $m_n$ are omitted.

\emph{Step 3: Approximation of equilibrium probabilities.} 
For $H\in\{G^{(n)},\widehat\Pi^{(n)}\}$ and $\theta\in\Theta_c$, write $\mu^H\equiv\mu_n(\theta;H)$ and $q^H\equiv\bar H\mu^H$, with superscript $\pi$ for $H=\pi^{(n)}$. Conditional on the agent primitives and $\mathcal M_n$, $\mu^\pi$ and $q^\pi$ are fixed. The row-normalization identity in Step~2 gives $(d_i^H-d_i^\pi)/d_i^\pi=\sum_{j\ne i}(H_{ij}-\pi_{ij})/d_i^\pi$ and $[(\bar H-\bar\pi^{(n)})\mu^\pi]_i=(d_i^\pi/d_i^H)\sum_{j\ne i}(H_{ij}-\pi_{ij})(\mu_j^\pi-q_i^\pi)/d_i^\pi$. The decomposition in Step~2 separates each normalized sum into centered-link and estimated-probability components.

Conditional on the agent primitives and $\mathcal M_n$, the summands $\mathsf m_{ij}(H)(G_{ij}-\pi_{ij})$ and $\mathsf m_{ij}(H)(G_{ij}-\pi_{ij})(\mu_j^\pi-q_i^\pi)$ are independent across $j\ne i$, centered, and bounded by one, with the sum of conditional variances at most $d_i^\pi$. The conditional Rosenthal inequality used in the proof of \Cref{lem:utility_weighted_triad_expansion} bounds the $r$th conditional moment of either normalized sum by $C_r\{(d_i^\pi)^{-r/2}+(d_i^\pi)^{1-r}\}$. The bound $d_i^\pi\geq(n-1)d(Z_i,A_i)/2$ and $\mathbb E[d(Z_i,A_i)^{-p}]<\infty$ from Step~1 imply degree-weighted averages of these conditional moments of order $O_p(n^{-r/2})$. Hence, both centered-link components have $\|\cdot\|_{\pi,r}$ norms $O_p(n^{-1/2})$.

For the estimated-probability components, $|\mu_j^\pi-q_i^\pi|\leq1$, so their absolute values are bounded by $(d_i^\pi)^{-1}\sum_{j\ne i}\{1-\mathsf m_{ij}(H)\}|\widehat\pi_{ij}-\pi_{ij}|$, whose $\|\cdot\|_{\pi,r}$ norm is $O_p(m_n^{-1/2})$ by Step~2. Combining these bounds with $\max_i d_i^\pi/d_i^H=1+o_p(1)$ shows that $((d_i^H-d_i^\pi)/d_i^\pi)_{i=1}^n$ and $(\bar H-\bar\pi^{(n)})\mu^\pi$ both have $\|\cdot\|_{\pi,r}$ norms $O_p(n^{-1/2}+m_n^{-1/2})$.

The equilibrium equations imply $q^H-q^\pi=\bar H(\mu^H-\mu^\pi)+(\bar H-\bar\pi^{(n)})\mu^\pi$ and $|\mu_i^H-\mu_i^\pi|\leq(1-\kappa_c)|q_i^H-q_i^\pi|$. Degree-weighted Jensen gives $\|\bar H v\|_{H,r}\leq\|v\|_{H,r}$. Using the norm equivalence from Step~1 and contraction yields $\|q^H-q^\pi\|_{\pi,r}+\|\mu^H-\mu^\pi\|_{\pi,r}=O_p(n^{-1/2}+m_n^{-1/2})$.

Since $2/p+2/r<1$, H\"older's inequality, these $\|\cdot\|_{\pi,r}$ bounds, and the weighted moment bound from Step~1 imply $n^{-1}\sum_{i=1}^n(1+\|X_i\|)^{2s+6}\{|q_i^H-q_i^\pi|^2+|\mu_i^H-\mu_i^\pi|^2\}=O_p((n^{-1/2}+m_n^{-1/2})^2)$. The same degree-weighted bounds hold for every $t\in[1,r]$. For $H=G^{(n)}$, the estimated-probability terms vanish, sharpening the $\|\cdot\|_{\pi,r}$ and weighted mean-square bounds to $O_p(n^{-1/2})$ and $O_p(n^{-1})$, respectively.

\emph{Step 4: Uniform score, derivative, and covariance approximation.}
Let $\mathcal N_0$ be a fixed convex neighborhood of $\theta_0$ with $\overline{\mathcal N}_0\subset\operatorname{int}(\Theta_c)$, and set $D_n(\theta)=\|\mu^H(\theta)-\mu^\pi(\theta)\|_{\pi,r}$. Step~3 gives $D_n(\theta)=o_p(1)$ for each fixed $\theta\in\Theta_c$. The contraction and degree-weighted Jensen arguments in the proof of \Cref{prop:utility_criterion_uniform} give $|D_n(\theta)-D_n(\vartheta)|\leq L_n\|\theta-\vartheta\|$ uniformly over $\overline{\mathcal N}_0$, where $L_n=O_p(1)$. For any finite $h$-net $\{\theta_k\}_{k=1}^K$ of $\overline{\mathcal N}_0$, $\sup_{\theta\in\overline{\mathcal N}_0}D_n(\theta)\leq\max_{1\leq k\leq K}D_n(\theta_k)+L_nh=o_p(1)+O_p(h)$. Letting $h\downarrow0$ yields uniform $o_p(1)$ convergence. The same argument applies to $q^H-q^\pi$.

Differentiating the equilibrium equations gives $\partial_{\theta'}\eta_i^H=(q_i^H,X_i')+\alpha\partial_{\theta'}q_i^H$ and $\partial_{\theta'}q_i^H=\sum_{j=1}^n\bar H_{ij}f_\varepsilon(\eta_j^H)\partial_{\theta'}\eta_j^H$. The degree-weighted Jensen inequality and $|\alpha|\|f_\varepsilon\|_\infty$ $\leq1-\kappa_c$ give $\|\partial_{\theta'}\eta^H\|_{H,p}\leq\kappa_c^{-1}\|((q_i^H,X_i'))_{i=1}^n\|_{H,p}$ and $\|\partial_{\theta'}q^H\|_{H,p}\leq\|f_\varepsilon\|_\infty\|\partial_{\theta'}\eta^H\|_{H,p}$. Since $0\leq q_i^H\leq1$, the moment bounds and norm equivalence in Step~1 imply that the $\|\cdot\|_{\pi,p}$ norms of both first derivatives are uniformly $O_p(1)$ over $\overline{\mathcal N}_0$. 
Moreover, as $f_\varepsilon'=F_\varepsilon\partial_v^2\ell(1,\cdot)+f_\varepsilon\partial_v\ell(1,\cdot)$, \Cref{asm:utility_npl_regular}(i) implies $|f_\varepsilon'(\eta_i^H)|\leq C(1+\|X_i\|)^s$. Differentiating once more introduces terms involving $\partial_{\theta'}q_i^H$ and $\sum_{j=1}^n\bar H_{ij}f_\varepsilon'(\eta_j^H)\partial_\theta\eta_j^H\partial_{\theta'}\eta_j^H$. H\"older's inequality applied to the covariate envelope and two first derivatives, together with degree-weighted Jensen and Step~1, bounds the latter term in $\|\cdot\|_{\pi,p/3}$. The contraction inequality then gives uniform $O_p(1)$ bounds for the second derivatives in the same norm. The mean-value theorem gives uniform $O_p(\|\theta-\vartheta\|)$ bounds for first-derivative differences in $\|\cdot\|_{\pi,p/3}$, hence stochastic equicontinuity in $\|\cdot\|_{\pi,t}$ for $t\leq p/3$. For $p/3<t<p$, splitting the $L_t$ moments at $M>0$ gives $M^{t-p/3}O_p(\|\theta-\vartheta\|^{p/3})+M^{t-p}O_p(1)$. Choosing $M$ large and $\|\theta-\vartheta\|$ small yields the same conclusion.

Subtracting the first-derivative equations for $H$ and $\pi^{(n)}$ and applying contraction reduces their difference in $\|\cdot\|_{\pi,2}$ to three terms involving $q^H-q^\pi$, $(\bar H-\bar\pi^{(n)})[f_\varepsilon(\eta^\pi)\partial_{\theta'}\eta^\pi]$, and $\bar H[(f_\varepsilon(\eta^H)-f_\varepsilon(\eta^\pi))\partial_{\theta'}\eta^\pi]$. The first is uniformly $o_p(1)$ by Step~3 and the opening argument of Step~4. The second is uniformly $o_p(1)$ by \eqref{eq:replacement_random_argument}, since $2r/(r-2)<p$ and $\|\partial_{\theta'}\eta^\pi\|_{\pi,p}=O_p(1)$ uniformly. For the third, $\eta^H-\eta^\pi=\alpha(q^H-q^\pi)$, so the bound on $f_\varepsilon'$ above, boundedness of $f_\varepsilon$, and covariate truncation give $\sup_{\theta\in\overline{\mathcal N}_0}\|f_\varepsilon(\eta^H)-f_\varepsilon(\eta^\pi)\|_{\pi,2p/(p-2)}=o_p(1)$. H\"older's inequality and the first-derivative $L_p$ bound then control the third term in $\|\cdot\|_{\pi,2}$. The same argument applies to $\partial_{\theta'}q^H-\partial_{\theta'}q^\pi$. The uniform $L_p$ bounds and the moment-splitting argument above extend these $o_p(1)$ approximations to $\|\cdot\|_{\pi,t}$ for every $2\leq t<p$.

The NPL score under $H$ is $S_n^H(\theta)=n^{-1}\sum_{i=1}^n\partial_v\ell(Y_{n,i},\eta_i^H)(q_i^H,X_i')'$. Its Jacobian consists of terms involving $\partial_v^2\ell(Y_{n,i},\eta_i^H)(q_i^H,X_i')'\partial_{\theta'}\eta_i^H$ and $\partial_v\ell(Y_{n,i},\eta_i^H)\partial_{\theta'}q_i^H$, with the latter entering only the first row. The derivative envelopes in \Cref{asm:utility_npl_regular}(i), the weighted moment bound in Step~1, and the preceding uniform approximations imply, by H\"older's inequality with $2/p+1/2<1$, that the scores and their Jacobians under $H$ and $\pi^{(n)}$ differ uniformly by $o_p(1)$ over $\overline{\mathcal N}_0$. 
Since $S_n^{\widehat\Pi}-S_n^G=(S_n^{\widehat\Pi}-S_n^\pi)-(S_n^G-S_n^\pi)$, the triangle inequality gives uniform $o_p(1)$ bounds for the score differences between $\widehat\Pi^{(n)}$ and $G^{(n)}$. The same argument applies to their Jacobians, proving the first two assertions of the lemma.

Finally, the same argument applies to the formulas for $J_n$ and $\Omega_n$ in Section~4.2. The identity $f_\varepsilon(v)^2/[F_\varepsilon(v)\{1-F_\varepsilon(v)\}]=-F_\varepsilon(v)\partial_v^2\ell(1,v)-\{1-F_\varepsilon(v)\}\partial_v^2\ell(0,v)$ and \Cref{asm:utility_npl_regular}(i) bound this function and its derivative by $C(1+|v|^s)$. The preceding uniform approximations and weighted moment bounds then give uniform $o_p(1)$ differences between the corresponding matrices evaluated at $(\theta,H)$ and $(\theta,\pi^{(n)})$ over $\overline{\mathcal N}_0$. The derivative bounds also establish their stochastic equicontinuity.

\emph{Step 5: Root-$n$ score expansion.}
All quantities in this step are evaluated at $\theta_0$. For $H\in\{G^{(n)},\widehat\Pi^{(n)},\pi^{(n)}\}$, write $a_i^H\equiv\{\partial_v\ell(1,\eta_i^H)-\partial_v\ell(0,\eta_i^H)\}(q_i^H,X_i')'$, so that $S_n^H(\theta_0)=n^{-1}\sum_{i=1}^n a_i^H(Y_{n,i}-\mu_i^H)$. The derivative envelopes in \Cref{asm:utility_npl_regular}(i) and the weighted mean-square bound in Step~3 give $n^{-1}\sum_{i=1}^n\|a_i^H-a_i^\pi\|^2=O_p(m_n^{-1})$. 
Conditional on $\mathcal C_n$, the weights $a_i^H-a_i^\pi$ are fixed and the outcomes are independent with means $\mu_i^G$, so $n^{-1/2}\sum_{i=1}^n(a_i^H-a_i^\pi)(Y_{n,i}-\mu_i^G)=O_p(m_n^{-1/2})$.
 Cauchy--Schwarz inequality and Step~3 give $n^{-1/2}\sum_{i=1}^n(a_i^H$ $-a_i^\pi)(\mu_i^G-\mu_i^\pi)=O_p(m_n^{-1/2})$ and $n^{-1/2}\sum_{i=1}^n(a_i^H-a_i^\pi)(\mu_i^H-\mu_i^\pi)=O_p(\sqrt n/m_n)$. These bounds yield $\sqrt n\{S_n^H(\theta_0)-S_n^\pi(\theta_0)\}=-n^{-1/2}\sum_{i=1}^n a_i^\pi(\mu_i^H-\mu_i^\pi)+O_p(\sqrt n/m_n)$. Taylor's theorem gives $\mu_i^H-\mu_i^\pi=\alpha_0f_\varepsilon(\eta_i^\pi)(q_i^H-q_i^\pi)+O((1+\|X_i\|)^s|q_i^H-q_i^\pi|^2)$. The weighted mean-square bound in Step~3 then yields $\sqrt n\{S_n^H(\theta_0)-S_n^\pi(\theta_0)\}=-\alpha_0n^{-1/2}$ $\sum_{i=1}^n a_i^\pi f_\varepsilon(\eta_i^\pi)(q_i^H-q_i^\pi)+o_p(1)$.

To express this sum in terms of $H_{ij}-\pi_{ij}$, define $v_i\in\mathbb R^{1+d_x}$ by $v_i=(n-1)f_\varepsilon(\eta_i^\pi)a_i^\pi/d_i^\pi+\alpha_0f_\varepsilon(\eta_i^\pi)\sum_{j=1}^n\bar\pi_{ij}^{(n)}v_j$ for $i=1,\ldots,n$. The contraction and degree-weighted Jensen inequalities ensure a unique solution, and the moment and degree bounds in Step~1 give $\|v\|_{\pi,p}=O_p(1)$ and $n^{-1}\sum_{i=1}^n\|v_i\|^2=O_p(1)$. Multiplying the equation for $v_i$ by $d_i^\pi(q_i^H-q_i^\pi)/(n-1)$, summing over $i$, and using $d_i^\pi\bar\pi_{ij}^{(n)}=d_j^\pi\bar\pi_{ji}^{(n)}$ yields
$
\sum\nolimits_{i=1}^n a_i^\pi f_\varepsilon(\eta_i^\pi)(q_i^H-q_i^\pi)=(n-1)^{-1}\sum\nolimits_{i=1}^n d_i^\pi v_i\big\{q_i^H-q_i^\pi-\alpha_0\sum\nolimits_{j=1}^n\bar\pi_{ij}^{(n)}f_\varepsilon(\eta_j^\pi)(q_j^H-q_j^\pi)\big\}.
$

The equilibrium equations and Taylor expansion give $q^H-q^\pi-\alpha_0\bar\pi^{(n)}[f_\varepsilon(\eta^\pi)(q^H-q^\pi)]=(\bar H-\bar\pi^{(n)})\mu^\pi+\alpha_0(\bar H-\bar\pi^{(n)})[f_\varepsilon(\eta^\pi)(q^H-q^\pi)]+\bar H[\mu^H-\mu^\pi-\alpha_0f_\varepsilon(\eta^\pi)(q^H-q^\pi)]$. The row-normalization identity in Step~2 gives $[(\bar H-\bar\pi^{(n)})\mu^\pi]_i=\sum_{j\ne i}(H_{ij}-\pi_{ij})(\mu_j^\pi-q_i^\pi)/d_i^\pi-(d_i^H-d_i^\pi)[(\bar H-\bar\pi^{(n)})\mu^\pi]_i/d_i^\pi$. Together, these identities give the leading term $-\alpha_0\sum_{i=1}^n\sum_{j\ne i}v_i(\mu_j^\pi-q_i^\pi)(H_{ij}-\pi_{ij})/[\sqrt n(n-1)]$, with the remaining terms controlled below. Combining the contributions from each undirected dyad gives
\begin{equation}
\label{eq:replacement_linear_expansion}
\sqrt n\{S_n^H(\theta_0)-S_n^\pi(\theta_0)\}=\sum\nolimits_{i<j}\omega_{ij}(H_{ij}-\pi_{ij})+\mathcal R_n^H,
\end{equation}
where $\omega_{ij}\equiv-\alpha_0\{v_i(\mu_j^\pi-q_i^\pi)+v_j(\mu_i^\pi-q_j^\pi)\}/[\sqrt n(n-1)]$. The weights $\omega_{ij}$ depend only on the agent primitives and are common to both network representations.

Let $\Delta_i^H\equiv\mu_i^H-\mu_i^\pi-\alpha_0f_\varepsilon(\eta_i^\pi)(q_i^H-q_i^\pi)$ and $\Delta^H\equiv(\Delta_i^H)_{i=1}^n$. The remainder in \eqref{eq:replacement_linear_expansion} is
$
\mathcal R_n^H=  n^{-1/2}\sum_{i=1}^n(a_i^H-a_i^\pi)(Y_{n,i}-\mu_i^H)-n^{-1/2}\sum_{i=1}^n a_i^\pi\Delta_i^H  + \frac{\alpha_0}{\sqrt n(n-1)}\sum_{i=1}^n d_i^\pi v_i$ $\frac{d_i^H-d_i^\pi}{d_i^\pi}[(\bar H-\bar\pi^{(n)})\mu^\pi]_i - \frac{\alpha_0^2}{\sqrt n(n-1)}\sum_{i=1}^n d_i^\pi v_i[(\bar H-\bar\pi^{(n)})\{f_\varepsilon(\eta^\pi)(q^H-q^\pi)\}]_i -\frac{\alpha_0}{\sqrt n(n-1)}\sum_{i=1}^n d_i^\pi$ $v_i(\bar H\Delta^H)_i.
$ 
The first two terms are $O_p(\sqrt n/m_n)$ by the bounds in the first paragraph and the weighted mean-square bound in Step~3, respectively. For the third, Step~3 and H\"older's inequality with $1/p+2/r<1$ give $\|(v_i(d_i^H-d_i^\pi)[(\bar H-\bar\pi^{(n)})\mu^\pi]_i/d_i^\pi)_{i=1}^n\|_{\pi,1}=O_p(m_n^{-1})$, so its contribution is $O_p(\sqrt n/m_n)$. The fourth is $O_p(\sqrt{n^\nu\log n/m_n}+\sqrt n/m_n)$ by Step~3 and \eqref{eq:replacement_random_argument}. Finally, H\"older's inequality with $2/p+2/r<1$, degree-weighted Jensen, and the norm equivalence in Step~1 give $\|\bar H\Delta^H\|_{\pi,p/(p-1)}=O_p(m_n^{-1})$, so the fifth term is $O_p(\sqrt n/m_n)$ since $\|v\|_{\pi,p}=O_p(1)$. Consequently, $\mathcal R_n^H=O_p(\sqrt n/m_n+\sqrt{n^\nu\log n/m_n})=o_p(1)$ by $m_n/\sqrt n\to\infty$ and $\nu<1/4$.

\emph{Step 6: Negligibility of the leading dyadic sum.}
By Step~2, the sum in \eqref{eq:replacement_linear_expansion} consists of a centered-link component and, for $H=\widehat\Pi^{(n)}$, an estimated-probability component. Extend $\omega_{ij}$ symmetrically to $i\ne j$. Its definition and Step~5 give $\sum_{i<j}\|\omega_{ij}\|^2=O_p(n^{-1})$ and $\sqrt n\sum_{j\ne i}\|\omega_{ij}\|\leq C\{\|v_i\|+n^{-1}\sum_{j=1}^n\|v_j\|\}$. Conditional on the agent primitives and $\mathcal M_n$, the terms $\mathsf m_{ij}(H)\omega_{ij}(G_{ij}-\pi_{ij})$ for $i<j$ are independent and centered. Their sum has conditional second moment at most $\sum_{i<j}\|\omega_{ij}\|^2=O_p(n^{-1})$ and is therefore $o_p(1)$.

For $H=\widehat\Pi^{(n)}$, the estimated-probability component involves only $i,j\notin\mathcal M_n$. Boundedness of $\Lambda''$ gives $\widehat\pi_{ij}-\pi_{ij}=\lambda(\eta_{ij})\{\widehat A_i-A_i+\widehat A_j-A_j+W_{ij}'(\widehat\gamma-\gamma_0)\}+O((\widehat A_i-A_i)^2+(\widehat A_j-A_j)^2+\|W_{ij}\|^2\|\widehat\gamma-\gamma_0\|^2)$, where $\lambda(\eta_{ij})=\pi_{ij}(1-\pi_{ij})$. By symmetry of $\omega_{ij}$, the terms linear in $\widehat A_i-A_i$ combine to $n^{-1/2}\sum_{i=1}^n c_i(\widehat A_i-A_i)$, where $c_i\equiv\sqrt n\mathbf1\{i\notin\mathcal M_n\}\sum_{j\notin\mathcal M_n,\,j\ne i}\lambda(\eta_{ij})\omega_{ij}$. Let $h_i\equiv\sqrt n\sum_{j\ne i}\|\omega_{ij}\|$ and $t_i\equiv d_i^\pi/(n-1)$. Since $\|c_i\|\leq h_i/4$ and $2<u\equiv b/(b-1)<p/2$, the preceding row-sum bound and H\"older's inequality give
$
\{n^{-1}\sum_{i=1}^n(B_i^Ah_i)^u\}^{1/u}\leq C\{n^{-1}\sum_{i=1}^n(B_i^A/t_i)^p\}^{1/p}(\|v\|_{\pi,p}+n^{-1}\sum_{i=1}^n\|v_i\|)=O_p(1),
$
using the moment bounds in Steps~1 and 5.

Since $m_{i,n}=m_n$ whenever $c_i\ne0$, \Cref{lem:utility_weighted_triad_expansion} gives
$
n^{-1/2}\sum_{i=1}^n c_i(\widehat A_i-A_i)=\frac{2}{\sqrt n m_n}\sum_{i\notin\mathcal M_n}\sum_{k\in\mathcal M_n}(c_i/J_i)\bar s^A_{i,k}+n^{-1/2}\sum_{i=1}^n c_i r_{i,n}.
$ 
By the projected-score representation in Step~2 of the proof of \Cref{thm:triad_estimation}, conditional on $(X^{(n)},Z^{(n)},A^{(n)},\mathcal M_n)$, the projected scores $\bar s^A_{i,k}$ are independent and centered across distinct pairs $(i,k)$. The first term therefore has conditional second moment at most $C(nm_n)^{-1}\sum_{i=1}^n\|c_i\|^2/J_i^2=O_p(m_n^{-1})$, using $J_i^{-1}\leq B_i^A$ and the preceding moment bound. It is thus $o_p(1)$. H\"older's inequality and Lemma~C.1 also give
$
\|n^{-1/2}\sum_{i=1}^n c_i r_{i,n}\|+\sum_{i<j}\|\omega_{ij}\|\{(\widehat A_i-A_i)^2+(\widehat A_j-A_j)^2\}\leq n^{-1/2}\sum_{i=1}^n h_i\{|r_{i,n}|+(\widehat A_i-A_i)^2\}=O_p(\sqrt n/m_n)=o_p(1).
$

Finally, the Cauchy--Schwarz inequality, $\sum_{i<j}\|\omega_{ij}\|^2=O_p(n^{-1})$, and the second and fourth moments of $W_{ij}$ give $\|\sum_{i<j:\,i,j\notin\mathcal M_n}\lambda(\eta_{ij})\omega_{ij}W_{ij}'(\widehat\gamma-\gamma_0)\|=O_p(\sqrt n/m_n)$ and $\|\widehat\gamma-\gamma_0\|^2\sum_{i<j}\|\omega_{ij}\|\|W_{ij}\|^2=O_p(\sqrt n/m_n^2)$. Both are $o_p(1)$ since $m_n/\sqrt n\to\infty$. Hence, the dyadic sum in \eqref{eq:replacement_linear_expansion} is $o_p(1)$ for every $H\in\{G^{(n)},\widehat\Pi^{(n)}\}$. By \eqref{eq:replacement_linear_expansion}, $\sqrt n\{S_n^{\widehat\Pi}(\theta_0)-S_n^G(\theta_0)\}=o_p(1)$. Together with Step~4, this completes the proof.
\end{proof}

\begin{proof}[Proof of \Cref{thm:utility_parameter_estimation}]
Retain the notation from the proof of \Cref{lem:utility_npl_replacement}. By \Cref{asm:utility_npl_regular}(ii), $\min\{\lambda_{\min}(\Omega_n),\sigma_{\min}(J_n)\}\geq c_0$ with probability approaching one.

\emph{Step 1: Existence and uniqueness of a score root.}
Let $M_{p,n}\equiv1+n^{-1}\sum_{i=1}^n\{(n-1)(1+\|X_i\|)^{s+3}B_i^A/d_i^\pi\}^p$. By the degree lower bound and the law of large numbers in Step~1 of the proof of \Cref{lem:utility_npl_replacement}, $M_{p,n}$ is bounded by a deterministic constant with probability approaching one. On the degree-comparability event in that step, the derivative inequalities in Step~4 of the same proof bound the first- and second-derivative norms of $\eta^G$ and $q^G$ uniformly over $\overline{\mathcal N}_0$ by $CM_{p,n}^{1/p}$ and $CM_{p,n}^{3/p}$ in $\|\cdot\|_{\pi,p}$ and $\|\cdot\|_{\pi,p/3}$, respectively. Since $\|((n-1)(1+\|X_i\|)^{s+1}/d_i^\pi)_{i=1}^n\|_{\pi,p}\leq M_{p,n}^{1/p}$, differentiating the score twice and applying H\"older's inequality with $4/p<1$ bounds the Lipschitz coefficient of $\nabla_{\theta'}\mathbb S_n$ by $CM_{p,n}^{4/p}$. The same bounds give $\|J_n\|+\|\Omega_n\|=O_p(1)$ and $O_p(1)$ empirical second moments of the Jacobian summands. The conditional score identities in Section~4.2 give $\mathbb E[\mathbb S_n(\theta_0)\mid\mathcal C_n]=0$ and $\operatorname{Var}(\sqrt n\,\mathbb S_n(\theta_0)\mid\mathcal C_n)=\Omega_n$, implying $\mathbb S_n(\theta_0)=O_p(n^{-1/2})$. Similarly, conditional independence, the Jacobian second-moment bound, and $\mathbb E[\nabla_{\theta'}\mathbb S_n(\theta_0)\mid\mathcal C_n]=-J_n$ yield $\nabla_{\theta'}\mathbb S_n(\theta_0)=-J_n+o_p(1)$.

Choose a sufficiently small fixed closed ball $\mathcal N\subset\mathcal N_0$ centered at $\theta_0$. By \Cref{lem:utility_npl_replacement}, $\sup_{\theta\in\mathcal N_0}\|\nabla_{\theta'}\widehat{\mathbb S}_n(\theta)-\nabla_{\theta'}\mathbb S_n(\theta)\|=o_p(1)$. This approximation, the preceding Lipschitz bound, and $\nabla_{\theta'}\mathbb S_n(\theta_0)=-J_n+o_p(1)$ give $\sup_{\theta\in\mathcal N}\|\nabla_{\theta'}\widehat{\mathbb S}_n(\theta)+J_n\|\leq c_0/2$ with probability approaching one. Step~6 of the proof of \Cref{lem:utility_npl_replacement} gives $\sqrt n\{\widehat{\mathbb S}_n(\theta_0)-\mathbb S_n(\theta_0)\}=o_p(1)$, which, together with $\mathbb S_n(\theta_0)=O_p(n^{-1/2})$, implies $\widehat{\mathbb S}_n(\theta_0)=O_p(n^{-1/2})$. Moreover, \Cref{asm:utility_npl_regular}(ii) gives $\|J_n^{-1}\|\leq c_0^{-1}$ with probability approaching one. 
Define $T_n(\theta)\equiv\theta+J_n^{-1}\widehat{\mathbb S}_n(\theta)$. Since $\|\nabla_{\theta'}T_n(\theta)\|=\|J_n^{-1}\{\nabla_{\theta'}\widehat{\mathbb S}_n(\theta)+J_n\}\|\leq1/2$ uniformly over $\mathcal N$, $T_n$ is a contraction with modulus at most $1/2$. Moreover, $\|T_n(\theta_0)-\theta_0\|=O_p(n^{-1/2})$, so $T_n$ maps $\mathcal N$ into itself with probability approaching one. On the event where both properties hold, Banach's fixed-point theorem gives a unique $\theta_n^*\in\mathcal N$ satisfying $\widehat{\mathbb S}_n(\theta_n^*)=0$. The contraction property gives $\|\theta_n^*-\theta_0\|\leq\|T_n(\theta_n^*)-T_n(\theta_0)\|+\|T_n(\theta_0)-\theta_0\|\leq\frac12\|\theta_n^*-\theta_0\|+\|J_n^{-1}\widehat{\mathbb S}_n(\theta_0)\|$, hence $\|\theta_n^*-\theta_0\|\leq2\|J_n^{-1}\widehat{\mathbb S}_n(\theta_0)\|=O_p(n^{-1/2})$. Otherwise, set $\theta_n^*=\theta_0$. Define $p_n^\dagger\equiv\mu_n(\theta_n^*;\widehat\Pi^{(n)})$.

\emph{Step 2: NPL maximization and consistency.} 
Let $L_{n,0}(\theta)\equiv n^{-1}\sum_{i=1}^n\ell(Y_{n,i},R_{n,i}'\theta)$. The bounded-covariate rank argument in Step~3 of the proof of \Cref{thm:theta_identification}, together with  Pinsker's inequality and the finite-cover argument in the proof of \Cref{prop:utility_criterion_uniform}, implies that, for every $\delta>0$, there exists $c_\delta>0$ such that
$
\Pr\{\inf_{\theta\in\Theta_c:\|\theta-\theta_0\|\geq\delta}[L_{n,0}(\theta_0)-L_{n,0}(\theta)]\geq c_\delta\}\to1.
$ 
The weighted moment, mean-square, and derivative bounds in Steps~1, 3, and 4 of the proof of \Cref{lem:utility_npl_replacement}, together with $\|\theta_n^*-\theta_0\|=O_p(n^{-1/2})$, give $n^{-1}\sum_{i=1}^n(1+\|X_i\|)^{s+3}|(\overline{\widehat\Pi}^{(n)}p_n^\dagger)_i-q_{n,i}^0|=o_p(1)$. The derivative envelopes in \Cref{asm:utility_npl_regular}(i) then imply $\sup_{\theta\in\Theta_c}|\widehat L_n(\theta,p_n^\dagger)-L_{n,0}(\theta)|+\sup_{\theta\in\mathcal N}\|\nabla_{\theta\theta'}\widehat L_n(\theta,p_n^\dagger)-\nabla_{\theta\theta'}L_{n,0}(\theta)\|=o_p(1)$. Consequently, every global maximizer of $\widehat L_n(\cdot,p_n^\dagger)$ lies in $\operatorname{int}(\mathcal N)$ with probability approaching one.

Conditional independence gives $\nabla_{\theta\theta'}L_{n,0}(\theta_0)=-\Omega_n+o_p(1)$. The third-derivative envelope in \Cref{asm:utility_npl_regular}(i) bounds the Hessian's Lipschitz coefficient by $Cn^{-1}\sum_{i=1}^n$ $(1+\|X_i\|)^{s+3}$, which is bounded by a constant with probability approaching one. Choosing $\mathcal N$ sufficiently small in Step~1 gives $\sup_{\theta\in\mathcal N}\lambda_{\max}\{\nabla_{\theta\theta'}\widehat L_n(\theta,p_n^\dagger)\}\leq-c_0/2$ with probability approaching one. Since $\nabla_\theta\widehat L_n(\theta_n^*,p_n^\dagger)=\widehat{\mathbb S}_n(\theta_n^*)=0$, strict concavity on $\mathcal N$ and the fact that every global maximizer lies in $\operatorname{int}(\mathcal N)$ imply that $\theta_n^*$ uniquely maximizes $\widehat L_n(\cdot,p_n^\dagger)$ over $\Theta_c$. Hence, $(\theta_n^*,p_n^\dagger)\in\widehat\Upsilon_n$ and $\Pr(\widehat\Upsilon_n\ne\varnothing)\to1$. Since $\widehat\Upsilon_n$ is compact and $\widehat L_n$ is continuous, the maximization in \eqref{eq:utility_npl_estimator} has a solution when $\widehat\Upsilon_n\ne\varnothing$.

At every NPL fixed point, $\widehat L_n(\theta,p)=\widehat Q_n(\theta)$. Since $\|\theta_n^*-\theta_0\|=O_p(n^{-1/2})$ by Step~1 and $\sup_{\theta\in\mathcal N}\|\nabla_\theta L_{n,0}(\theta)\|=O_p(1)$ by \Cref{asm:utility_npl_regular}(i), the criterion approximation established above gives $\widehat Q_n(\theta_n^*)=L_{n,0}(\theta_n^*)+o_p(1)=L_{n,0}(\theta_0)+o_p(1)$. Conditional independence gives $L_{n,0}(\theta_0)=B_n+O_p(n^{-1/2})$, where $B_n$ is the log-likelihood benchmark defined in Step~3 of the proof of \Cref{prop:utility_criterion_uniform}. That step also establishes $B_n-\bar Q_n(\theta_0)=o_p(1)$. Hence, $\widehat Q_n(\theta_n^*)=\bar Q_n(\theta_0)+o_p(1)$. 
By the selection rule in \eqref{eq:utility_npl_estimator}, $\widehat Q_n(\widehat\theta)\geq\widehat Q_n(\theta_n^*)=\bar Q_n(\theta_0)+o_p(1)$. On the other hand, the uniform convergence in \Cref{prop:utility_criterion_uniform} and the bound established in Step~3 of its proof imply that, for every $\delta>0$, there exists $c_\delta>0$ such that
$
\sup_{\theta\in\Theta_c:\|\theta-\theta_0\|\geq\delta}\widehat Q_n(\theta)\leq\bar Q_n(\theta_0)-c_\delta+o_p(1)
$ 
with probability approaching one. Comparing the two bounds gives $\Pr(\|\widehat\theta-\theta_0\|\geq\delta)\to0$, hence $\widehat\theta\xrightarrow{p}\theta_0$. Every NPL fixed point with $\theta\in\mathcal N$ satisfies $\widehat{\mathbb S}_n(\theta)=0$. By the uniqueness of the score root in Step~1 and equilibrium uniqueness, $(\theta_n^*,p_n^\dagger)$ is the only such fixed point with probability approaching one. As $\widehat\theta\xrightarrow{p}\theta_0$ implies $\Pr(\widehat\theta\in\mathcal N)\to1$, the selected NPL fixed point satisfies $(\widehat\theta,\widehat p)=(\theta_n^*,p_n^\dagger)$ with probability approaching one.

\emph{Step 3: Asymptotic normality.}
By Step~2 and $\theta_0\in\operatorname{int}(\Theta_c)$, $\widehat\theta\in\operatorname{int}(\Theta_c)$ with probability approaching one. Hence, $\widehat{\mathbb S}_n(\widehat\theta)=0$ on this event. 
A Taylor expansion around $\theta_0$, consistency, the Jacobian convergence and Lipschitz bound in Step~1, and the uniform Jacobian approximation and root-$n$ score replacement in \Cref{lem:utility_npl_replacement} give
$
\sqrt n(\widehat\theta-\theta_0)=J_n^{-1}\sqrt n\,\widehat{\mathbb S}_n(\theta_0)+o_p(1)=J_n^{-1}n^{-1/2}\sum_{i=1}^n\xi_{n,i}+o_p(1).
$ 
The same argument for the true-network estimator $\widehat\theta^G$, without network-replacement error, gives the identical linear representation. Hence, $\sqrt n(\widehat\theta-\widehat\theta^G)=o_p(1)$.

Conditional on $\mathcal C_n$, the $\xi_{n,i}$ are independent and centered with covariance sum $n\Omega_n$ and satisfy $\|\xi_{n,i}\|\leq C(1+\|X_i\|)^{s+1}$. Since $V_n^{-1/2}J_n^{-1}\Omega_n(J_n^{-1})'V_n^{-1/2}=I_{1+d_x}$ and $\|V_n^{-1/2}J_n^{-1}\|\leq\lambda_{\min}(\Omega_n)^{-1/2}\leq c_0^{-1/2}$ with probability approaching one, \Cref{asm:utility_npl_regular}(i) gives
$
n^{-1-\delta/2}\sum_{i=1}^n\mathbb E[\|V_n^{-1/2}J_n^{-1}\xi_{n,i}\|^{2+\delta}\mid\mathcal C_n]=O_p(n^{-\delta/2})=o_p(1).
$
Since $\|V_n^{-1/2}\|\leq\|J_n\|/\sqrt{\lambda_{\min}(\Omega_n)}=O_p(1)$, the conditional Lyapunov theorem and the preceding linear representation yield $V_n^{-1/2}\sqrt n(\widehat\theta-\theta_0)\xrightarrow{d}\mathcal N(0,I_{1+d_x})$.

\emph{Step 4: Feasible covariance and inference.}
Step~4 of the proof of \Cref{lem:utility_npl_replacement}, together with $\widehat\theta\xrightarrow{p}\theta_0$, gives $\widehat J_n-J_n=o_p(1)$ and $\widehat\Omega_n-\Omega_n=o_p(1)$. Since $\sigma_{\min}(J_n)\geq c_0$ with probability approaching one, $\widehat V_n-V_n=o_p(1)$. For any fixed nonzero $c\in\mathbb R^{1+d_x}$, $c'V_nc\geq c_0\|c\|^2/\|J_n\|^2$, so $c'\widehat V_nc/(c'V_nc)\xrightarrow{p}1$. The conditional Lyapunov argument in Step~3 also applies to $c'J_n^{-1}n^{-1/2}\sum_{i=1}^n\xi_{n,i}/(c'V_nc)^{1/2}$, since $\|(J_n^{-1})'c\|^2/(c'V_nc)\leq c_0^{-1}$. The linear representation in Step~3 and Slutsky's theorem therefore give $\sqrt n\,c'(\widehat\theta-\theta_0)/(c'\widehat V_nc)^{1/2}\xrightarrow{d}\mathcal N(0,1)$.
\end{proof}

\begin{proof}[Proof of \Cref{cor:link_independent_networks}]
The proof of \Cref{thm:tetrad_estimation} gives uniform criterion and Hessian convergence within each network, together with a dyadic Hájek projection of $\nabla_\gamma L_{n_v}^{\mathrm{tet}}(\gamma_0)$ having leading covariance $36\Delta_{\gamma,v}/N_{2,v}$. Since $V$ is fixed and the population criteria share the unique maximizer $\gamma_0$, the pooled estimator is consistent, and the negative Hessian of the normalized pooled criterion $\sum\nolimits_{v=1}^V b_{v,N}L_{n_v}^{\mathrm{tet}}$ at $\widehat\gamma$ is $\Gamma_{\gamma,N}+o_p(1)$. Independence across networks gives its score a leading covariance of $36\Delta_{\gamma,N}/N_{2,N}$. The conditional normal approximation in the same proof yields the stated asymptotic normality. Consistency of the network-specific curvature and projected-score covariance estimators gives $\widehat V_{\gamma,N}-V_{\gamma,N}=o_p(1)$, and feasible studentization follows.

Moreover,
$
\|\widehat\gamma-\gamma_0\|=O_p\!\left(\sum\nolimits_{v=1}^V b_{v,N}m_v^{-1}\right)=O_p((\max_{1\leq v\leq V}m_v)^{-1})=O_p(m_v^{-1})=o_p(m_v^{-1/2})
$
for every $v$. Hence, the proofs of \Cref{thm:triad_estimation,prop:conditional_link_probability_inference} apply within each network with the pooled $\widehat\gamma$, establishing the remaining conclusions.
\end{proof}

\begin{proof}[Proof of \Cref{cor:utility_independent_networks}]
By \Cref{cor:link_independent_networks}, $\|\widehat\gamma-\gamma_0\|=O_p(m_v^{-1})$ for every $v$. The arguments in the proofs of \Cref{lem:utility_weighted_triad_expansion,lem:utility_npl_replacement} therefore apply within each network, since their approximation bounds do not require network-specific utility rank or nonsingularity. As $V$ is fixed, the resulting score, Jacobian, and covariance-replacement bounds, together with the uniform approximation bounds in the proof of \Cref{prop:utility_criterion_uniform}, carry over by weighted summation. Let $\widehat{\mathbb S}_N$ and $\mathbb S_N$ denote the pooled feasible and true-network NPL scores, respectively. Then
$
\sqrt N\{\widehat{\mathbb S}_N(\theta_0)-\mathbb S_N(\theta_0)\}=\sum\nolimits_{v=1}^V\sqrt{n_v/N}\,\sqrt{n_v}\{\widehat{\mathbb S}_v(\theta_0)-\mathbb S_v(\theta_0)\}=o_p(1).
$
The rank and truncation arguments in the proof of \Cref{thm:theta_identification}, together with the conditional Pinsker argument in the proof of \Cref{prop:utility_criterion_uniform}, establish uniform separation of the pooled conditional criterion under the pooled rank condition.

Conditional on the agent primitives, true networks, and ego samples, the $\xi_{v,i}$ are independent and centered, with the covariance of $N^{-1/2}\sum\nolimits_{v=1}^V\sum\nolimits_{i=1}^{n_v}\xi_{v,i}$ equal to $\Omega_N$. The pooled true-network score has Jacobian $-J_N+o_p(1)$ at $\theta_0$. Therefore, the pooled lower bounds on $\Omega_N$ and $J_N$, together with the conditional Lyapunov argument, allow the arguments for existence and uniqueness of a score root, NPL maximization, and inference in the proof of \Cref{thm:utility_parameter_estimation} to carry over to the pooled estimator, yielding all stated conclusions. The pooled true-network estimator has the same linear representation, giving $\sqrt N(\widehat\theta-\widehat\theta^G)=o_p(1)$.
\end{proof}

\end{document}